\documentclass[letterpaper,titlepage,11pt]{article}
\usepackage{amsmath,amssymb,mathtools,bm}
\usepackage{physics}
\usepackage{cancel}
\usepackage{slashed}
\usepackage{mathrsfs}
\usepackage{color}
\usepackage[svgnames]{xcolor}
\usepackage{enumerate}
\usepackage{graphicx,booktabs,array}
\usepackage{tikz}
\usepackage{caption}
\usepackage[symbol]{footmisc}
\usepackage{enumitem}
\usepackage{empheq}
\usepackage{adjustbox}

\usepackage{tabularx,flafter,placeins}

\usepackage{multirow}
\usepackage{booktabs}

\usetikzlibrary{arrows.meta, positioning, calc, decorations.pathmorphing, shapes.geometric}
\usepackage{tikzsymbols}
\usepackage{fontawesome5}
\usepackage{pifont}
\usetikzlibrary{shadows}

\usepackage[numbers,sort&compress]{natbib}
\allowdisplaybreaks

\numberwithin{equation}{section}

\usepackage[
colorlinks=true,
linkcolor=DarkBlue,
anchorcolor=Black,
urlcolor=DarkRed,
filecolor=green,
citecolor=DarkRed,
linktoc=page,
pdfstartview=FitV,
pdftitle={Supersymmetric Edges and Their de Sitter Reflections},
pdfauthor={Omer Guleryuz},
pdfsubject={},
pdfkeywords={},
bookmarksopen=true
]{hyperref}

\usepackage[nameinlink,capitalise]{cleveref}

\newcommand{\RR}{\mathcal{R}}
\newcommand{\Xh}{\hat{X}}
\newcommand{\Xhb}{\bar{\hat{X}}}
\newcommand{\uR}{u_{\mathcal{R}}}

\begin{document}

 \hypersetup{pageanchor=false}
 \begin{titlepage}
			
			\bigskip
			
			\begin{center}
				{\LARGE\bfseries Supersymmetric Edges and Their de Sitter Reflections}
				\\[10mm]
				\textbf{Omer Guleryuz}\\[5mm]
				\vskip 25pt

				{\em \hskip -.1truecm Department of Physics, Istanbul Technical University, \\
					Maslak 34469 Istanbul, Türkiye \vskip 5pt }

				{{\tt \href{mailto:omerguleryuz@itu.edu.tr}{omerguleryuz@itu.edu.tr}}
 
 }

			\end{center}
			
			\vspace{3ex}

			\begin{center}
				{\bfseries Abstract}
			\end{center}
\begin{quotation}
When supersymmetry is restored at nonzero gravitino mass, the limiting AdS curvature fixes the de Sitter energy scale of the reflected theory under the goldstino-metric involution of four-dimensional $\mathcal N=1$ supergravity. We ask which spectral and dynamical properties survive the reflection; the answer depends on how the supersymmetric edge is approached. At finite field distance, an exact minimax criterion determines whether a path in the leading two-field KKLT--KPV model can reach the edge while both goldstino metrics remain positive, and adiabatic and fixed-volume reductions can each miss such a path. Among more than a million type~IIB de Sitter candidates from a single polytope, 307,771 classified local minima admit AdS images, and every image violates the Breitenlohner--Freedman bound in all closed-string moduli. This is no artifact of near-Minkowski tuning: in units set by the negative visible-sector potential, the lightest squared modulus mass exceeds the ceiling for a stable pair by more than a factor of seven. At infinite distance and constant gravitino mass, the restoration rate sets the slope of a reflected inflationary plateau, giving $\alpha_{\rm eff}=1/4$ for a warped anti-brane uplift on the volume modulus. Four reflected BPS walls of the seven-chiral $S^7$ truncation yield accelerating cosmologies with growing scalar modes missed by the first-order flows. Along each wall, the classical apparent-horizon entropy equals twice the holographic $F$-function of the AdS parent, so the decrease of $F$ towards the infrared becomes the growth of horizon entropy. On the $\mathcal N=2$ wall, the entropy grows by a factor of $3\sqrt3/4$, the large-$N$ ratio $F_{\rm UV}/F_{\rm IR}$ obtained by supersymmetric localization.
\end{quotation}
			
			\vfill
			
 \begin{center}{\flushleft{\today}}\end{center}
		\end{titlepage}
		\hypersetup{pageanchor=true}
		\setcounter{page}{1}
		\tableofcontents

\newpage

\section{Introduction}\label{sec:intro}

A supersymmetric AdS limit can have finite curvature even as every F-term goes to zero. In a theory whose scalar potential admits a sign reflection, the same limit fixes a positive energy on the other side. This energy is only the first datum that the reflection transfers, and it leaves three physical questions open. Can a path reach the limit before the effective description breaks down? Which masses and length scales survive the passage to the reflected theory? What becomes of an AdS flow when the same scalar fields evolve in an expanding universe? We find that the answers are set by the geometry of the approach: whether the limit lies at finite or infinite field distance, how the uplift vanishes along it, and which fields the description retains.

The domain-wall/cosmology map relates flat domain walls to spatially flat cosmologies under a sign reversal of the scalar potential~\cite{Skenderis:2006jq,Skenderis:2006fb}. Its supergravity realization requires a choice of kinetic terms and supersymmetry-breaking sector~\cite{Pilch:1984aw,Skenderis:2007sm}. We use the goldstino-metric involution of Ref.~\cite{Guleryuz:2026sba}, which pairs two four-dimensional $\mathcal N=1$ theories with the same visible metric and superpotential and opposite potentials on a domain where both goldstino metrics are positive. That reference constructed the involution, derived a simultaneous stability window and a common AdS/dS falloff dictionary at critical points, established the resulting floor-curvature mass bound together with the closed-form single-modulus KKLT uplift branch, and gave interior inflationary examples. Here we study the boundary of the paired domain, where the parent restores supersymmetry, and ask what the reflection transfers there. Supersymmetric horizon stabilization (SHS) motivates approaching this boundary: a broken-supersymmetry inflationary regime and a metastable de Sitter vacuum can be followed by an AdS limit with restored supersymmetry and nonzero gravitino mass~\cite{Cagan:2025rbc}, in line with the supersymmetric horizon conjecture that supersymmetry may characterize both ends of a cosmological history with stabilized moduli and be broken in between. We take the restoration condition and gravitino-mass stabilization as boundary data. The kinetic metric then sets the field distance to the edge, while the field dependence of the visible potential and of the uplift decides what the reflection transfers beyond the limiting energy.

\begin{table}[!htb]
\centering
\small
\renewcommand{\arraystretch}{1.18}
\begin{tabularx}{\textwidth}{@{}>{\raggedright\arraybackslash}p{2.45cm}*{3}{>{\raggedright\arraybackslash}X}@{}}
\toprule
Setting & Approach to the edge & What the reflection transfers & What restricts the result\\
\midrule
KKLT--KPV throat (Section~\ref{sec:throat}) & Polarization angle $\psi\to\pi$ at finite distance; quartic uplift & Exact connectivity threshold; the adiabatic and fixed-volume reductions each miss a bridge & Leading factorized KPV probe; polarized sphere near or below the string length\\
Type~IIB catalogue (Section~\ref{sec:census}) & Pointwise reflection of classified dS minima & Stationary energies and full Hessians: no perturbatively stable AdS image & Leading-order classification; barrier tests at fixed closed-string moduli depend on the matching angle\\
Hyperbolic modulus (Section~\ref{sec:infinite}) & $u_{\rm AdS}\to0$ at infinite distance & Plateau height $3m_E^2$ and slope $\alpha_{\rm eff}=\alpha_{\rm kin}/\nu^2$ & Single-field EFT with constant gravitino mass; spectra probe a finite interval\\
Seven-disk walls (Section~\ref{sec:images}) & Constant uplift $\delta\to0^+$ at fixed fields, then evolution & $S_{\rm app}=2F_{\rm holo}$ along entire flows; first-order exits undercount growing modes & Four-dimensional truncation; parent $m_{\rm KK}\sim H_-$ and $\mathcal{O}(1)$ eleven-dimensional warp factor~\cite{Pilch:2026ibz}\\
\bottomrule
\end{tabularx}
\caption{The limits studied in this paper, the information each transfers through the reflection, and the scales or fields that restrict its interpretation.}
\label{tab:compare}
\end{table}

At a finite-distance edge, the way the uplift disappears can change even the sign of a reflected mass (Section~\ref{sec:conditions}). Whether the edge can be reached at all is a separate question. In a Klebanov--Strassler throat with a Kachru--Pearson--Verlinde (KPV) polarization barrier~\cite{Klebanov:2000hb,Kachru:2002gs} and a Kachru--Kallosh--Linde--Trivedi (KKLT) volume modulus~\cite{Kachru:2003aw}, every connecting path must cross the angular barrier while the volume remains free to move. This observation yields an exact minimax criterion for connectivity in the leading factorized two-field model (Section~\ref{sec:throat}). It also shows that both natural one-field reductions can fail: minimizing the energy at each angle can leave the paired domain although a bridge exists, and so can freezing the volume at positive vacuum energy. The explicit type~IIB constructions of Compagnin et al.~\cite{Compagnin:2026pwm} then provide over a million backgrounds in which to apply the pointwise reflection and ask an independent spectral question. None of the 307,771 paired candidates classified as local minima has a perturbatively stable AdS image: every closed-string modulus violates the Breitenlohner--Freedman (BF) bound after reflection. Expressed through the uplift fraction $\Xi_{\rm dS}$ and the visible floor curvature radius $L_{\mathcal B}$, the floor-curvature bound of Ref.~\cite{Guleryuz:2026sba} requires $m_{\rm min}<\frac{3}{2}L_{\mathcal B}^{-1}$ for any stable pair. Across the paired minima of the catalogue, by contrast, $m_{\rm min}^2L_{\mathcal B}^2$ has minimum $16.58$ and median $502$, far above the ceiling $9/4$. A continuation of the uplift across the barrier enters the connectivity test but plays no role in this mass result.

At infinite proper distance the restoration of supersymmetry can supply an extended plateau in the reflected theory. The limiting gravitino mass fixes the plateau height. When this mass is constant along the trajectory, the leading slope measures how rapidly supersymmetry breaking decays with canonical distance: an uplift falling as $T^{-\nu}$ on a hyperbolic modulus gives an attractor with $\alpha_{\rm eff}=\alpha_{\rm kin}/\nu^2$, and the warped anti-brane value $\nu=2$ gives $\alpha_{\rm eff}=1/4$. Section~\ref{sec:infinite} traces this dependence through the primordial spectra in a constrained single-field model and bounds the gravitino propagation speed along its trajectory.

In the seven-chiral truncation of M-theory on $S^7$, five supersymmetric AdS$_4$ vacua and their eleven-dimensional uplifts provide the parent data~\cite{Freund:1980xh,deWit:1986oxb,Warner:1983vz,Fischbacher:2009cj,Comsa:2019rcz,Bobev:2019dik,Pilch:2026ibz}. We take the zero-uplift limit before evolving the four-dimensional reflected theory and follow one direct Bogomol'nyi--Prasad--Sommerfield (BPS) wall from each non-maximal supersymmetric saddle to $SO(8)$~\cite{Ahn:2000mf,Ahn:2001kw,Corrado:2001nv,Bobev:2009ms}. On these solutions the AdS warp-factor derivative and the reflected Hubble rate are the same function of the scalars. The apparent-horizon entropy of the cosmology is therefore twice the running holographic $F$-function of its AdS parent at every point of the flow, and the ordering $F_{\rm UV}>F_{\rm IR}$ of the parent becomes the growth of horizon entropy in forward cosmic time. For the $\mathcal N=2$ $SU(3)\times U(1)$ saddle the resulting entropy growth factor, $3\sqrt3/4$, coincides at large $N_{\rm M2}$ with the ratio of $S^3$ free energies obtained by supersymmetric localization~\cite{Jafferis:2011zi}. The associated scalar dynamics depend on which directions the truncation retains. Only $G_2$ has a single outgoing direction in the fourteen-scalar first-order system, yet both of its in-disk singlets grow under second-order cosmological evolution. Section~\ref{sec:images} derives the entropy relation and shows how the fluctuation spectrum qualifies the first-order picture.

Our main results are the following.
\begin{itemize}[leftmargin=1.6em,itemsep=2pt]
\item \emph{Spectral transfer at a finite edge.} Energy matching alone does not transfer the spectrum. The image of a supersymmetric critical point of the visible floor is stationary only if the uplift gradient vanishes there, and its mass matrix is minus that of the visible floor only if the uplift Hessian also vanishes (Section~\ref{sec:conditions} and Eq.~(\ref{eq:quadcounter})); the full Hessians of $V_\pm$ are opposite by construction.
\item \emph{Connectivity.} An exact minimax criterion decides whether a positive-metric path joins a polarized anti-brane state to the supersymmetric endpoint, Eqs.~(\ref{eq:kpvminimax}) and~(\ref{eq:ds_optimal}). The adiabatic valley ($M=35$) and the fixed-volume path ($M=13$) each miss an existing bridge.
\item \emph{An empty stability window in the type~IIB catalogue.} Among the 307,771 paired minima the lightest squared modulus mass is $25.49\,H_{\rm dS}^2$, more than eleven times the threshold $\frac94H_{\rm dS}^2$ (Table~\ref{tab:census} and Fig.~\ref{fig:landscape}). Equation~(\ref{eq:floorwindow}) expresses the window in units of the floor curvature, where $m_{\rm min}^2L_{\mathcal B}^2$ has minimum $16.58$ and median $502$ against a ceiling strictly below $9/4$.
\item \emph{Plateau slope from the restoration rate.} At an infinite-distance edge with constant gravitino mass, $\alpha_{\rm eff}=\alpha_{\rm kin}/\nu^2$, Eq.~(\ref{eq:alpha}). A trajectory-level bound keeps the longitudinal gravitino speed positive, Eq.~(\ref{eq:csbound}).
\item \emph{Entropy along reflected walls.} The identity $S_{\rm app}=2F_{\rm holo}$ holds on the entire orbit, Eq.~(\ref{eq:flow_entropy}). The first-order exits $(1,2,3,4)$ of the four saddles undercount their growing cosmological modes $(2,3,6,6)$ (Table~\ref{tab:walls}).
\end{itemize}
Table~\ref{tab:compare} summarizes, for each limit, the data that transfer and the assumptions that restrict them.\footnote{We use $M_p=(8\pi G_N)^{-1/2}=1$ unless units are displayed, signature $(-,+,+,+)$, and curvature convention $R_{\rm dS}=+12H^2$.}

\section{Supersymmetric edges and spectral transfer}\label{sec:edges}
\subsection{The paired domain}
To make the analysis self-contained, we derive the goldstino-metric reflection and its paired domain directly from four-dimensional $\mathcal{N}=1$ supergravity~\cite{Freedman:2012zz,Guleryuz:2026sba}. Consider visible chiral multiplets $z^a$ coupled to a nilpotent goldstino multiplet $\Xh$ obeying $\Xh^2=0$, which eliminates its scalar component ($\Xh=0$ on the bosonic locus) while retaining its auxiliary field $F^{\Xh}$ to encode spontaneous supersymmetry breaking~\cite{Komargodski:2009rz}. In the block-diagonal class, the K\"ahler potential $K$ and superpotential $W$ take the form
\begin{equation}\label{eq:KWgen}
K=k(z,\bar z)+h(z,\bar z)\,\Xh\Xhb,\qquad W=w(z)+f(z)\,\Xh,
\end{equation}
where $k$ and $w$ are the K\"ahler potential and holomorphic superpotential of the visible sector, $f$ is the holomorphic goldstino coupling, and $h>0$ is the real positive goldstino K\"ahler metric. We compute the standard $\mathcal N=1$ F-term potential, differentiating with respect to the visible and goldstino multiplets before setting the goldstino scalar to zero. On that locus the K\"ahler metric is block diagonal and the goldstino F-term is set by $D_{\Xh}W=f(z)$. The potential separates into a visible floor and a positive uplift,
\begin{equation}\label{eq:VAB}
V=\mathcal{B}+\frac{\mathcal{A}}{h},\qquad \mathcal{B}=|F_{\rm vis}|^2-3m_{3/2}^2,\qquad \mathcal{A}=e^k|f|^2,
\end{equation}
where the gravitino mass, visible F-term norm, K\"ahler-covariant derivative, goldstino energy, visible K\"ahler metric, and negative-floor curvature radius $L_{\mathcal{B}}$ are given by
\begin{equation}\label{eq:defsVAB}
\begin{aligned}
m_{3/2}&\equiv e^{k/2}|w|,&\qquad |F_{\rm vis}|^2&\equiv e^k k^{a\bar b}D_a w\,\overline{D_b w},&\qquad D_a w&\equiv\partial_a w+(\partial_a k)\,w,\\
U&\equiv\frac{\mathcal{A}}{h},&\qquad k_{a\bar b}&\equiv\partial_a\partial_{\bar b}k,&\qquad \mathcal{B}&\equiv -\frac{3}{L_{\mathcal{B}}^2}\quad(\text{for }\mathcal{B}<0),
\end{aligned}
\end{equation}
with $k^{a\bar b}$ the inverse of the visible K\"ahler metric. We call $\mathcal{B}$ the \emph{floor}: it is the scalar potential of the visible sector alone, equal to $-3m_{3/2}^2$ wherever the visible sector is supersymmetric, and defining the floor curvature radius wherever it is negative. The positive term $U$ is the goldstino supersymmetry-breaking energy, which in flux compactifications models the energy of an uplifting anti-brane.

Holding the visible data $(k,w,f)$ fixed and writing $V_h = \mathcal{B}+\mathcal{A}/h$ for the potential with goldstino metric $h$, requiring $V_{\RR(h)} = -V_h$ uniquely determines the transformed goldstino uplift $U_- \equiv \mathcal{A}/\RR(h) = -2\mathcal{B} - \mathcal{A}/h = -2\mathcal{B} - U_+$, and hence the $\mathbb{Z}_2$ goldstino-metric involution~\cite{Guleryuz:2026sba}
\begin{equation}\label{eq:R}
\RR(h)=\frac{h\,\mathcal{A}}{-2h\,\mathcal{B}-\mathcal{A}},\qquad V_{\RR(h)}=-V_h,\qquad \RR\big(\RR(h)\big)=h.
\end{equation}
Applying the transformation twice restores the original uplift and hence its metric. An unadorned $U$ denotes the parent uplift. For $\mathcal A>0$, both goldstino metrics are positive exactly when the floor is negative and the uplift fraction lies in the interval
\begin{equation}\label{eq:uR}
  0<\uR\equiv\frac{U}{-\mathcal B}<2,\qquad \RR:\ \uR\mapsto2-\uR .
\end{equation}
At a configuration with $\uR=1$, the two goldstino metrics have the same value and both potentials vanish there. Their gradients still obey $dV_-=-dV_+$. The dimensionless order parameter measuring total breaking is
\begin{equation}\label{eq:u}
u\equiv\frac{|F|^2}{3m_{3/2}^2}=1+\frac{V}{3m_{3/2}^2}.
\end{equation}
Here and below we label the original member by $+$ and the reflected member by $-$. The two ratios coincide along a supersymmetric visible floor. With nonzero visible F-terms, $\uR$ still tests positivity, whereas $u$ determines whether supersymmetry is restored. We denote the real scalar kinetic metric by $G_{ij}$, with normalization
\[
 -\tfrac12 G_{ij}\partial\phi^i\partial\phi^j
 = -k_{a\bar b}\partial z^a\partial\bar z^{\bar b}.
\]
At an interior critical point the shared kinetic metric and sign reversal give
\[
  L_{\rm AdS}^{-2}=H_{\rm dS}^2,\qquad
  \mathcal M^2[V_-]=-\mathcal M^2[V_+] .
\]
The reflected gradient vanishes at the same point, and the masses follow from raising an index on the covariant Hessian with the common metric.

\subsection{Limiting energy, derivative transfer, and the BF reflection window}\label{sec:conditions}
We call a limit point $E$ of a field-space path a \emph{supersymmetric edge} if along the path
\begin{equation}\label{eq:edge}
\text{(E1)}\quad u\to 0,\qquad\qquad \text{(E2)}\quad m_{3/2}\to m_E>0,
\end{equation}
where $m_E$ is finite and $E$ is approached through the open paired domain. Condition (E2) is the gravitino-mass stabilization condition of SHS~\cite{Cagan:2025rbc}. It preserves a finite curvature radius even as the supersymmetry-breaking energy disappears. Positivity of the F-term norms implies $U_+\to0$ and $|F_{\rm vis}|^2\to0$. The original potential tends to $-3m_E^2$, setting the AdS radius $L_E=1/m_E$. Its image obeys
\begin{equation}\label{eq:image}
 H_{V,-}^2\equiv V_-/3\ \longrightarrow\ m_E^2 .
\end{equation}
The reflected goldstino energy then approaches twice the magnitude of the AdS vacuum energy. Supersymmetry is restored on the parent side and stays broken in the image. The nilpotent effective field theory (EFT) of the parent requires a nonvanishing goldstino auxiliary field~\cite{Komargodski:2009rz}. Its cutoff is at most of order $U_+^{1/4}$~\cite{Dudas:2016eej}. Thus the endpoint is a limit of bosonic data, and following the parent effective action to arbitrarily small $U_+$ would eventually take it below the curvature scale. 

Whether an edge lies at finite or infinite distance organizes the rest of the paper, so we fix how distance is measured. In SHS the word \emph{horizon} designates a limit of the effective description~\cite{Cagan:2025rbc}. Here field distance is measured by the Einstein-frame kinetic metric of the moving scalars. A finite-length path bounds the geodesic distance from above, whereas a divergent length rules out a finite distance only if every approach diverges. On the one-dimensional constrained manifold of Section~\ref{sec:infinite} the length of the trajectory is the distance. In general, however, a bound on a single geometric modulus does not by itself bound the canonical distance of the full trajectory.\footnote{For the single-modulus bound see Ref.~\cite{Cagan:2025rbc}, Eq.~(6.176). The pole in Eq.~(\ref{eq:pole_metric}) gives a divergent Einstein-frame length.} Two other natural quantities do not supply the missing line element either: the goldstino metric multiplies a field with no independent scalar, and the Euclidean action of a transition measures its dynamical suppression rather than a distance.

For a spatially flat Friedmann--Lema\^itre--Robertson--Walker (FLRW) spacetime, the reflected Hubble rate includes the scalar kinetic energy:
\begin{equation}\label{eq:deficit}
3H_-^2=V_-+Y_-,\qquad Y_-\equiv\frac{1}{2}G_{ij}\dot\phi^i\dot\phi^j,\qquad 3\big(m_{3/2}^2-H_-^2\big)=U_++|F_{\rm vis}|^2-Y_-.
\end{equation}
Only for vanishing limiting kinetic energy does the edge energy fix the physical Hubble radius to $L_E$. Section~\ref{sec:images} gives a rolling trajectory on which the visible F-term and kinetic contributions cancel.

At a finite-distance edge, Eq.~(\ref{eq:edge}) fixes the limiting potential energy, but not the scalar masses. Suppose the retained scalars have a smooth, nondegenerate metric $G_{ij}$ at $E$ and the bosonic potentials extend there with two continuous derivatives. Differentiating $V_-=-\mathcal{B}-U$ with the Levi-Civita covariant derivative $\nabla_k$ of $G_{ij}$ gives $\partial_j V_- = -\partial_j\mathcal{B}-\partial_j U$ and
\begin{equation}\label{eq:endhess}
\mathcal{M}^2[V]^i{}_j \equiv G^{ik}\nabla_k\partial_j V,\qquad
\mathcal{M}^2[V_-](E)=-\mathcal{M}^2[\mathcal{B}](E)-\mathcal{M}^2[U](E).
\end{equation}
These relations give the \emph{spectral transfer conditions}. Let $E$ be a supersymmetric critical point of the visible floor, $\partial_j\mathcal{B}(E)=0$. Its reflected image is stationary, $\partial_j V_-(E)=0$, if and only if the uplift gradient vanishes there, $\partial_j U(E)=0$. Its mass matrix equals the negative of the visible AdS mass matrix if and only if, in addition, the uplift Hessian $\nabla_i\partial_j U$ vanishes at $E$ in every retained direction. Falloff along a single curve constrains only derivatives tangent to that curve. Since the original nilpotent EFT degenerates at $U=0$, these matching conditions govern the continued bosonic action.

To verify concretely that energy matching alone does not transfer the spectrum, consider a quadratic uplift on a punctured flat field space ($k=|z|^2$, canonical real scalars $\hat x = \sqrt{2}\,\mathrm{Re}\,z$, $\hat y = \sqrt{2}\,\mathrm{Im}\,z$ so $|z|^2=\tfrac12(\hat x^2+\hat y^2)$),
\begin{equation}\label{eq:quadcounter}
\begin{aligned}
k&=|z|^2,&\qquad w&=w_0\neq 0,&\qquad U&=3m_E^2|z|^2=\tfrac{3}{2}m_E^2(\hat x^2+\hat y^2),\\
\mathcal{B}&=m_E^2 e^{|z|^2}\big(|z|^2-3\big),&\qquad m_{\mathcal{B}}^2&=-2m_E^2,&\qquad m_-^2&=-m_{\mathcal{B}}^2-m_U^2=-m_E^2.
\end{aligned}
\end{equation}
We realize this choice with $m_E=|w_0|$, constant nonzero $f$, and $h=\mathcal A/U$ on the punctured disk. The floor contributes $-2m_E^2$ and the uplift contributes $3m_E^2$ to the parent squared mass of each real scalar. Both edge conditions hold, and the image is stationary. Its two squared masses are $-m_E^2$. Reflecting the floor alone would give $+2m_E^2$.

When both derivative conditions hold at a stationary edge (or at any interior critical point where $\mathcal{M}^2[V_-]=-\mathcal{M}^2[V_+]$ and $H_{\rm dS}L_{\rm AdS}=1$), we normalize the reflected curvature by
\begin{equation}\label{eq:etadef}
\eta\equiv\frac{m_-^2}{3H_-^2}=-\frac{m^2 L_E^2}{3},
\end{equation}
where $m^2$ is the visible AdS squared mass and the derivatives are evaluated at the stationary image. Requiring simultaneously that a dS critical point be a local minimum ($m_{\rm dS}^2\ge 0$) and that its reflected four-dimensional AdS critical point satisfy the Breitenlohner--Freedman (BF) bound $m_{\rm AdS}^2 L_{\rm AdS}^2 \ge -9/4$~\cite{Breitenlohner:1982jf} under standard reflecting boundary conditions gives, mode by mode, the simultaneous linear stability window~\cite{Guleryuz:2026sba}
\begin{equation}\label{eq:window}
0\le\frac{m_{\rm dS}^2}{H_{\rm dS}^2}\le\frac{9}{4}\qquad\Longleftrightarrow\qquad -\frac{9}{4}\le m^2_{\rm AdS}L_{\rm AdS}^2\le 0,
\end{equation}
with $m_{\rm dS}^2/H_{\rm dS}^2 = m_-^2/H_-^2$ and $L_{\rm AdS}=L_E$ at a zero-uplift edge. Any dS local minimum whose lightest scalar satisfies $m_{\rm dS}^2/H_{\rm dS}^2 > 9/4$ therefore maps to a perturbatively BF-unstable AdS critical point in the reflected theory. A stable pair, by contrast, requires the upper bound for every scalar and hence for the heaviest.
In a finite-distance example it is useful to express $U$ in terms of the remaining proper length $\chi$. For a power law $U=C\chi^n$ with $C>0$, $d^2U/d\chi^2=n(n-1)C\chi^{n-2}$. When $n>2$, both derivatives along the path vanish as $\chi\to0$. The full Hessian in Eq.~(\ref{eq:endhess}) still requires control in each retained direction.

\section{Positive-metric paths to a supersymmetric edge}\label{sec:throat}
In the warped brane-inflation sequence used to motivate SHS, a mobile D3 can annihilate with one member of an anti-D3 stack. The residual stack can then polarize and annihilate against flux~\cite{Cagan:2025rbc,Kachru:2003sx,Kachru:2002gs}. Here it is the second stage that removes the remaining uplift over a finite canonical path length. We ask whether the fields can reach that endpoint from the polarized false vacuum while both goldstino metrics stay positive. The charge $p$ counts the surviving anti-D3-branes, and Minkowski tuning refers to their false vacuum.

\subsection{A barrier criterion for connectivity}\label{sec:criterion}

Let $\sigma$ denote one or more heavy real moduli and $\psi$ a coordinate on the interval $[\psi_{\rm min},\pi]$. Consider a visible floor independent of $\psi$ and a factorized uplift
\begin{equation}\label{eq:factorizeddefs}
 V(\sigma,\psi)=\mathcal B(\sigma)+U_{\rm vac}(\sigma)g(\psi),\qquad
 g(\psi_{\rm min})=1,\qquad g(\pi)=0 .
\end{equation}
We work on a visible patch with $\mathcal A>0$. The function $U_{\rm vac}$ is positive and continuous, and $g$ is continuous with $g>0$ on $[\psi_{\rm min},\pi)$. The false vacuum $(\sigma_v,\psi_{\rm min})$ is a Minkowski minimum. Write $\mathcal I_-$ for the component of $\mathcal B<0$ containing $\sigma_v$. We assume (i) $V(\sigma,\psi_{\rm min})\ge0$ throughout $\mathcal I_-$ and (ii) the heavy-field configuration $\sigma_S$ at the supersymmetric endpoint belongs to that same component. The heavy fields range over a smooth manifold, so points in the component can be joined by a continuous path. An admissible approach meets $\psi=\pi$ only at its terminus. At the terminus we evaluate $\uR$ by continuity.

\paragraph{Connectivity criterion.}
Let $\gamma$ range over continuous paths joining the two endpoints with their heavy fields in $\mathcal I_-$. Then
\begin{equation}\label{eq:kpvminimax}
\begin{aligned}
\uR(\sigma,\psi) &\equiv \frac{U(\sigma,\psi)}{-\mathcal{B}(\sigma)}
= g(\psi)\,\uR(\sigma,\psi_{\rm min})
= g(\psi)\!\left(1+\frac{V(\sigma,\psi_{\rm min})}{-\mathcal{B}(\sigma)}\right), \\
\min_\gamma\,\max_{q\in\gamma}\uR(q) &= g(\psi_{\rm max})
\equiv \max_{\psi\in[\psi_{\rm min},\pi]} g(\psi).
\end{aligned}
\end{equation}
A path with both goldstino metrics positive at every interior point exists if and only if $g(\psi_{\rm max})<2$. This is a criterion for static connectivity in field space. A real-time transition or a tunnelling rate would require additional dynamical information.

To obtain the lower bound, use $U_{\rm vac}=V(\sigma,\psi_{\rm min})-\mathcal B$ in Eq.~(\ref{eq:uR}). The parenthesis in Eq.~(\ref{eq:kpvminimax}) is at least one by assumption (i). Every path crosses an angle of maximum $g$, including paths whose angular coordinate turns around. Leaving $\mathcal I_-$ offers no positive-metric alternative. Before reaching any point with $\mathcal B=0$ and positive uplift, the path would already have crossed $\uR=2$.

To attain the upper bound, first hold the heavy fields fixed. At $\sigma=\sigma_v$, Minkowski tuning sets the parenthesis to one across the barrier. Choose a compact path from $\sigma_v$ to $\sigma_S$ inside $\mathcal I_-$. The ratio $U_{\rm vac}/(-\mathcal B)$ is bounded on this path. Since $g(\psi)\to0$, one can traverse the entire heavy-field path at a fixed angle sufficiently close to $\pi$ without exceeding $g(\psi_{\rm max})$, then complete the angular approach at $\sigma_S$. The construction also covers several heavy moduli. A deeper fixed-angle AdS pocket would remove the inequality used to prove the lower bound. At equality, the angular maximum already touches the excluded boundary of the paired domain.

\subsection{Anti-brane polarization coupled to the KKLT volume}\label{sec:kklt}
In KKLT with a nilpotent anti-D3-brane uplift \cite{Kachru:2003aw,Ferrara:2014kva,Kallosh:2014wsa}, written in the notation of Ref.~\cite{Guleryuz:2026sba},
\begin{equation}\label{eq:KKLT}
K=-3\ln\big(T+\bar T-\Xh\Xhb\big),\qquad W=W_0+Ae^{-aT}+\mu^2\Xh,
\end{equation}
where $T=\sigma+i\theta$ is the K\"ahler volume modulus and $W_0$, $A$, $a$, and $\mu$ are real constants. By nilpotency of $\Xh$, this fits Eq.~(\ref{eq:KWgen}) with visible K\"ahler potential $-3\ln(T+\bar T)$ and goldstino metric $3/(T+\bar T)$. At zero axion, the visible floor and anti-brane uplift energy are
\begin{equation}\label{eq:kkltB}
\mathcal{B}(\sigma)=\frac{aAe^{-a\sigma}}{2\sigma^2}\left[Ae^{-a\sigma}\left(1+\frac{a\sigma}{3}\right)+W_0\right],\qquad U(\sigma)=\frac{\mu^4}{12\sigma^2}.
\end{equation}
We use $W_0=-10^{-4}$, $A=1$ and $a=0.1$. The supersymmetric zero-axion minimum is at $\sigma_S\simeq113.6$, where $D_TW=0$ and $m_E\simeq2.58\times10^{-8}M_p$. Tuning the false vacuum to Minkowski gives $\sigma_v\simeq114.4$.

A stack of $p$ anti-D3-branes at the tip of a KS throat carrying $M$ units of Ramond--Ramond (RR) three-form flux puffs up via the Myers effect into a spherical NS5-brane wrapping an $S^2$ at polar angle $\psi$ of the tip $S^3$ \cite{Kachru:2002gs}. At small angles it sits in a metastable false vacuum, while crossing the equator to $\psi=\pi$ converts it into $M-p$ supersymmetric D3-branes with zero uplift energy. Measured in units of $MT_3$ (with $T_3$ the D3-brane tension)\footnote{In terms of the string coupling $g_s$ and squared string length $\alpha'$, the D3-brane tension is $T_3=[(2\pi)^3 g_s \alpha'^2]^{-1}$.} and stripped of the warp factor, the KPV probe energy is
\begin{equation}\label{eq:VKPV}
V_{\rm KPV}(\psi)=V_2(\psi)-\frac{2\psi-\sin 2\psi}{2\pi}+\frac{p}{M},\qquad
V_2(\psi)=\frac{1}{\pi}\sqrt{b_0^4\sin^4\psi+\left(\frac{\pi p}{M}-\psi+\frac{1}{2}\sin 2\psi\right)^2},
\end{equation}
with KS background constant $b_0^2\simeq 0.93266$ \cite{Kachru:2002gs}. It equals $2p/M$ at the north pole and vanishes at the south pole; for $p/M<0.0805$, a metastable polarized minimum exists at $\psi_{\rm min}>0$, separated from $\psi=\pi$ by a barrier maximum at $\psi_{\rm max}$. Because the angular kinetic metric is proportional to $V_2$ \cite{Kachru:2002gs}, which stays finite and positive at $\psi=\pi$, the supersymmetric configuration lies at finite proper distance $\chi$, with the quartic approach
\begin{equation}\label{eq:quartic}
V_{\rm KPV}(\psi)\simeq\frac{b_0^4\,(\pi-\psi)^4}{2\pi^2(1-p/M)}\ \propto\ \chi^4,
\end{equation}
where $\chi$ measures distance from the polar endpoint. The coefficient is positive on the metastable branch.
To couple the probe to the KKLT floor at zero axion, let $\mathcal{V}$ denote the internal Calabi--Yau volume, $g_s$ the string coupling, $\alpha'$ the squared string length, $R_{S^3}$ the proper radius of the tip three-sphere, and $\omega(\sigma)$ the Einstein-frame redshift converting local proper energy at the tip to four-dimensional Einstein units. At fixed throat flux, conifold deformation, and dilaton, the bulk Weyl factor contributes $\mathcal{V}^{-2}$ while strong warping contributes $\mathcal{V}^{2/3}$ \cite{Blumenhagen:2019qcg}, giving
\begin{equation}\label{eq:redshiftscale}
R_{S^3}=b_0\sqrt{g_s M\alpha'},\qquad \omega^4\propto\mathcal{V}^{-4/3}\propto\sigma^{-2},\qquad U(\sigma,\psi)=MT_3\omega^4 V_{\rm KPV}(\psi).
\end{equation}
Normalizing the uplift at the false minimum to match Eq.~(\ref{eq:kkltB}) yields
\begin{equation}\label{eq:UKPV}
h(\sigma,\psi)=\frac{3}{2\sigma}\,\frac{V_{\rm KPV}(\psi_{\rm min})}{V_{\rm KPV}(\psi)},\qquad V(\sigma,\psi)=\mathcal{B}(\sigma)+\frac{\mu^4}{12\sigma^2}\,\frac{V_{\rm KPV}(\psi)}{V_{\rm KPV}(\psi_{\rm min})}.
\end{equation}
The probe NS5 worldvolume realizes supersymmetry nonlinearly to leading order at the false minimum and linearly at the supersymmetric endpoint \cite{Aalsma:2017ulu}, with a manifestly supersymmetric embedding including its tower in Ref.~\cite{Aalsma:2018pll}. On the open patch where the goldstino constraint is regular, Eq.~(\ref{eq:UKPV}) can be formulated using a chiral field $\Psi$ obeying the orthogonal nilpotent constraint $\Xh(\Psi-\bar\Psi)=0$ \cite{Ferrara:2015tyn,Carrasco:2015iij}---which projects out the imaginary scalar, its fermion partner, and its auxiliary field, leaving $\psi=\mathrm{Re}\,\Psi$ as a single real scalar---keeping the superpotential independent of $\Psi$ and shifting the visible K\"ahler potential by
\begin{equation}\label{eq:orthKPV}
\Delta k = -\frac{1}{4}\,G_{\psi\psi}(\sigma,\mathrm{Re}\,\Psi)\,(\Psi-\bar\Psi)^2,\qquad K_{\Psi\bar\Psi}\big|_{\rm real}=\frac{1}{2}G_{\psi\psi},\qquad K_{T\bar\Psi}\big|_{\rm real}=0,
\end{equation}
where $G_{\psi\psi}$ is the probe angular metric derived below.

With $g=V_{\rm KPV}(\psi)/V_{\rm KPV}(\psi_{\rm min})$, Eq.~(\ref{eq:UKPV}) has exactly the form of Eq.~(\ref{eq:factorizeddefs}). We can check the two hypotheses explicitly. The KKLT floor stays negative between $\sigma_v$ and $\sigma_S$. For $x=a\sigma$, the derivative of $\sigma^2 V(\sigma,\psi_{\rm min})$ has the opposite sign to
\begin{equation}\label{eq:Pprime}
W_0 + A e^{-x}\left(\frac{5+2x}{3}\right).
\end{equation}
This expression decreases through zero at $x=a\sigma_v$, where Minkowski tuning makes $\sigma^2 V$ vanish. Consequently $V(\sigma,\psi_{\rm min})\ge0$ throughout the positive-volume region.

The maximum of $g$ can be located without integrating a heavy-field trajectory. The first relation below holds identically in $\psi$, and the second holds at either angular extremum of Eq.~(\ref{eq:VKPV}), where $\partial_\psi V_{\rm KPV}=0$:
\begin{equation}\label{eq:kpvmono}
\frac{\partial \ln V_{\rm KPV}}{\partial(p/M)}=\frac{1}{V_2},\qquad 2\pi V_2=\tan\psi+(b_0^4-1)\sin\psi\cos\psi,\qquad \frac{d\ln g(\psi_{\rm max})}{d(p/M)}<0.
\end{equation}
At an extremum the total charge derivative of $\ln V_{\rm KPV}$ therefore equals the partial one. The right-hand side of the second relation is negative in the second quadrant, so both extrema lie in the first, where it increases with $\psi$. Hence $1/V_2$ is smaller at the barrier than at the false minimum, giving the last inequality, and the lower endpoint of the connectivity window is unique. Numerically the barrier ratio reaches two at $q_{\rm c}\simeq0.02838$, and the false minimum and barrier merge at $q_{\rm merge}\simeq0.0805$.

\begin{figure}[!htb]
\centering
\includegraphics[width=\textwidth]{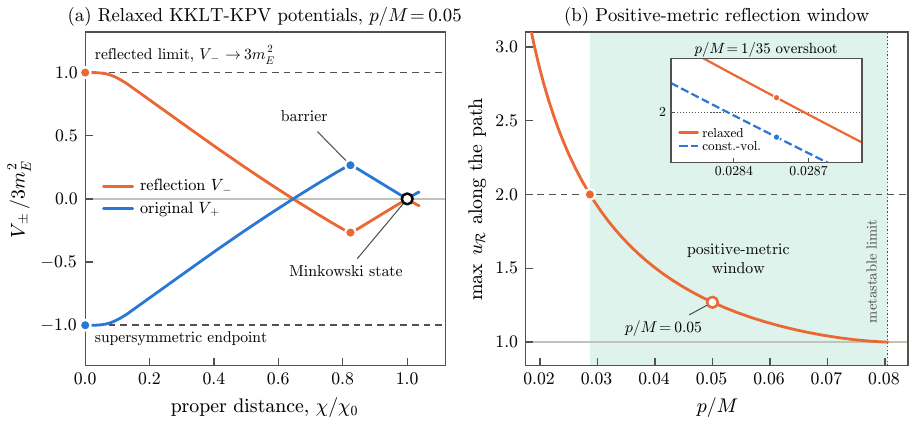}
\caption{KKLT--KPV polarization probes ($W_0=-10^{-4}$, $A=1$, $a=0.1$). (a) For $g_s=0.1$ and $M=200$, we plot the relaxed potentials $V_+$ (blue) and $V_-=-V_+$ (orange) in units of $3m_E^2$ against normalized two-field proper distance $\chi/\chi_0$ from Eq.~(\ref{eq:kpvlength}) at $p/M=0.05$; the open circle marks the Minkowski state and filled dots mark the barrier and supersymmetric endpoint. (b) Peak valley uplift fraction $\max\uR$ as a continuous function of $p/M$, showing the shaded positive-metric window~(\ref{eq:windowKPV}), the dotted metastable limit, the filled orange circle at $\max\uR=2$ ($p/M\simeq 0.0287$), and the open circle at $p/M=0.05$ ($\max\uR\simeq 1.27$). The inset resolves the $p/M=1/35$ overshoot between the relaxed valley (solid orange, $2.007$) and the constant-volume bridge (dashed blue, $1.988$).}
\label{fig:finite}
\end{figure}

\paragraph{What the adiabatic valley tests.}
Let $\sigma_*(\psi)$ solve $\partial_\sigma V=0$ on the branch of local volume minima connected to the false vacuum. When the branch reaches the barrier, its minimum shifts away from $\sigma_v$, incurring a positive fixed-angle cost $V(\sigma_*,\psi_{\rm min})$. Equation~(\ref{eq:kpvminimax}) then increases the uplift fraction. This effect persists for a heavy volume modulus. The angular excursion changes the potential at fixed volume by $(g(\psi)-1)U_{\rm vac}(\sigma)$. Linearizing the stationarity condition on the displaced valley gives
\[
  \sigma_*-\sigma_v\simeq
  -\frac{(g(\psi)-1)G^{\sigma\sigma}U_{\rm vac}'(\sigma_v)}{m_\sigma^2},
  \qquad m_\sigma^2=G^{\sigma\sigma}\partial_\sigma^2 V(\sigma_v,\psi_{\rm min}) .
\]
The fixed-angle cost at the old polarization minimum is quadratic in this displacement. Dividing it by the magnitude of the floor, approximated by $U_{\rm vac}(\sigma_v)$, gives the leading overshoot,
\begin{equation}\label{eq:valley_overshoot}
\begin{aligned}
\Delta\uR^{\rm valley} &\equiv \uR\big(\sigma_*(\psi_{\rm max}),\psi_{\rm max}\big)-g(\psi_{\rm max}), \\
\frac{\Delta\uR^{\rm valley}}{g(\psi_{\rm max})}
&\simeq \frac{\big(g(\psi_{\rm max})-1\big)^2}{2}\,\frac{G^{\sigma\sigma}\big(\partial_\sigma U_{\rm vac}(\sigma_v)\big)^2}{U_{\rm vac}(\sigma_v)\,m_\sigma^2} \\
&\xrightarrow{\text{KKLT}}\;
\frac{4}{3}\big(g(\psi_{\rm max})-1\big)^2\frac{U_{\rm vac}(\sigma_v)}{m_\sigma^2}
\simeq 4\big(g(\psi_{\rm max})-1\big)^2\frac{m_{3/2}^2}{m_\sigma^2},
\end{aligned}
\end{equation}
using $G^{\sigma\sigma}=2\sigma^2/3$ and $U_{\rm vac}\propto\sigma^{-2}$. At our KKLT benchmark ($W_0=-10^{-4}$, $A=1$, $x_S\equiv a\sigma_S\simeq 11.36$), direct minimization gives the more restrictive valley window
\begin{equation}\label{eq:windowKPV}
  q_{\rm v}<p/M<q_{\rm merge},\qquad q_{\rm v}\simeq0.02868,\quad q_{\rm merge}\simeq0.0805,
\end{equation}
where the lower endpoint is the valley crossing and the upper endpoint is the merger. Figure~\ref{fig:finite} resolves the difference between the two lower thresholds. At $p/M=1/35$, the constant-volume bridge reaches $\max\uR\simeq1.988$, whereas the adiabatic valley reaches $2.007$. The same false vacuum and supersymmetric endpoint thus admit a positive-metric connection in the two-field theory even though the one-field valley crosses the metric boundary. The fractional excess shrinks with $m_{3/2}^2/m_\sigma^2$, but on opposite sides of a strict inequality it changes the existence test.

At Minkowski tuning with a single anti-D3-brane ($p=1$), metastability requires $M\ge13$, and the two-field connectivity criterion restricts the allowed integers to $13\le M\le35$, independently of $x_S$. The adiabatic criterion also depends on the volume hierarchy. Let $x_{34}\simeq6.56$ and $x_{35}\simeq14.04$ denote the values of $x_S$ at which the valley touches $\uR=2$ at the angular barrier for the indicated flux. Between these crossings, $M=35$ is the only integer for which the valley exceeds two while a two-field bridge survives. The corresponding values of $|W_0|/A$ lie between $10^{-5.08}$ and $10^{-2.12}$. At $x_S=x_{35}$ the $M=35$ valley just touches the excluded boundary. Above this crossing every integer admitting a bridge also admits a positive-metric valley.

At smaller $x_S$ the local volume minimum can disappear during polarization. For example, at $x_S=2$ and $M=34$, solving $\partial_\sigma V=\partial_\sigma^2 V=0$ gives a fold at $a\sigma\simeq2.910$ and $g\simeq1.497$, before the angular barrier at $g_{\max}\simeq1.939$. The uplift fraction increases to only $\uR\simeq1.832$ before the branch ends. Brown and DeWolfe studied the loss of the local volume minimum during brane/flux annihilation in a potential with a polarization-dependent nonperturbative prefactor~\cite{Brown:2009yb} (see their Section~5.1). For the factorized uplift in Eq.~(\ref{eq:UKPV}), Eq.~(\ref{eq:kpvminimax}) tests positivity along all continuous paths, including those that leave the volume minimum. The $M=35$ split is an example within the leading two-field model. The explicit type~IIB constructions discussed below have smaller throat flux.

At positive vacuum energy, define $\Xi_v=\uR(\sigma_v,\psi_{\rm min})$ for the polarized starting state of Eq.~(\ref{eq:UKPV}). For the type~IIB examples of Ref.~\cite{Compagnin:2026pwm}, write $\Xi_{\rm dS}=V_{\rm up}/|V_F|$ on the negative-floor branch. Identifying $\Xi_v$ with $\Xi_{\rm dS}$ matches the quoted uplift at the polarized minimum. Ref.~\cite{Compagnin:2026pwm} evaluates the KPV potential at the unpolarized origin. Section~\ref{sec:census} applies both prescriptions with their respective starting angles. In the polarized model the fixed-volume barrier stays in the paired domain precisely when
\begin{equation}\label{eq:ds_xi_bound}
g(\psi_{\rm max})\,\Xi_v < 2
\qquad\Longleftrightarrow\qquad
\Xi_v < \Xi_{\rm max}(M) \equiv \frac{2}{g(\psi_{\rm max})} .
\end{equation}
The ceiling decreases from $1.985$ at $M=13$ to $1.006$ at $M=35$. Equation~(\ref{eq:ds_xi_bound}) suffices for a static two-field connection because the volume can move to $\sigma_S$ arbitrarily close to $\psi=\pi$, where $g$ tends to zero.

Allowing the volume to move before the barrier can lower the maximum uplift fraction. Define the uplift fraction of the polarized state at volume $\sigma$ and the barrier ratio,
\[
 r(\sigma)\equiv\uR(\sigma,\psi_{\rm min})=\frac{U_{\rm vac}(\sigma)}{-\mathcal B(\sigma)},\qquad
 g_{\max}=g(\psi_{\rm max}),
\]
so that $\Xi_v=r(\sigma_v)$.
Every admissible path in $\mathcal I_-$ starts at $\Xi_v$ and crosses the barrier angle. Its peak is at least the larger of the starting fraction and $g_{\max}\inf_{\mathcal I_-} r$. In the leading single-volume KKLT model, this bound is attained. On the zero-axion branch with $A,a>0$ and $W_0<0$, the inverse ratio is proportional to
\[
  \frac{1}{r(\sigma)}\propto |W_0|e^{-x}-A(1+x/3)e^{-2x},\qquad x=a\sigma .
\]
Its derivative has the sign of Eq.~(\ref{eq:Pprime}) and changes from positive to negative just once, at the Minkowski-tuned volume $\sigma_{\rm M}$. Starting from $\sigma_v$ at the polarized minimum, one can move toward $\sigma_{\rm M}$ with a monotonically decreasing $r$. The path then crosses the barrier at $\sigma_{\rm M}$ and makes the bounded volume displacement to $\sigma_S$ sufficiently close to annihilation, where the uplift is arbitrarily small. This gives the exact static optimum,
\begin{equation}\label{eq:ds_optimal}
 \min_\gamma\max_{q\in\gamma}\uR(q)
 = \max\!\left\{\Xi_v,\; g_{\max}\,r(\sigma_{\rm M})\right\}.
\end{equation}
A positive-metric path exists if and only if the right-hand side is strictly below two. At Minkowski tuning both $\Xi_v$ and $r(\sigma_{\rm M})$ equal one, recovering Eq.~(\ref{eq:kpvminimax}). For $M=13$, $p=1$ and an uplift coefficient $\mu^4/12$ equal to $1.97$ times its Minkowski value at our benchmark, the two entries in Eq.~(\ref{eq:ds_optimal}) are $1.9881$ and $1.9852$. Holding the volume at $\sigma_v$ gives a peak of $2.0034$. The optimized path stays inside the paired domain. At $M=35$ the adiabatic valley missed the bridge. Here at $M=13$ it is the fixed-volume path that misses it. Applying this optimization to the explicit compactifications would require their uplift and visible floor away from each candidate vacuum.

\subsection{Endpoint masses and probe control}\label{sec:kpvcontrol}
The proper length along the relaxed curve receives contributions from volume motion and NS5 polarization. In the Dirac--Born--Infeld expansion, the angular kinetic term contains the local tension $\mathcal T_0 V_2$ times $R_{S^3}^2/\omega^2$. Thus
\begin{equation}\label{eq:kpvmetric}
\begin{aligned}
\mathcal{T}_0(\sigma)&\equiv MT_3\omega^4=\frac{\mu^4}{12\sigma^2 V_{\rm KPV}(\psi_{\rm min})},&\qquad U(\sigma,0)&=\frac{2p}{M}\,\mathcal{T}_0(\sigma),\\
m_{\rm tip}(\sigma)&\equiv\omega/R_{S^3},&\qquad G_{\psi\psi}&=\mathcal T_0 V_2/m_{\rm tip}^2 .
\end{aligned}
\end{equation}
The pullback to the volume minimum is
\begin{equation}\label{eq:kpvlength}
d\ell^2=\left[G_{\psi\psi}(\sigma_*,\psi)+\frac{3}{2}\left(\frac{d\ln\sigma_*}{d\psi}\right)^2\right]d\psi^2,\qquad \chi(\psi)=\int_\psi^\pi d\ell.
\end{equation}
At $p/M=0.05$, $g_s=0.1$ and $M=200$, the distance from the false vacuum is $\chi_0\simeq0.016M_p$. Near the pole, volume stationarity gives $\sigma_*-\sigma_S=O((\pi-\psi)^4)$ and $G_{\psi\psi}$ tends to a positive constant. The quartic power in Eq.~(\ref{eq:quartic}) therefore also holds in canonical distance.

At $E=(\sigma_S,0,\pi)$, the KPV uplift vanishes quartically in the angle, with a smooth volume prefactor and no axion dependence. Its gradient and covariant Hessian thus vanish in all three retained directions. Here $H_-=m_E$. Evaluating Eqs.~(\ref{eq:KKLT}) and~(\ref{eq:etadef}) at the supersymmetric volume $x_S\simeq11.36$ gives the reflected masses~\cite{Guleryuz:2026sba},
\begin{equation}\label{eq:etaimage}
\begin{aligned}
m_\sigma^2 L_E^2 &= 2(x_S+2)(2x_S+1), & \qquad \eta_\sigma &= -\frac{2}{3}(x_S+2)(2x_S+1)\simeq -211,\\
m_\theta^2 L_E^2 &= 2x_S(2x_S+3), & \qquad \eta_\theta &= -\frac{2}{3}x_S(2x_S+3)\simeq -195.
\end{aligned}
\end{equation}
The KKLT floor has a strict local minimum in the volume and axion, and $U\ge0$ vanishes at $\psi=\pi$. The continued reflected potential $V_-=-\mathcal B-U$ thus has a degenerate local maximum at the boundary in the retained $(\sigma,\theta,\psi)$ sector. It decreases quadratically in both moduli and as $-C\chi^4$, $C>0$, along the polarization angle.

The approach also clarifies which scale vanishes with the uplift. A fourth-root law appears in two comparisons that should not be conflated. Comparing tips at different redshifts with flux, coupling and brane number fixed, the anti-D3 energy redshifts as $\omega^4$ while a tip KK mass redshifts as $\omega$, so the KK mass scales as $U^{1/4}$. During polarization at fixed tip geometry, by contrast, the tip KK mass stays finite while $U\to0$. The fourth-root law then applies instead to the curvature of the uplift along the probe, $\mu_U\equiv\sqrt{d^2U/d\chi^2}\propto U^{1/4}$.

More generally, the two derivatives of $U\propto\chi^n$ give $\mu_U\propto U^{1/2-1/n}$ on a canonical approach with $n>1$. In the KPV example the tension term left after charge cancellation is proportional to the squared area of the shrinking two-sphere, giving $n=4$. In the three-dimensional anti-M2 probe of Klebanov and Pufu, the M5 wraps a shrinking three-sphere and the corresponding square gives $n=6$ and $\mu_U\propto U^{1/3}$~\cite{Klebanov:2010qs}. These exponents describe the probe geometries. For $n=2$, as in Eq.~(\ref{eq:quadcounter}), the uplift curvature stays finite and nonzero. Each of these scalings concerns the direction of approach. A mass spectrum still requires the covariant Hessian in all retained directions.

\paragraph{Probe control.} The threshold results above, and the barrier tests of Section~\ref{sec:census}, use the leading probe potential. Its reliability depends on how well the probe resolves the false vacuum, which the polarized sphere radius and the angular mass measure,
\begin{equation}\label{eq:kpvcontrol}
\frac{R_{S^2}}{\sqrt{\alpha'}}=b_0\sqrt{g_s M}\,\sin\psi_{\rm min},\qquad \frac{m_\psi^2}{m_{\rm tip}^2}=\frac{V_{\rm KPV}''(\psi_{\rm min})}{V_2(\psi_{\rm min})}.
\end{equation}
At $p=6$, $M=210$, $g_s=2/21$, the example $p/M=1/35$ has $g_sM=20$, $R_{S^2}/\sqrt{\alpha'}\simeq0.90$ and $m_\psi/m_{\rm tip}\simeq2.82$. The polarization state is thus already sensitive to string-scale structure at the false minimum, and the sphere shrinks across the transition. Higher worldvolume curvature corrections can shift the barrier, and a compact realization must also match the flux change~\cite{Frey:2003dm,Hebecker:2022zme,Schreyer:2022len,Schreyer:2024pml}. The threshold separation in Fig.~\ref{fig:finite} is therefore a statement about the specified leading potential and does not carry its sub-percent precision to a compact throat. The same caveat applies to the explicit compactifications of Section~\ref{sec:census}, whose polarized spheres are mostly sub-stringy, and to all barrier tests there, which hold the closed-string moduli fixed. Both scale ratios in Eq.~(\ref{eq:kpvcontrol}) are necessary rather than sufficient diagnostics. None of these caveats affects the reflected spectra of Section~\ref{sec:census}, which use only stationary data.

\subsection{Pointwise reflection in the type~IIB landscape}\label{sec:census}
Table~\ref{tab:landscape} applies the connectivity and probe diagnostics to the six examples discussed explicitly in Ref.~\cite{Compagnin:2026pwm}. At $M=13$ the larger polarization angle allows the wrapped radius to barely exceed the string length in Examples~1 and~2, while the angular mass remains at the warped KK scale. The other four radii are sub-stringy. Example~2 provides an explicit value of the uplift fraction. With matching at the polarized minimum it stays well below the two-metric ceiling across the barrier. The effect of matching at the unpolarized origin is discussed below.

\begin{table}[!htb]
\centering
\small
\setlength{\tabcolsep}{3.2pt}
\renewcommand{\arraystretch}{1.16}
\begin{adjustbox}{max width=\linewidth}
\begin{tabular}{@{}lcccccc@{}}
\toprule
Example~\cite{Compagnin:2026pwm} & $M$ & $g_s M$ & $g(\psi_{\rm max})$ & $\Xi_{\rm max}$ & $R_{S^2}/\sqrt{\alpha'}$ & $m_\psi/m_{\rm tip}$\\
\midrule
Ex.~1 (AAB) & $13$ & $3.449$ & $1.0077$ & $1.985$ & $1.11$ & $1.09$\\
Ex.~2 (BAA) & $13$ & $2.965$ & $1.0077$ & $1.985$ & $1.03$ & $1.09$\\
Ex.~3 (ABA) & $16$ & $1.073$ & $1.1014$ & $1.816$ & $0.47$ & $1.93$\\
Ex.~4 (BAA) & $13$ & $2.093$ & $1.0077$ & $1.985$ & $0.86$ & $1.09$\\
Ex.~5 (BBB) & $14$ & $2.329$ & $1.0328$ & $1.937$ & $0.82$ & $1.50$\\
Ex.~6 (BAA) & $16$ & $1.135$ & $1.1014$ & $1.816$ & $0.48$ & $1.93$\\
\bottomrule
\end{tabular}
\end{adjustbox}
\caption{Connectivity and KPV probe-control diagnostics from Eqs.~(\ref{eq:ds_xi_bound}) and~(\ref{eq:kpvcontrol}) evaluated on the six explicit $p=1$ candidate dS vacua of Ref.~\cite{Compagnin:2026pwm}, using their uplifted throat values of $g_s M$. The ceiling $\Xi_{\rm max}=2/g(\psi_{\rm max})$ uses the polarized-minimum normalization and fixed closed-string moduli. Only Example~2 prints $\Xi_{\rm dS}$ explicitly in Ref.~\cite{Compagnin:2026pwm} ($\Xi_{\rm dS}=1.027$), yielding $g(\psi_{\rm max})\,\Xi_{\rm dS}=1.035<2$ under the $\psi_{\rm min}$ normalization of Eq.~(\ref{eq:UKPV}).}
\label{tab:landscape}
\end{table}

\begin{figure}[!htb]
\centering
\includegraphics[width=\textwidth]{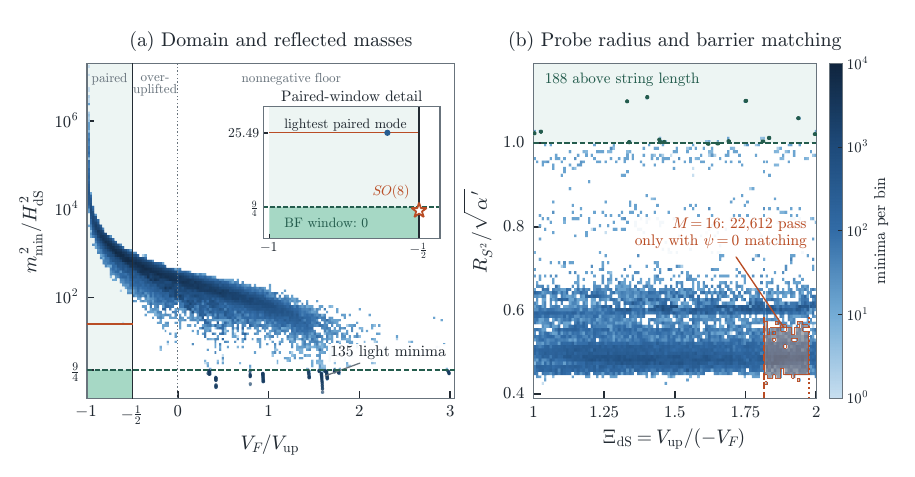}
\caption{Pointwise reflection and polarization-barrier diagnostics for the type~IIB constructions of Ref.~\cite{Compagnin:2026pwm}. Blue gives the count per bin on a logarithmic color scale. (a) All 1,133,397 candidates classified as local minima. The inset resolves the lower end of the paired strip on the same axes. The green region combines positive metrics with the BF condition on the lightest mode and contains no sampled minima. The orange line marks the lowest paired mass ratio, $25.49$, at the blue point in the inset. The open star is the limiting $SO(8)$ image of Section~\ref{sec:images}. Its mass ratio is $2$ and its uplift is $U_-=-2\mathcal B$, so it lies at $V_F/V_{\rm up}=-1/2$. (b) The 307,771 paired minima. The orange outline encloses the occupied bins of 22,612 examples at $M=16$ that pass only with unpolarized matching. The dashed and dotted vertical lines mark the polarized and unpolarized ceilings, $1.816$ and $1.974$. Green points have a wrapped radius above the string length.}
\label{fig:landscape}
\end{figure}

The type~IIB constructions of Ref.~\cite{Compagnin:2026pwm} supply 1,159,086 candidate backgrounds. Figure~\ref{fig:landscape} shows where the reflection is defined and what the KPV continuation adds. Table~\ref{tab:census} uses the classifications assigned in the leading effective theory. Of the candidates, 1,133,397 are classified as local dS minima and 25,689 have unresolved stationarity. In this subsection, minima refer to the first group.\footnote{The two labels in the source data~\cite{Compagnin:2026data} are \texttt{dS\_local\_minimum} and \texttt{unresolved\_stationarity}. All candidates have $p=1$. For $M=13,\dots,17$, the respective multiplicities are 221,586, 151,165, 535, 785,789 and 11.}

\paragraph{Pointwise domain and spectra.}
Figure~\ref{fig:landscape}(a) puts metric positivity and the scalar stability test on the same axes, and its inset resolves the gap between the BF threshold and the lightest paired modulus. The sign reversal acts on the full covariant Hessian at a stationary minimum, so the lightest closed-string modulus already decides the outcome:
\[
  m_{\rm AdS}^2 L_{\rm AdS}^2=-\frac{m_{\rm dS}^2}{H_{\rm dS}^2},
  \qquad
  \min_{\text{paired minima}}\frac{m_{\rm min}^2}{H_{\rm dS}^2}
  \simeq 25.49 > \frac94 .
\]
Every closed-string modulus at each of the 307,771 paired minima therefore violates the BF bound after reflection, and even the lightest misses the window by a factor of $11.3$. The simultaneous stability window~(\ref{eq:window}) is thus empty in this catalogue: no classified minimum has a perturbatively stable AdS partner, and the 4,806 paired candidates with unresolved stationarity would fail the same test if stationary (Table~\ref{tab:census}). Of all candidates, 437,838 have a nonnegative floor and 408,671 are over-uplifted on a negative floor.\footnote{The nonnegative-floor group contains 428,307 classified minima and 9,531 unresolved points. The over-uplifted group contains 397,319 classified minima and 11,352 unresolved points. In the paired domain the median uplift fraction is $1.464$ for classified minima and $1.499$ for unresolved candidates.} 

The empty window has a simple origin. On the negative-floor branch the Hubble rate obeys $3H_{\rm dS}^2=|V_F|(\Xi_{\rm dS}-1)$. Writing the floor-curvature bound of Ref.~\cite{Guleryuz:2026sba} in terms of the floor radius $L_{\mathcal B}$ of Eq.~(\ref{eq:defsVAB}) and the uplift fraction $\Xi_{\rm dS}$ gives
\begin{equation}\label{eq:floorwindow}
  H_{\rm dS}^2L_{\mathcal B}^2=\Xi_{\rm dS}-1,\qquad
  0\le m_{\rm min}^2L_{\mathcal B}^2\le\frac94\,(\Xi_{\rm dS}-1)<\frac94 .
\end{equation}
At a catalogue minimum the visible floor is not itself stationary, so $L_{\mathcal B}$ is a comparison length set by the local value of $V_F$ rather than the radius of an AdS vacuum. Because the reflection reverses every mass, the window applies to each scalar separately. Equation~(\ref{eq:floorwindow}) states it for the lightest modulus, which decides exclusion: a stable pair requires $m_{\rm min}\le\frac32\sqrt{\Xi_{\rm dS}-1}\,L_{\mathcal B}^{-1}<\frac32 L_{\mathcal B}^{-1}$, with a margin that shrinks near Minkowski tuning, where the uplift cancels most of the floor energy, and the same bound for every heavier modulus. Controlled moduli stabilization does the opposite: in the single-modulus KKLT model, Eq.~(\ref{eq:etaimage}) and Ref.~\cite{Guleryuz:2026sba} give $m_\sigma^2L_{\mathcal B}^2$ of order $4x_S^2$ across the paired uplift branch, so the instanton-control condition $x_S\gg1$ places the reflected image far outside the window. Evaluating $m_{\rm min}^2L_{\mathcal B}^2=(m_{\rm min}^2/H_{\rm dS}^2)(\Xi_{\rm dS}-1)$ across all 307,771 paired minima gives median $502$, comparable to the single-modulus KKLT scale, and minimum $16.58$ (Table~\ref{tab:census}); all but eight exceed $100$. Since $\Xi_{\rm dS}-1<1$ on the paired domain, Eq.~(\ref{eq:floorwindow}) gives $m_{\rm min}^2/H_{\rm dS}^2>m_{\rm min}^2L_{\mathcal B}^2>16.57>\frac94$: the violation persists without any near-Minkowski enhancement of $1/H_{\rm dS}^2$, by more than a factor of seven. The 135 light minima with $m_{\rm min}^2/H_{\rm dS}^2\le\frac94$ all have a positive visible floor, where no near-cancellation suppresses $H_{\rm dS}$ and the reflection is not defined.

\paragraph{Continuing the uplift across the barrier.}
The off-point test adds a choice of matching angle at fixed closed-string moduli. Matching at the polarized minimum as in Eq.~(\ref{eq:UKPV}) gives the domain from that minimum to annihilation. Matching at the unpolarized origin, as prescribed below Eq.~(3.26) of Ref.~\cite{Compagnin:2026pwm}, includes the approach to the polarized minimum. In the two prescriptions the peak uplift fractions are, respectively,
\[
   g(\psi_{\rm max})\,\Xi_{\rm dS},\qquad
   \Xi_{\rm dS}\max_{0\le\psi\le\pi}
         \frac{V_{\rm KPV}(\psi)}{V_{\rm KPV}(0)} .
\]
The criterion is that the appropriate peak stay below two. In Example~2 the first prescription preserves the positive energy of the polarized state, whereas the second drives its energy negative at fixed volume. Both pass the two-metric test.\footnote{For the $M=13$ throat of Example~2, the polarization minimum and barrier have $V_{\rm KPV}/V_{\rm KPV}(0)$ equal to $0.8747$ and $0.8814$, respectively. With the unpolarized matching, their uplift fractions are $0.8983$ and $0.9052$, and the origin has $\Xi_{\rm dS}=1.027$. With polarized matching, the minimum retains $\Xi_{\rm dS}=1.027$ and the barrier fraction is $1.035$.}
Table~\ref{tab:census} gives the pass fractions for both matchings. Figure~\ref{fig:landscape}(b) shows where the barrier verdict changes within the dominant $M=16$ group and how rarely the probe sphere exceeds the string length. The latter occurs in 764 candidates ($0.066\%$), including 188 paired minima, all at $M=13$.\footnote{Of the 764 candidates, 743 are classified as minima, 21 have unresolved stationarity, and 206 lie in the paired domain. The largest probe radius in string units is $1.109$.} As discussed under probe control in Section~\ref{sec:kpvcontrol}, these verdicts use the leading KPV potential at fixed closed-string moduli.

\begin{table}[!htb]
\centering
\small
\setlength{\tabcolsep}{3.2pt}
\renewcommand{\arraystretch}{1.16}
\begin{adjustbox}{max width=\linewidth}
\begin{tabular}{@{}lrrr@{}}
\toprule
Reflection diagnostic & Classified minima & Unresolved stationarity & Total\\
\midrule
All candidates ($M\in\{13,\dots,17\}$) & 1,133,397 (97.78\%) & 25,689 (2.22\%) & 1,159,086 (100\%)\\
Pointwise paired ($V_F<0$, $\Xi_{\rm dS}<2$) & 307,771 (27.15\%) & 4,806 (18.71\%) & 312,577 (26.97\%)\\
\addlinespace[3pt]
All-modulus reflected BF violation & 307,771 (100\%) & \begin{tabular}[t]{@{}r@{}}4,806 (100\%)\\[-1.5pt]if stationary\end{tabular} & \begin{tabular}[t]{@{}r@{}}307,771 minima\\[-1.5pt]+ 4,806 if stationary\end{tabular}\\
\addlinespace[3pt]
Lightest paired $\min(m_{\rm min}^2/H_{\rm dS}^2)$ & 25.49 & 131.89 & 25.49\\
Floor-scale ${\rm min/median}\,(m_{\rm min}^2 L_{\mathcal B}^2)$ & 16.58 / 502 & 31.0 / 566 & 16.58 / 503\\
KPV pass, $\psi_{\rm min}$-norm & 279,119 (24.63\%) & 4,508 (17.55\%) & 283,627 (24.47\%)\\
KPV pass, $\psi=0$-norm & 304,212 (26.84\%) & 4,748 (18.48\%) & 308,960 (26.66\%)\\
\bottomrule
\end{tabular}
\end{adjustbox}
\caption{Reflection and barrier diagnostics for the type~IIB candidates of Ref.~\cite{Compagnin:2026pwm}, grouped by the reported stationarity classification. Top-row percentages use the full set. Pointwise and KPV percentages use the column totals, and BF percentages use the paired subset. Among the 312,577 paired candidates the two KPV pass fractions are $90.7\%$ and $98.8\%$, respectively. The unresolved entries give vacuum masses only if stationarity holds. Of the paired candidates, 25,333 fail the barrier test with polarized matching and pass it with unpolarized matching.}
\label{tab:census}
\end{table}

\subsection{Two checks on the boundary conditions}\label{sec:finitechecks}
A conifold deformation and a large-volume vacuum isolate distinct assumptions in Section~\ref{sec:conditions}. In a strongly warped throat with deformation $Z$, the anti-D3 uplift scales as $|Z|^{4/3}$. The radial distance scales as $\chi=|Z|^{1/3}$ at fixed volume, so again $U\propto\chi^4$~\cite{Klebanov:2000hb,Douglas:2007tu,Bena:2018fqc,Blumenhagen:2019qcg}. The visible floor now varies with $\chi$. Stabilizing the KKLT volume supersymmetrically at the endpoint produces a quadratic term with canonical radial squared mass $-2m_E^2$ in the parent. Appendix~\ref{app:conifold} derives this term and its ordering relative to the flux logarithm. The uplift transfers this leading curvature to the reflected potential with opposite sign. A quartic uplift alone would not determine it. This is a local result for the given two-field action. At fixed ultraviolet boundary data the ten-dimensional off-shell constraints affect the continuation of a conifold potential~\cite{Lust:2022xoq}, and warped Kaluza--Klein (KK) modes become light as $Z\to0$~\cite{Blumenhagen:2019qcg}.

The large-volume scenario (LVS) tests the requirement that \emph{all} F-terms vanish. The AdS minimum of the leading two-modulus LVS potential already breaks supersymmetry~\cite{Balasubramanian:2005zx}. Turning off an anti-brane uplift there sends $\uR$ to zero, but leaves visible F-terms. For example, with $K=-2\ln(\mathcal V+\xi_{\rm LVS}/2)$, $\mathcal V=\tau_b^{3/2}-\tau_s^{3/2}$, $\xi_{\rm LVS}=5$, and $W=1+e^{-2\pi T_s}$ at its axion minimum, minimization of the leading three-term potential gives $\mathcal V\simeq2.33\times10^4$ and $1-u\simeq2.25\times10^{-6}$. The limiting point remains far from $u=0$. Vanishing uplift tests the goldstino sector, while Eq.~(\ref{eq:edge}) also tests the visible floor.

\section{Inflation at an infinite-distance edge}\label{sec:infinite}
\subsection{A reflected plateau}\label{sec:inflation}
The throat reaches the restoration limit after a finite field displacement. On a hyperbolic modulus the same limit can lie at infinite proper distance. We hold the gravitino mass constant to isolate the contribution of the uplift to the inflaton slope. Interior inflationary pairs, such as those in Ref.~\cite{Guleryuz:2026sba}, can inflate within the open paired domain. Here the inflationary plateau itself is the image of the supersymmetric edge. To isolate the role of distance we take a supersymmetric AdS moduli space as the visible floor and retain one hyperbolic direction~\cite{Kallosh:2013yoa,Galante:2014ifa,Carrasco:2015pla}. We couple a chiral multiplet $\Phi$ to the nilpotent goldstino multiplet subject to the nilpotent and orthogonal constraints $\Xh^2=0$ and $\Xh(\Phi-\bar\Phi)=0$~\cite{Ferrara:2015tyn,Carrasco:2015iij,DallAgata:2015zxp}, with
\begin{equation}\label{eq:KW}
K = -3\alpha\ln\cosh\frac{\Phi-\bar\Phi}{\sqrt{6\alpha}} + h(\Phi+\bar\Phi)\,\Xh\Xhb, \qquad
W = W_0 + f_0\,\Xh ,
\end{equation}
where $\alpha$ and $W_0$ are positive real constants and $f_0$ is a nonzero real constant. The first term in $K$ is the hyperbolic K\"ahler potential in variables where shifting the real scalar $\varphi\equiv\mathrm{Re}\,\Phi$ is an isometry~\cite{Carrasco:2015pla}, obtained from $-3\alpha\ln(T+\bar T)$ by a holomorphic change of coordinates and a K\"ahler transformation. The constraints project out the sgoldstino, the imaginary partner, the inflatino, and the auxiliary field of the visible multiplet~\cite{Ferrara:2015tyn,Carrasco:2015iij}, leaving gravity and the canonical real scalar as the bosonic fields. On the real slice, the visible K\"ahler potential and its first derivatives vanish and visible F-terms are identically zero:
\begin{equation}\label{eq:KW_slice}
T = e^{\sqrt{2/(3\alpha)}\,\Phi}, \quad
K_{\Phi\bar\Phi}\big|_{\mathrm{Im}\,\Phi=0} = \frac{1}{2}, \quad
m_{3/2} = W_0, \quad
\mathcal{B} = -3m_{3/2}^2, \quad
\mathcal{A} = f_0^2 .
\end{equation}
The potential and goldstino metric are fixed entirely by the single order-parameter profile $u(\varphi)$~\cite{Carrasco:2015iij,Kallosh:2017wnt}:
\begin{equation}\label{eq:V}
V(\varphi) = 3m_{3/2}^2\,\big(u(\varphi)-1\big), \qquad
h(\varphi) = \frac{f_0^2}{3m_{3/2}^2\,u(\varphi)} .
\end{equation}
The visible floor is a line of supersymmetric AdS vacua lifted through the goldstino metric as in geometric inflation~\cite{Kallosh:2017wnt}, with both infinities $\varphi\to\pm\infty$ as candidate supersymmetric edges.

\begin{figure}[!htb]
\centering
\includegraphics[width=\textwidth]{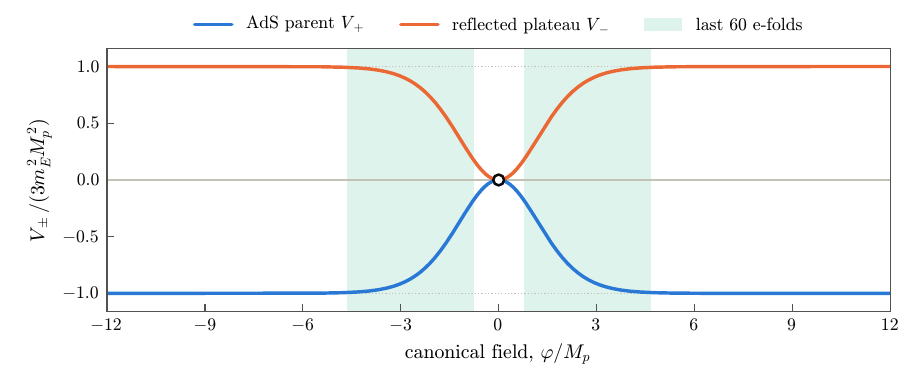}
\caption{Inflation at the reflected image of the hyperbolic edge for $\alpha_{\rm kin}=1$ and $\nu=2$. Both potentials are normalized by the absolute edge energy $3m_E^2$ in reduced Planck units. The parent approaches $-3m_E^2$ at either infinity. Its reflection approaches $+3m_E^2$ and rolls toward the common Minkowski point. Each shaded interval covers the last 60 e-folds on one of the two symmetry-related branches, from $|\varphi_*|=4.652$ to $|\varphi_{\rm end}|=0.763$ in reduced Planck units.}
\label{fig:edge}
\end{figure}

We use a single uplift profile to isolate the effect of its asymptotic falloff. Write $u=u_{\rm AdS}$ for the original member, with $0<u\le1$ at finite $\varphi$. The reflected order parameter is $u_{\rm dS}=2-u_{\rm AdS}$. Its metric and potential follow from Eq.~(\ref{eq:R}):
\begin{equation}\label{eq:hminus}
h_-(\varphi) = \frac{f_0^2}{3m_{3/2}^2\,\big(2-u(\varphi)\big)}, \qquad
V_-(\varphi) = 3m_{3/2}^2\,\big(1-u(\varphi)\big) = -V_+(\varphi) .
\end{equation}
Take $\alpha_{\rm kin}\equiv\alpha=1$ and $u_{\rm AdS}=\cosh^{-2\nu}(\varphi/\sqrt{6})$, with $\nu>0$. The two members have positive goldstino metrics at every finite field value. The AdS member reaches $u=0$ only at infinite distance. Its partner has a Minkowski minimum at the origin and an asymptotic plateau at either infinity (Fig.~\ref{fig:edge}). At large positive $\varphi$,
\begin{equation}\label{eq:edgeinf}
V_-(\varphi) = 3m_{3/2}^2\!\left(1 - \cosh^{-2\nu}\frac{\varphi}{\sqrt{6}}\right)
\simeq 3m_{3/2}^2\!\left(1 - 4^\nu\,e^{-\nu\sqrt{2/3}\,\varphi}\right) ,
\end{equation}
where $\nu=2$ reproduces the warped volume scaling $U\propto T^{-2}$~\cite{Kachru:2003sx,GarciadelMoral:2017vnz}. More generally, suppose the leading uplift is a positive multiple of $T^{-\nu}$ and $m_{3/2}$ remains constant. Expressing the canonical kinetic term in the variable $\varrho$ that makes the leading potential correction linear gives
\begin{equation}\label{eq:pole_metric}
T = \exp\!\left(\sqrt{\frac{2}{3\alpha_{\rm kin}}}\,\varphi\right), \qquad
\varrho \equiv T^{-\nu}, \qquad
G_{\varrho\varrho} = \frac{3\alpha_{\rm kin}}{2\nu^2\varrho^2} .
\end{equation}
For a smooth approach with subleading terms and derivatives smaller than the leading tail, the pole residue fixes the large-$N_*$ predictions~\cite{Kallosh:2013yoa,Galante:2014ifa,Broy:2015qna},
\begin{equation}\label{eq:alpha}
\alpha_{\rm eff} = \frac{\alpha_{\rm kin}}{\nu^2}, \qquad
n_s \simeq 1 - \frac{2}{N_*}, \qquad
r \simeq \frac{12\alpha_{\rm kin}}{\nu^2 N_*^2} .
\end{equation}
Here $N_*$ counts e-folds before the end of inflation. The warped example has $\alpha_{\rm eff}=1/4$. The reflection fixes the limiting height to $3m_E^2$. If $m_{3/2}$ varies, Eq.~(\ref{eq:u}) gives $V_-=3m_{3/2}^2(1-u_{\rm AdS})$: the approach of the gravitino mass to its limit can then set the leading slope. Finite-$N_*$ corrections depend on the interpolation to the minimum. The inflationary plateau~(\ref{eq:edgeinf}) and large-$N_*$ predictions~(\ref{eq:alpha}) reproduce known orthogonal-nilpotent $\alpha$-attractor and pole-inflation dynamics~\cite{Kallosh:2017wnt,Broy:2015qna}; the new elements isolated here are their $\mathbb Z_2$ reflection interpretation in terms of an infinite-distance supersymmetric AdS edge, the trajectory-level gravitino sound-speed bound in Eq.~(\ref{eq:csbound}), and the off-slice transverse instability diagnostic in Appendix~\ref{app:stu}.

\subsection{Spectra and scope of the effective theory}\label{sec:spectra}
For $\nu=2$ we evolve the homogeneous scalar in the reflected potential~(\ref{eq:edgeinf}) to $\epsilon_H=-\dot H/H^2=1$ and integrate the Mukhanov--Sasaki equations for the scalar and tensor modes from Bunch--Davies initial conditions (Appendix~\ref{app:modes}). At the two illustrative pivots we find
\begin{equation}\label{eq:pivots}
 (n_s,r)_{55}=(0.9620,\,1.23\times10^{-3}),\qquad
 (n_s,r)_{60}=(0.9652,\,1.03\times10^{-3}).
\end{equation}
Matching the scalar amplitude to $2.1\times10^{-9}$ fixes the gravitino mass to $3.59\times10^{-6}M_p$ at 55 e-folds and $3.28\times10^{-6}M_p$ at 60. At either pivot the Hubble rate is within half a percent of the gravitino mass. Relating either choice of e-folds to a present-day scale requires a reheating history.

Both pivots are consistent with the Planck 2018 and BICEP/Keck constraints, $n_s=0.9649\pm0.0042$ at $68\%$ confidence and $r_{0.05}<0.036$ at $95\%$ confidence~\cite{Planck:2018jri,BICEP:2021xfz}. The ACT DR6 combination with Planck, CMB lensing and DESI baryon acoustic oscillations prefers a larger tilt, $n_s=0.974\pm0.003$~\cite{AtacamaCosmologyTelescope:2025blo,AtacamaCosmologyTelescope:2025nti}, and places the two pivots about four and three standard deviations below its central value. Since $n_s\simeq1-2/N_*$ on the plateau, closing this gap would require $N_*\approx77$, or corrections from the interpolation to the minimum and from the reheating history, which the edge does not fix. The tensor ratio $r\simeq10^{-3}$ lies near the target sensitivity of next-generation polarization surveys~\cite{LiteBIRD:2022cnt}.

The orthogonal constraint matters for interpreting this example. If the imaginary scalar is restored and $h_+$ depends only on $\Phi+\bar\Phi$, reflecting the full action yields $m^2_{\mathrm{Im}\,\Phi}=2m_{3/2}^2(1-3u_{\rm AdS})$ on the real trajectory. Extending the real-slice $h_-$ in Eq.~(\ref{eq:hminus}) as a function of $\Phi+\bar\Phi$ gives $2m_{3/2}^2(5-3u_{\rm AdS})$ instead and changes the off-slice potential. Thus agreement of the one-field potentials alone leaves transverse stability undetermined. An explicit seven-field STU floor with a real supersymmetric moduli space illustrates the issue. Its heavy orthogonal chiral multiplet has two tachyonic reflected scalars (Appendix~\ref{app:stu}). The constrained plateau above is a four-dimensional EFT with specified field content.

In the constrained model the visible chiralino is removed and the longitudinal gravitino has the two-derivative speed~\cite{Kallosh:1999jj,Kahn:2015mla,Kolb:2021xfn,Dudas:2021njv}
\begin{equation}\label{eq:cs}
 c_s=\frac{|U_--Y|}{U_-+Y},\qquad Y=\tfrac12\dot\varphi^2,\qquad U_-=3m_{3/2}^2 u_{\rm dS}.
\end{equation}
An expanding solution loses total energy at the rate $\dot\rho=-6HY$, with $\rho=V_-+Y$. Suppose its initial energy density is below the plateau, as it is for a field released from rest at any finite distance. Measuring this energy in units of the edge scale, define
\[
 \bar u\equiv 1+\frac{\rho_0}{3m_{3/2}^2}<2,\qquad
 \frac{Y}{3m_{3/2}^2}\le \bar u-u_{\rm dS}.
\]
The second inequality follows from energy loss. Since $u_{\rm dS}\ge1$, it ensures $Y<U_-$ on the entire trajectory. Using it in both numerator and denominator of Eq.~(\ref{eq:cs}) gives
\begin{equation}\label{eq:csbound}
 c_s\ \ge\ \frac{2u_{\rm dS}-\bar u}{\bar u}
 \ \ge\ \frac{2-\bar u}{\bar u}>0 .
\end{equation}
The minimum on the numerical trajectory through the end of inflation and subsequent oscillations is $0.842$. For arbitrary initial energy, positivity of $h_-$ alone allows $Y=U_-$. The speed bound therefore depends on the trajectory as well as the action.

The spectra probe a finite part of the plateau. Interpreting the asymptotic limit in quantum gravity also requires the spectrum of the tower at infinite distance~\cite{Ooguri:2006in}. For illustration, assuming a volume tower $m_{\rm KK}\sim M_p/T$ with unit prefactor gives $m_{\rm KK}\sim m_{3/2}$ around $\varphi\sim15M_p$ on the large-$T$ branch, compared with $\varphi_*\simeq4.6M_p$. The separation between these field values depends on the assumed tower normalization and scaling.

\section{Four-dimensional cosmologies of reflected \texorpdfstring{$S^7$}{S7} walls}\label{sec:images}
\subsection{An AdS truncation and its regulated reflection}
The previous examples remove the uplift by moving a scalar. Here we vary an uplift parameter at fixed fields. At each supersymmetric parent vacuum this procedure restores supersymmetry in the limit. It also defines the reflected action on the negative-floor patch, where we can ask which stationary spectra and wall solutions it inherits.
The Freund--Rubin solution of eleven-dimensional supergravity on $S^7$ admits a consistent reduction to four-dimensional $SO(8)$ gauged supergravity~\cite{Freund:1980xh,deWit:1986oxb}. Its $\mathbb Z_2^3$-invariant sector contains seven chiral fields on Poincar\'e disks $|z_a|<1$. With $w(0)=1$, the visible data are~\cite{Ferrara:2016fwe,Bobev:2019dik}
\begin{equation}\label{eq:SO8}
k = -\sum_{a=1}^7 \ln\big(1-|z_a|^2\big), \qquad
w = 1 + \sum_{(abc)} z_a z_b z_c + \sum_{(abcd)} z_a z_b z_c z_d + z_1 z_2 \cdots z_7 ,
\end{equation}
where the cubic sum runs over the seven Fano-plane lines (124), (136), (157), (235), (267), (347), and (456), the quartic sum over their complements, and the $SO(8)$ point lies at the origin.
The seven-chiral sector contains the five known supersymmetric AdS$_4$ vacua of maximal $SO(8)$ supergravity~\cite{Warner:1983vz,Fischbacher:2009cj,Comsa:2019rcz,Bobev:2019dik}. Appendix~\ref{app:s7_points} gives their coordinates and invariant slices. The common uplift of Ref.~\cite{Pilch:2026ibz} places all five AdS parents in one eleven-dimensional construction and gives the internal geometries of the $U(1)^2$ and $SO(3)$ vacua explicitly. We begin with the $G_2$ diagonal disk and the reflected $G_2\to SO(8)$ solution. Section~\ref{sec:fluct} then compares it with direct trajectories from the other saddles.

Couple the visible fields in Eq.~(\ref{eq:SO8}) to a nilpotent multiplet with nonvanishing $f$ and constant uplift $\delta$. On the patch $0<\delta<-2\mathcal B$ the two metrics and potentials are
\begin{equation}\label{eq:regulated}
h_+ = \frac{\mathcal{A}}{\delta}, \qquad
h_- = \frac{\mathcal{A}}{-2\mathcal{B}-\delta}, \qquad
V_+ = \mathcal{B} + \delta, \qquad
V_- = -\mathcal{B} - \delta .
\end{equation}
We first hold the visible fields fixed and lower the uplift. On a negative-floor patch with nonzero $\mathcal A$, the parent goldstino metric diverges in the limit. Its reflected partner stays positive and finite. The resulting four-dimensional theory has broken supersymmetry and potential $V_-=-\mathcal B$. Although a nilpotent metric can also generate this potential directly~\cite{McDonough:2016der,Kallosh:2017wnt}, the specified AdS parent supplies the geometry and the wall we shall follow.

How close to zero can the uplift be taken while the parent description still resolves its own curvature? At the parent $SO(8)$ point all fourteen scalar squared masses remain at $-2m_E^2$ because the uplift is constant. The inverse squared AdS radius shifts to $L_\delta^{-2}=m_E^2-\delta/(3M_p^2)$. Imposing the scalar BF bound in this shifted geometry gives the upper endpoint below. Requiring the nilpotent cutoff, at most of order $\delta^{1/4}$, to lie well above the curvature scale gives the necessary lower hierarchy~\cite{Dudas:2016eej}. With units restored, these two tests give
\begin{equation}\label{eq:regwindow}
 m_E^4\ll\delta\leq \tfrac13\,m_E^2 M_p^2 .
\end{equation}
For $m_E\ll M_p$, for example, $\delta=m_E^3 M_p$ lies inside this window. The fractional decrease in $L_\delta^{-2}$ from its limiting value is then only $m_E/(3M_p)$. The exact wall construction below uses the algebraic zero-uplift limit of the bosonic potentials. There the $SO(8)$ image has $H_-=m_E$ and fourteen equal, positive squared masses $2H_-^2$.

The stationary reflection fixes a normalization that will extend to the rolling solution. At a supersymmetric parent critical point, the limiting image has $H_-L_E=1$ and the two theories have the same four-dimensional Newton constant. In the AdS theory the classical sphere free energy is the renormalized Euclidean Einstein action. On AdS$_4$ the on-shell bulk integrand is constant. Including the boundary term and the standard counterterms for the round $S^3$ boundary gives
\begin{equation}\label{eq:ein_eucl}
  F_{S^3}^{\rm Ein}
  = \frac{3}{8\pi G_N L_E^2}\operatorname{Vol}_{\rm ren}(\mathbb H^4_{L_E}),
  \qquad
  \operatorname{Vol}_{\rm ren}(\mathbb H^4_{L_E})=\frac{4\pi^2 L_E^4}{3}.
\end{equation}
The finite volume follows by integrating the round hyperbolic slices.\footnote{At radial cutoff $\rho_c$, the bulk volume in units of $2\pi^2 L_E^4$ is $\cosh^3\rho_c/3-\cosh\rho_c+2/3$. The round-slice Gibbons--Hawking term and the local Einstein counterterms remove the divergences in the on-shell action and leave its constant term unchanged.} On the reflected side the cosmological horizon has area $4\pi H_-^{-2}$. Its Gibbons--Hawking entropy~\cite{Gibbons:1977mu}, together with the matched radii, gives
\begin{equation}\label{eq:stationary_entropy}
  S_{\rm GH}=\frac{\pi}{G_N H_-^2}
  =2F_{S^3}^{\rm Ein},
  \qquad
  F_{S^3}^{\rm Ein}=\frac{\pi L_E^2}{2G_N}.
\end{equation}
Bobev et al.~\cite{Bobev:2022lcc} obtained the same stationary normalization from the Euclidean saddles, expressing the dS entropy as twice the regularized Euclidean AdS action in their Eq.~(20). Here the reflection fixes the equality of the two curvature radii. At the round $SO(8)$ endpoint, the level-one ABJM free energy then fixes the leading $N_{\rm M2}^{3/2}$ scaling of the reflected entropy~\cite{Aharony:2008ug,Jafferis:2011zi}.

\begin{figure}[!htb]
\centering
\includegraphics[width=\textwidth]{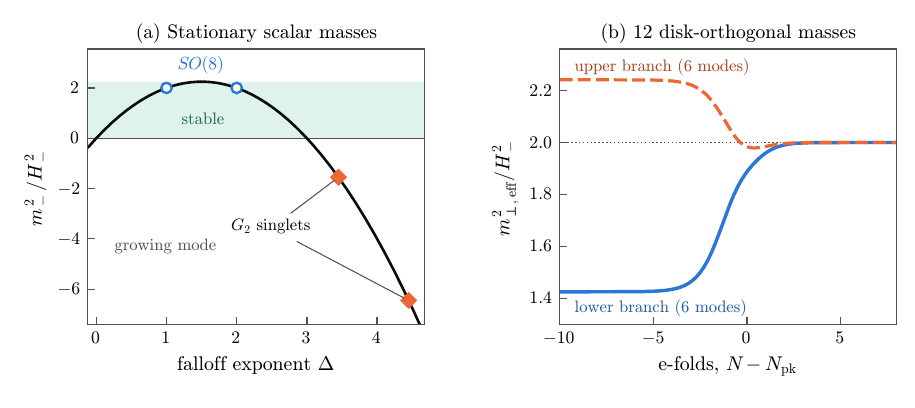}
\caption{Which scalar fluctuations grow in the reflected theory? (a) The common AdS and dS falloff exponent fixes the stationary reflected mass. Shading marks the simultaneous scalar stability window. The two circles give the two roots for the same $SO(8)$ mass. The diamonds locate the larger root for each of the two $G_2$ singlet masses. Its companion root $3-\Delta$ is negative and gives a growing mode. (b) Effective masses of the twelve scalars orthogonal to the two-dimensional $G_2$-invariant diagonal disk along the expanding orbit, in units of the instantaneous $H_-^2$. Each curve follows one effective squared-mass eigenvalue with multiplicity six and includes the field-space curvature term. The endpoint values are $1.425$ and $2.242$ at $G_2$ and $2$ for both branches at $SO(8)$.}
\label{fig:spectrum}
\end{figure}

Near the timelike AdS$_4$ boundary, a linear scalar mode has radial falloff $z_{\rm r}^{\Delta}$ as $z_{\rm r}\to0^+$. Near the spacelike future boundary of the expanding dS$_4$ image, its time dependence is $(-\tau)^\Delta$ as conformal time $\tau\to0^-$. The mass reversal and $H_-L_E=1$ give the same two indicial roots~\cite{Guleryuz:2026sba},
\begin{equation}\label{eq:dict}
m^2 L_E^2 = \Delta\,(\Delta-3), \qquad
\frac{m_-^2}{H_-^2} = \Delta\,(3-\Delta) .
\end{equation}
The kinetic metric is the same on the two sides. The AdS quantization fixes the operator dimension when the parent has a dual theory. The dS falloff follows from its own linearized equations. For an AdS parent scalar with $\Delta>3$, the reflected mass is negative and the companion root $3-\Delta$ gives a growing mode. At $\Delta=3$ the quadratic reflected mass vanishes. For an orthonormal chiral-fermion Takagi mass $\mathfrak m$ in units of $m_{3/2}$ at a supersymmetric parent critical point, the mass pair satisfies~\cite{Freedman:2012zz}
\begin{equation}\label{eq:chiral_stab}
m^2 L_E^2 = \mathfrak{m}^2 \pm \mathfrak{m} - 2, \qquad
\frac{m_-^2}{H_-^2} = 2 - \mathfrak{m}^2 \mp \mathfrak{m} .
\end{equation}
The scalar window applies to each real mode separately. A whole chiral multiplet has nonnegative reflected squared masses precisely for $|\mathfrak m|\le1$. At equality one scalar is massless to quadratic order. Exact flatness is an additional condition. Figure~\ref{fig:spectrum}(a) locates the two critical points of the wall on the scalar mass curve. The $G_2$ singlets allow the cosmology to leave the saddle, while all retained scalar perturbations at $SO(8)$ decay. The KKLT volume and axion in Eq.~(\ref{eq:etaimage}) lie far below the plotted range. Panel~(b) follows the twelve scalars orthogonal to the two-dimensional $G_2$-invariant disk during the passage between its two vacua.

\subsection{The trajectory and its endpoints}\label{sec:g2flow}
\begin{figure}[!htb]
\centering
\includegraphics[width=\textwidth]{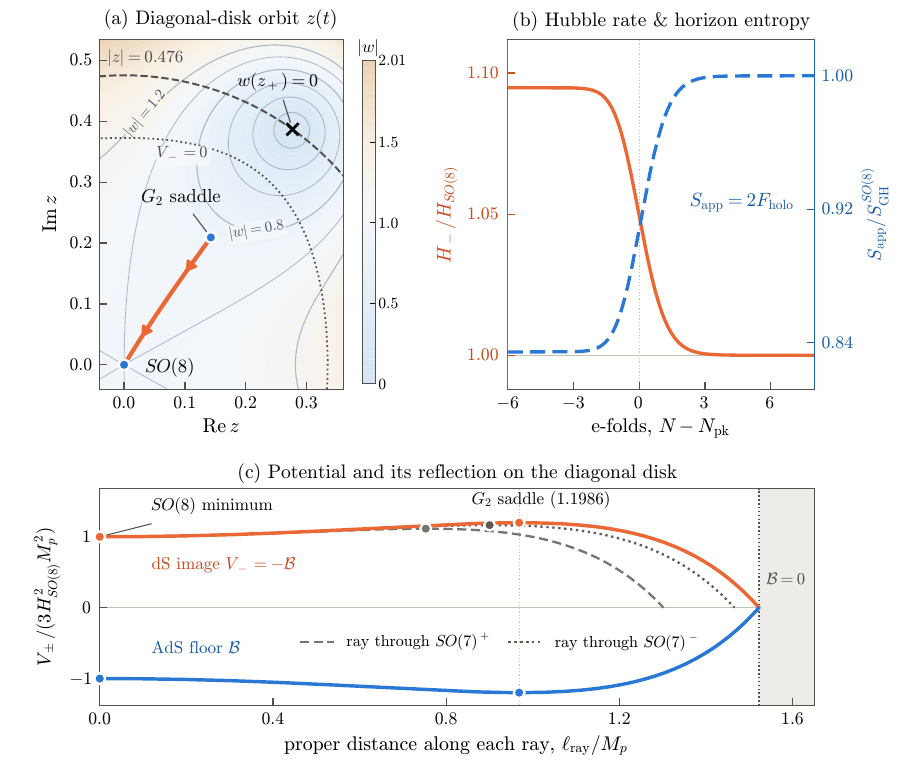}
\caption{Geometry and evolution of the reflected $G_2\to SO(8)$ wall. (a) Two-field orbit on the diagonal disk over contours of $|w|$, with a color scale spanning the displayed range. The arrows point forward in cosmic time. The dotted curve is $V_-=0$ and the dashed circle passes through the marked superpotential zero. (b) Hubble rate (solid) and apparent-horizon entropy (dashed), normalized to their $SO(8)$ values. The dashed curve is also the normalized holographic $F$-function by Eq.~(\ref{eq:flow_entropy}). The time origin is the peak of $\epsilon_H$ in Fig.~\ref{fig:walls}(a). (c) AdS floor $\mathcal B$ (blue) and reflected potential $V_-=-\mathcal B$ (orange) along the coordinate ray through $G_2$. The grey curves show the reflected potential along separate rays through $SO(7)^\pm$. Each curve ends where $\mathcal B=0$ on its own ray. The shaded strip marks the region beyond this boundary on the $G_2$ ray. The horizontal coordinate is proper distance along each ray, $\ell_{\rm ray}/M_p=\sqrt{14}\,\operatorname{arctanh}|z|$. Panel~(a) gives the actual orbit of the reflected two-field potential.}
\label{fig:g2flow}
\end{figure}

Figure~\ref{fig:g2flow}(c) shows the AdS floor and its reflection along the ray through $G_2$ in the diagonal disk. The sign reversal puts the reflected $G_2$ saddle above the $SO(8)$ minimum, with a potential ratio of $1.1986$. At the two stationary ends this is also the square of the Hubble ratio. The grey curves show separate rays through the known non-supersymmetric $SO(7)^\pm$ points~\cite{Warner:1983vz,Bobev:2019dik}. Each $SO(7)^\pm$ image contains a tachyon of mass squared $-6H_-^2$ in the retained sector. The two-field orbit shown in panel~(a) instead connects $G_2$ to $SO(8)$. Its direction is fixed by the wall/cosmology map: the parent holographic flow runs from the $SO(8)$ ultraviolet point to $G_2$ in the infrared, and forward cosmic time in the image runs from $G_2$ to $SO(8)$. On the diagonal disk $z_a=z$ we use real coordinates $\phi^i=(\mathrm{Re}\,z,\mathrm{Im}\,z)$, set $H_{SO(8)}=1$, and measure $V_-$ in units of $H_{SO(8)}^2 M_p^2$. The disk data are
\begin{equation}\label{eq:g2_trunc}
\begin{aligned}
w(z) &= 1 + 7z^3 + 7z^4 + z^7 = (z+1)^3\big(z^4-3z^3+6z^2-3z+1\big), \\
G_{ij} &= \frac{14\,\delta_{ij}}{(1-|z|^2)^2}, \qquad
\mathcal{W} = \frac{|w|}{(1-|z|^2)^{7/2}} .
\end{aligned}
\end{equation}
Wherever the superpotential is nonzero on this disk, its modulus is smooth and determines the limiting reflected potential through the Hamilton--Jacobi identity~\cite{DeWolfe:1999cp,Freedman:2003ax,Celi:2004st,Skenderis:2006jq,Skenderis:2006rr,Ceresole:2007wx},
\begin{equation}\label{eq:g2_hj}
V_- = 3\mathcal{W}^2 - 2G^{ij}\partial_i\mathcal{W}\,\partial_j\mathcal{W} .
\end{equation}
A finite regulator in Eq.~(\ref{eq:regulated}) shifts the potential by a constant and modifies the Hamilton--Jacobi problem. Along the $G_2\to SO(8)$ orbit, $|w|$ stays strictly bounded away from zero,\footnote{Inside the unit disk, the quartic factor of Eq.~(\ref{eq:g2_trunc}) vanishes only at the complex-conjugate pair $z\simeq 0.277\pm 0.387\,i$ ($|z|\simeq 0.476$). By contrast, the $G_2\to SO(8)$ orbit starts at the $G_2$ saddle $z\simeq 0.143+0.209\,i$ ($|z|\simeq 0.253$) and rolls inward to the origin, maintaining $|w|>0.868$ everywhere along the trajectory.} so Eq.~(\ref{eq:g2_hj}) holds smoothly across the entire orbit. The expanding cosmological image therefore obeys the first-order flow equations~\cite{DeWolfe:1999cp,Freedman:2003ax,Skenderis:2006jq,Skenderis:2006rr,Guleryuz:2026sba}
\begin{equation}\label{eq:g2flow}
H_- = \mathcal{W} = m_{3/2}, \qquad
\frac{d\phi^i}{dN} = -2G^{ij}\partial_j\ln\mathcal{W}, \qquad
\epsilon_H = -\frac{d\ln H_-}{dN} = \frac12 G_{ij}\frac{d\phi^i}{dN}\frac{d\phi^j}{dN}, \qquad
N = \ln a .
\end{equation}
Here $a(t)$ is the FLRW scale factor and $N$ increases with cosmic time. On the cosmological side these are the pseudo-BPS equations of the domain-wall/cosmology correspondence~\cite{Skenderis:2006jq,Skenderis:2006fb}: they descend from the Killing-spinor equations of the parent wall but do not make the reflected background supersymmetric. We continue to call their unstable directions BPS directions, with reference to the parent walls. The visible F-term norm of the parent is $2G^{ij}\partial_i\mathcal W\partial_j\mathcal W$. The first-order velocity then gives
\begin{equation}\label{eq:g2_eps}
Y_- = |F_{\rm vis}|^2, \qquad
\epsilon_H = \frac{Y_-}{H_-^2} = \frac{|F_{\rm vis}|^2}{m_{3/2}^2}, \qquad
V_- = 3m_{3/2}^2 - |F_{\rm vis}|^2 .
\end{equation}
In particular, $\epsilon_H<1$ is equivalent to $|F_{\rm vis}|^2<m_{3/2}^2$ on this solution. Away from critical points the kinetic energy cancels the visible F-term contribution in Eq.~(\ref{eq:deficit}). The reflected nilpotent uplift remains positive wherever $\epsilon_H<3$.

\paragraph{An entropy identity along the reflected flow.}
We now follow the AdS wall and its reflected cosmology between the two fixed points. Write the flat AdS parent wall as $ds^2=dr^2+e^{2A(r)}\eta_{\mu\nu}dx^\mu dx^\nu$, with $r$ proper distance increasing towards the UV. The holographic $c$-theorem relates the warp gradient to the loss of degrees of freedom along an AdS flow~\cite{Freedman:1999gp}. For a three-dimensional boundary, its Einstein-gravity $F$-function~\cite{Myers:2010tj} has the sphere normalization of Eq.~(\ref{eq:stationary_entropy}). The corresponding endpoint inequality also follows from the field-theoretic entanglement argument~\cite{Casini:2012ei}. Along the wall and its expanding image the relevant geometric quantities are
\[
     F_{\rm holo}(r)=\frac{\pi}{2G_N[A'(r)]^2},
     \qquad S_{\rm app}(t)=\frac{\pi}{G_N H_-^2(t)} .
\]
The first-order equations give $H_-(t)=A'(r)=\mathcal W(\phi)$ at corresponding scalar configurations. With the same $G_N$ on both sides this yields
\begin{equation}\label{eq:flow_entropy}
  \boxed{\displaystyle S_{\rm app}=2F_{\rm holo}},
  \qquad
  \frac{d\ln S_{\rm app}}{dN}=2\epsilon_H .
\end{equation}
The second equality follows by differentiating the area. Monotonic apparent-horizon area already appears in cosmological $c$-functions~\cite{Leblond:2002ns,Kristjansson:2002yb,Sinha:2010pm}. In dS/CFT, an inflationary $c$-function proportional to $1/(G_NH^2)$ was related to the renormalization-group flow of a putative dual~\cite{Strominger:2001gp,Balasubramanian:2001nb}. Holographic cosmology likewise relates FLRW backgrounds to domain walls~\cite{McFadden:2009fg}. Equation~(\ref{eq:flow_entropy}) differs in three respects. Its normalization is fixed not by a dS/CFT dictionary but by the sphere free energy of a definite AdS parent, through Eq.~(\ref{eq:stationary_entropy}). It holds pointwise along the entire matched first-order orbit, not only at the endpoints. And the parent has known eleven-dimensional uplifts, with its $SO(8)$ endpoint dual to ABJM theory~\cite{Aharony:2008ug}, so that $F_{\rm holo}$ interpolates between sphere free energies of three-dimensional fixed points; away from them it is a geometric function of the flow, not an independently computed partition function. The AdS flow runs from UV to IR with decreasing $F_{\rm holo}$, whereas forward cosmic time traverses the orbit from IR to UV. The endpoint ordering $F_{\rm UV}>F_{\rm IR}$ of the parent therefore becomes the growth of apparent-horizon entropy in the reflected cosmology. At the two stationary ends the quantities reduce to $S_{\rm GH}$ and $F_{S^3}^{\rm Ein}$, giving
\[
 \frac{S_{\rm fin}}{S_{\rm ini}}=\frac{F_{\rm UV}}{F_{\rm IR}} .
\]
For the $\mathcal N=2$ $SU(3)\times U(1)$ saddle this ratio is $3\sqrt3/4$ (Table~\ref{tab:s7_points}). It coincides with the large-$N_{\rm M2}$ ratio of $S^3$ free energies between ABJM theory and the infrared fixed point of its $\mathcal N=2$ mass deformation, obtained by supersymmetric localization~\cite{Jafferis:2011zi}. These relations hold at classical Einstein order on matched first-order branches in the zero-regulator limit.

At the $G_2$ saddle, both real singlets \emph{inside} the two-dimensional $G_2$-invariant disk are tachyonic ($m_-^2/H_{G_2}^2=-4\pm\sqrt{6}$). Linearizing the second-order FLRW equations for homogeneous perturbations growing as $e^{s_\pm N}$ yields two positive exponents:
\begin{equation}\label{eq:g2_modes}
s_\pm(s_\pm + 3) = -\frac{m_-^2}{H_{G_2}^2} = 4 \pm \sqrt{6}
\implies s_+ = \sqrt{6} - 1, \qquad s_- = \sqrt{6} - 2 .
\end{equation}
In the first-order BPS flow~(\ref{eq:g2flow}), only the faster singlet $s_+$ is outgoing toward the $SO(8)$ origin (the second singlet choosing the decaying first-order root $-1-\sqrt{6}$), whereas in the full second-order FLRW dynamics the second independent singlet also carries the growing non-BPS mode $s_-=\sqrt{6}-2>0$.

At the final $SO(8)$ point, $m_-^2/H_-^2=2$ gives $\Delta=1,2$ in Eq.~(\ref{eq:dict}). A homogeneous linear perturbation thus admits both $a^{-1}$ and $a^{-2}$ falloffs. The first-order orbit selects the slower one: near $z=0$, Eq.~(\ref{eq:g2_trunc}) gives $\ln\mathcal{W}=\tfrac72|z|^2+O(|z|^3)$, so Eq.~(\ref{eq:g2flow}) gives $dz/dN=-z+O(|z|^2)$.

Integrating this trajectory yields Fig.~\ref{fig:g2flow}, with endpoint Hubble ratio and peak slow-roll parameter
\begin{equation}\label{eq:g2obs}
\frac{H_{G_2}}{H_{SO(8)}} = 1.0948, \qquad
\max\epsilon_H = 0.0389 .
\end{equation}
The Hubble ratio follows from the AdS critical values~\cite{Warner:1983vz,Bobev:2019dik}, whereas the maximum of the slow-roll parameter depends on the intervening orbit. Direct evolution of the second-order scalar equations with the Friedmann constraint reproduces the same peak for matched initial data. The entropy grows by a factor $(H_{G_2}/H_{SO(8)})^2=1.1986$, from $0.834$ to one when normalized to the final area, as shown in Fig.~\ref{fig:g2flow}(b).

\subsection{Fluctuations, all four reflected walls, and four-dimensional control}\label{sec:fluct}
Along the orbit in Fig.~\ref{fig:g2flow}, the positive reflected potential keeps the limiting goldstino metric positive. We compute the fourteen-scalar covariant Hessian by central differences and project it onto $\sum_a\delta z_a=0$. On the diagonal disk, Fano-plane symmetry equates all diagonal disk-index blocks and all off-diagonal blocks, leaving six copies of one real $2\times 2$ transverse block.

We sample the mass eigenvalues at intervals of $0.1$ e-fold over $-10\le N-N_{\rm pk}\le8$ and evaluate both endpoints separately. In units of $H_-^2$ the eigenvalues are $1.425$ and $2.242$ at $G_2$, and both reach $2$ at $SO(8)$. On the constant-curvature Poincar\'e disks ($K_G=-2$, derived in Appendix~\ref{app:s7_riemann}), adding the curved-field-space isocurvature Riemann term gives the effective transverse mass matrix
\begin{equation}\label{eq:g2_riemann}
M_{\rm eff}^2{}^I{}_J = \mathcal{M}^2[V_-]^I{}_J - \mathbb{R}^I{}_{KLJ}\dot\phi^K\dot\phi^L, \qquad
\Delta m_{\perp,-}^2 \in \left[-\frac{4}{7}\epsilon_H H_-^2,\ 0\right] ,
\end{equation}
The interval in Eq.~(\ref{eq:g2_riemann}) bounds the shift over all transverse polarizations on the diagonal disk (Appendix~\ref{app:s7_riemann}). Its largest magnitude along the orbit is $0.0222$ in units of $H_-^2$. The upper mass branch has a much smaller shift at its sampled minimum, $0.4$ e-fold after the peak of $\epsilon_H$. There the squared projection of its bare disk polarization onto the local velocity direction is $0.932$. Curvature acts on the perpendicular component, lowering the eigenvalue from $1.9798$ to $1.9789$. The smallest value among the samples and the two endpoints is approximately $1.425$ at the saddle. The numerical evolution thus keeps all twelve disk-orthogonal masses positive with a substantial margin. Figure~\ref{fig:spectrum}(b) shows how these two disk-orthogonal effective mass branches approach their common final value.
The two real singlets inside the $G_2$ disk have initial masses $m_-^2/H_{G_2}^2=-4\pm\sqrt{6}$. Each supplies a growing second-order FLRW mode in Eq.~(\ref{eq:g2_modes}).

We also check the longitudinal spin-$\frac12$ fermion sector along this two-field trajectory~\cite{Kallosh:1999jj,Kallosh:2000ve,Kahn:2015mla,Kolb:2021xfn,Kolb:2021nob,Dudas:2021njv}. In the model with seven unconstrained visible chiral multiplets~(\ref{eq:SO8}), the diagonal visible chiralino stays light, with supersymmetric mass of order the gravitino mass ($\mathfrak{m}=0$ at the minimum and $\sqrt{6}$ at the saddle). Along the BPS flow~(\ref{eq:g2flow}), the K\"ahler $U(1)$ connection $A_t\equiv\frac{i}{2}(K_a\dot z^a - K_{\bar a}\dot{\bar z}^{\bar a})=-\mathrm{Im}(K_a\dot z^a)$ (in the Freedman--Van Proeyen sign convention~\cite{Freedman:2012zz}) cancels the time derivative of the superpotential phase identically:
\begin{equation}\label{eq:g2_phase}
\partial_t\arg w - A_t = 0, \qquad
|\mathcal{D}_t(e^{k/2}w)|^2 = \dot m_{3/2}^2 = \epsilon_H^2 m_{3/2}^4, \qquad
Y_- = \epsilon_H m_{3/2}^2, \qquad
U_- = 2(3-\epsilon_H)m_{3/2}^2 .
\end{equation}
The phase identity follows because the contraction of the K\"ahler gradient with the BPS velocity is real. Appendix~\ref{app:s7_phase} gives the algebra and derives the propagation matrix. In unitary gauge the longitudinal gravitino $\theta=\gamma^i\psi_i$ mixes with the orthogonal visible fermion $\Upsilon$~\cite{Dudas:2021njv}. In this two-state system the unitary propagation matrix $\mathbf{C}$ ($\mathbf{C}\mathbf{C}^\dagger=\mathbf{I}_2$) has diagonal entry $c_1$ and off-diagonal mixing $\Delta_{\rm mix}$ obeying
\begin{equation}\label{eq:g2_cs}
|c_1|^2 = 1 - \frac{2}{3}\epsilon_H + \frac{2}{9}\epsilon_H^2
         = \frac{1}{2} + \frac{2}{9}\!\left(\epsilon_H - \frac{3}{2}\right)^2 \ge \frac{1}{2}, \qquad
|\Delta_{\rm mix}|^2 = 1 - |c_1|^2 = \frac{2}{3}\epsilon_H - \frac{2}{9}\epsilon_H^2 .
\end{equation}
Along the $G_2\to SO(8)$ orbit, Eq.~(\ref{eq:g2_cs}) gives $\min|c_1|\simeq0.9871$ and $|\Delta_{\rm mix}|^2\le 0.0256$. The minimum of $|c_1|$ measures the strongest mixing on the orbit through $|\Delta_{\rm mix}|^2=1-|c_1|^2$. The visible chiralino is light on the curvature scale, so both modes enter the principal part of the four-dimensional fermion equations. Their high-frequency propagation speeds obey $c_s^2=1$ for $k/a\gg H_-$~\cite{Dudas:2021njv}. The parent compactification has $m_{\rm KK}\sim H_-$, leaving no parametrically separated momentum range in which to test this limit below the KK tower. In Section~\ref{sec:inflation} the orthogonal constraint removes the visible chiralino and its auxiliary field. The resulting single-fermion speed follows from Eq.~(\ref{eq:cs}).

\begin{figure}[!htb]
\centering
\includegraphics[width=\textwidth]{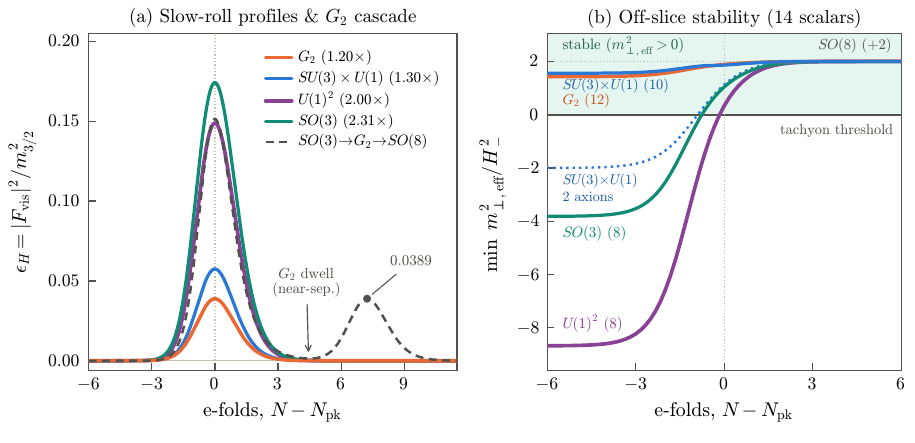}
\caption{Reflected walls in the seven-disk truncation. (a) The solid curves give $\epsilon_H$ for one direct trajectory from each saddle to $SO(8)$, with the apparent-horizon entropy growth in the legend. The dashed curve follows the near-separatrix $SO(3)\to G_2\to SO(8)$ orbit specified in Appendix~\ref{app:s7_points}. Its two peaks reach $0.1514$ and $0.0389$, about $7.23$ e-folds apart. (b) Each solid curve tracks the smallest curvature-corrected mass orthogonal to the indicated invariant chiral sector. At the starting saddle, all twelve such masses are positive for $G_2$ and all ten for $SU(3)\times U(1)$. The dotted blue curve follows the two in-sector $SU(3)\times U(1)$ axions from $-2$ to $+2$ to show the instability missed by its off-slice diagnostic. The two $G_2$ singlet masses at the saddle are identified in Fig.~\ref{fig:spectrum}(a). For $U(1)^2$ and $SO(3)$, four and two of the eight off-slice modes, respectively, start below zero. All retained masses approach $m_-^2/H_-^2=2$ at $SO(8)$.}
\label{fig:walls}
\end{figure}

\paragraph{Direct trajectories from the four saddles.}
For each of the $G_2$, $SU(3)\times U(1)$~\cite{Corrado:2001nv}, $U(1)^2$~\cite{Fischbacher:2009cj}, and $SO(3)$~\cite{Comsa:2019rcz} saddles, we select an outgoing eigenvector tangent to its invariant chiral sector and follow a direct reflected orbit to $SO(8)$. We integrate the fourteen-dimensional first-order equations~(\ref{eq:g2flow}) and check each orbit against second-order FLRW evolution with the same scalar metric. The four representatives in Table~\ref{tab:walls} and Fig.~\ref{fig:walls} accelerate throughout, with peak $\epsilon_H$ ranging from $0.0389$ to $0.1742$. By Eq.~(\ref{eq:g2_eps}) their reflected potentials and goldstino metrics stay positive. Their entropy growth factors depend only on the endpoint Hubble rates, ranging from $1.199$ for $G_2$ to $2.307$ for $SO(3)$, with an exact factor of two for $U(1)^2$. On each orbit $|w|\ge0.558$, so the phase is well defined. The K\"ahler phase cancellation of Appendix~\ref{app:s7_phase} then gives a minimum diagonal propagation-matrix entry $|c_1|\simeq0.944$ over the four representatives. The light visible chiralinos enter the coupled high-frequency propagation problem.

Linearizing the full fourteen-dimensional first-order BPS flow~(\ref{eq:g2flow}) in an orthonormal frame at each initial saddle gives a symmetric Jacobian $J$ ($d\,\delta\hat\phi/dN = J\,\delta\hat\phi$) related identically to the reflected scalar mass matrix $\mathcal{M}_-^2\equiv\mathcal{M}^2[V_-]$ through the Hamilton--Jacobi endpoint identity (derived in Appendix~\ref{app:s7_hj})
\begin{equation}\label{eq:hj_saddle}
\frac{\mathcal{M}_-^2}{H_-^2} = -3J - J^2 .
\end{equation}
For an eigenvalue $\lambda$ of $J$, the two homogeneous FLRW exponents in e-fold time are $\lambda$ and $-3-\lambda$. A positive $\lambda$ is an outgoing BPS direction. If $\lambda<-3$, the first-order solution decays while its second-order partner grows. Table~\ref{tab:walls} counts both possibilities at the four initial saddles, including fluctuations orthogonal to the invariant sector. Figure~\ref{fig:walls}(b) follows the lowest off-slice masses along the selected orbits.
\begin{itemize}[leftmargin=1.6em,itemsep=2pt]
\item \emph{$G_2$.} The only outgoing BPS direction lies inside the one-chiral disk and has rate $\sqrt{6}-1$. All twelve disk-orthogonal masses are positive at the endpoints and along the sampled orbit. The smallest ratio $m_{\perp,{\rm eff}}^2/H_-^2$ is approximately $1.425$ at the initial saddle, where both in-disk singlets are tachyonic.
\item \emph{$SU(3)\times U(1)$.} Both outgoing BPS directions lie in the two-chiral sector, with rates $0.5616$ and $1.5616$. Two in-sector axions start at $m_-^2/H_-^2=-2$. All ten masses orthogonal to the sector remain positive in the numerical evolution, with a minimum of $14/9$ in curvature units at the saddle.
\item \emph{$U(1)^2$ and $SO(3)$.} Of the eight real scalars orthogonal to each three-chiral sector, four are tachyonic at the $U(1)^2$ saddle (two each at $m_-^2/H_-^2=-8.679$ and $-3.067$) and two at the $SO(3)$ saddle (both at $-3.818$). Each saddle has two outgoing off-slice BPS directions. At $U(1)^2$ they grow faster than the direct wall ($1.8059$ versus $\sqrt{3}$). At $SO(3)$ the fastest outgoing direction lies in the invariant sector ($2.8025$ versus $0.9632$ off-slice).
\end{itemize}
The $SU(3)\times U(1)$ and $SO(3)$ saddles each have a two-dimensional unstable manifold tangent to the invariant chiral sector and a one-parameter family of direct walls to $SO(8)$. The limiting trajectories pass through $G_2$ in two steps, as in the parent AdS flows of Ref.~\cite{Bobev:2019dik}, Section~6, Figs.~6.1--6.2. The peak $\epsilon_H$ and minimum off-slice mass in Table~\ref{tab:walls} refer to the selected member of each family. We also find accelerating reflected trajectories near the two separatrices. Figure~\ref{fig:walls}(a) follows one such $SO(3)\to G_2\to SO(8)$ trajectory. Its finite dwell time near $G_2$ depends on the initial displacement from the separatrix. On the exact heteroclinic first leg the approach to $G_2$ takes infinite e-fold time.

\begin{table}[!htb]
\centering
\small
\setlength{\tabcolsep}{3.2pt}
\renewcommand{\arraystretch}{1.16}
\begin{adjustbox}{max width=\linewidth}
\begin{tabular}{@{}lccccccc@{}}
\toprule
 & \multicolumn{2}{c}{Initial saddle (tan+$\perp$)} & \multicolumn{5}{c}{Direct trajectory to $SO(8)$}\\
\cmidrule(lr){2-3}\cmidrule(l){4-8}
Saddle & BPS exits & Growing FLRW & $S_{\rm fin}/S_{\rm ini}$ & $\min|w|$ & $\max\epsilon_H$ & $\min\dfrac{m_{\perp,{\rm eff}}^2}{H_-^2}$ & $\min|c_1|$\\
\midrule
$G_2$ & $1+0$ & $2+0$ & $1.199$ & $0.868$ & $0.0389$ & $+1.425$ & $0.987$\\
$SU(3)\times U(1)$ & $2+0$ & $3+0$ & $1.299$ & $0.824$ & $0.0575$ & $+1.556$ & $0.981$\\
$U(1)^2$ & $1+2$ & $2+4$ & $2.000$ & $0.619$ & $0.1489$ & $-8.68$ & $0.952$\\
$SO(3)$ & $2+2$ & $4+2$ & $2.307$ & $0.558$ & $0.1742$ & $-3.82$ & $0.944$\\
\bottomrule
\end{tabular}
\end{adjustbox}
\caption{First-order exits and growing homogeneous cosmological modes among the fourteen retained scalars. The two summands count directions tangent and orthogonal to the invariant chiral sector. The orthogonal sectors have dimensions $12,10,8,8$, respectively. The mass column gives the lowest sampled curvature-corrected off-slice mass, including the endpoints. Entropy growth is fixed by the endpoint Hubble rates in Table~\ref{tab:s7_points}; the four extrema refer to the selected trajectory.}
\label{tab:walls}
\end{table}

\paragraph{Scope of the four-dimensional truncation.}
All results of this section concern the four-dimensional reflected action of the fourteen retained scalars, and three features of the parent delimit their interpretation. First, the parent has no scale separation. At the round $SO(8)$ endpoint, flux quantization gives $M_{11} L_E\sim N_{\rm M2}^{1/6}$ and dimensional reduction gives $M_pL_E\sim N_{\rm M2}^{3/4}$~\cite{Freund:1980xh,Aharony:2008ug}. The eleven-dimensional curvature becomes small in Planck units at large flux, while $m_{\rm KK}\sim L_E^{-1}=H_-$ throughout that limit. The fourth root of the reflected goldstino energy scales as $U_-^{1/4}/M_{11}\sim N_{\rm M2}^{5/24}$ at this endpoint, as does the fourth root of the parent AdS energy density; this ratio alone cannot decide local control, which depends on the internal profile and couplings of the source. Second, the Kaluza--Klein tower is not reflected. Ces\`aro, Larios and Varela computed the stationary KK spectra of the parent $U(1)^2$ and $SO(3)$ AdS solutions~\cite{Cesaro:2021haf}, and the round-sphere tower includes scalars with $\Delta>3$~\cite{Biran:1983iy,Sezgin:1983ik,Sezgin:2020avr}. Extending the same Hessian sign reversal to these scalars would make them tachyonic by Eq.~(\ref{eq:dict}); their goldstino couplings would have to be specified to decide their masses in an enlarged theory. Third, warping supplies no parametric separation either. For the parent geometries of Ref.~\cite{Pilch:2026ibz}, define $\Omega(q)$ as the inverse square root of their warp factor. The metric then reads
\[
 d\hat s_{11}^2=(-6/V_0)\,\Omega(q)^2\,ds^2(\mathrm{AdS}_4)+ds_7^2,\qquad V_0<0 .
\]
Across the five supersymmetric vacua, $\Omega$ ranges from $1$ to $2.01$, so local redshifts supply no parametric separation. Within the truncation, the trajectories accelerate to the $SO(8)$ image and have no classical exit into a decelerating phase.\footnote{A positive stationary minimum with fourteen positive masses would violate the refined de Sitter criterion if these fields exhausted the scalar spectrum~\cite{Ooguri:2018wrx}. An arbitrarily long dS phase would also conflict with trans-Planckian censorship~\cite{Bedroya:2019snp}. Both comparisons would require control of the reflected solution beyond the truncation.} The primordial spectra in Eq.~(\ref{eq:pivots}) belong to the separate theory in Section~\ref{sec:infinite}.

\section{Discussion and conclusions}\label{sec:conclusions}

Gravitino-mass stabilization gives a supersymmetric edge a finite curvature scale even when the distance to it is infinite. The reflected energy inherits this scale. Our results identify additional information that can be carried through the reflection. At a finite edge the uplift gradient and Hessian govern the transfer of the stationary point and its masses. At the infinite-distance edge of our constant-gravitino-mass model, the uplift profile sets the leading approach to the plateau in canonical distance. These are complementary ways to turn the restoration condition of SHS~\cite{Cagan:2025rbc} into statements about an effective theory (Table~\ref{tab:compare}).

Connectivity is a property of paths through the paired domain. Letting the volume move gives an exact static threshold in the leading positive-energy KKLT--KPV model. At $M=35$ the adiabatic valley misses a bridge, and at $M=13$ so does the fixed-volume test. The type~IIB examples exhibit a separate obstruction: the simultaneous stability window is empty. For all 307,771 paired candidates classified as local minima, every closed-string modulus in the AdS image violates the BF bound, independently of how the uplift is continued across the barrier. Equation~(\ref{eq:floorwindow}) explains why: a stable pair requires $m_{\rm min}<\frac32 L_{\mathcal B}^{-1}$, whereas controlled stabilization makes moduli heavy (with measured median $m_{\rm min}^2L_{\mathcal B}^2=502$ and minimum $16.58$, comparable to the single-modulus KKLT scale). The limiting $SO(8)$ image, with all retained squared masses equal to $2H_-^2$, shows that the same dictionary yields a stable spectrum when the scalars sit at the curvature scale, as they do in the truncation. In the throat examples the small probe radii delimit the interpretation of the barrier results.

A different kind of information transfers along the $S^7$ walls. On the AdS side the warp factor measures the change in the classical holographic $F$-function. In the reflected theory that same function measures the area of an expanding universe's apparent horizon. Equation~(\ref{eq:flow_entropy}) fixes their relative normalization everywhere on the matched orbit. The four representative cosmologies interpolate between fixed-point entropies, with growth factors set by the parent free-energy ratios; for the $\mathcal N=2$ saddle this ratio is the localization result $3\sqrt3/4$. The ordering of free energies along the parent flow thus becomes the growth of horizon entropy along the cosmology. This gives the AdS parent a quantitative role during the evolution, in addition to fixing the end-point data.

The same walls illustrate how much the first-order construction leaves to the second-order theory. The four saddles have successively one, two, three and four outgoing BPS directions, yet the homogeneous cosmological system has two, three, six and six growing scalar modes, respectively. The one-direction result for $G_2$ accompanies twelve positive curvature-corrected masses normal to the invariant disk on the sampled orbit. Inside the disk, both singlets have growing cosmological solutions at the saddle, including the singlet whose first-order perturbation decays. At the other saddles an invariant-sector calculation can also miss unstable directions. Thus the retained fields control both sides of the story. Away from the adiabatic valley they can supply a bridge, and away from an invariant sector they can change the stability assessment.

The eleven-dimensional uplifts fix the parent AdS backgrounds~\cite{Pilch:2026ibz}, whose KK scale is of order the curvature scale; the wall evolution and the entropy relation therefore concern the four-dimensional Einstein theory in the stated truncation.

\paragraph{Outlook.} Several extensions would sharpen these statements. In the type~IIB catalogue, the barrier tests hold the closed-string moduli fixed. Re-minimizing these moduli at each polarization angle would only reproduce the adiabatic valley test, which can miss an existing bridge (Section~\ref{sec:kklt}). The exact static verdict requires a minimax over paths, as in Eq.~(\ref{eq:ds_optimal}) for a single volume modulus, and therefore the uplift and visible floor away from each candidate vacuum. A search for perturbatively stable pairs can screen candidates by their lightest modulus with Eq.~(\ref{eq:floorwindow}), but a stable pair requires the entire scalar spectrum, and in particular the heaviest modulus, to satisfy $m^2\le\frac94H_{\rm dS}^2$. On the $S^7$ walls, $S_{\rm app}=2F_{\rm holo}$ holds at classical Einstein order. At the $SO(8)$ endpoint the large-$N_{\rm M2}$ ABJM partition function is known to all orders in $1/N_{\rm M2}$~\cite{Fuji:2011km,Marino:2011eh}, and Ref.~\cite{Bobev:2022lcc} used precision holography to extend the stationary relation beyond leading order. Whether a corrected form of Eq.~(\ref{eq:flow_entropy}) holds along the flow is open. Finally, specifying the goldstino couplings of the Kaluza--Klein tower would decide whether the stable $SO(8)$ image survives in an enlarged theory.

Across the examples, supersymmetry restoration fixes the limiting curvature, while the geometry of the approach and the falloff of the uplift determine what further information survives the reflection.

\section*{Acknowledgments}
The author is grateful to the team behind Ref.~\cite{Compagnin:2026pwm} for making their numerical data available, and acknowledges the extensive use of AI tools (OpenAI Codex, Anthropic Claude, and Google Gemini) at various stages of this work. The author is responsible for the scientific content. This work was supported in part by the Istanbul Technical University Research Fund under grant No.~2026-49066.

\paragraph{Data and code availability.}
The type~IIB results use the public catalogue~\cite{Compagnin:2026data}, revision \href{https://huggingface.co/datasets/kklt-cornell/deSitter-2026/tree/d35cad1745de44913b88c855ee5a950db5202725}{\texttt{d35cad1745de}}.

\appendix
\section{Two checks on the visible sector}
\subsection{Warped conifold at fixed volume}\label{app:conifold}
Let $T=\sigma$ be fixed at $D_T W|_{Z=0}=0$ and set $\chi=|Z|^{1/3}$. In the local two-field action take $K=-3\ln(T+\bar T-c_0|Z|^{2/3})$ with $c_0>0$, and $W=W_T(T)+W_Z(Z)$ with $W_Z(0)=0$. Here $W_T$ denotes the volume superpotential evaluated at $\sigma$ and $m_E^2=|W_T|^2/(2\sigma)^3$. Keeping the mixed inverse-metric terms before fixing $\sigma$, the expansion gives
\begin{equation}\label{eq:conifold_sugra}
\begin{aligned}
F_{\rm vis}^2 &= \frac{3|W_T|^2 c_0}{16\sigma^4}\,\chi^2 + \frac{3}{4\sigma^3}\,\mathrm{Re}\big(\bar W_T Z\partial_Z W_Z\big) + \left(\frac{3|\partial_Z W_Z|^2}{4c_0\sigma^2} + \frac{9|W_T|^2 c_0^2}{32\sigma^5}\right)\chi^4 + \cdots ,\\
V_{\rm vis} &= -3m_E^2 - \frac{3|W_T|^2 c_0}{8\sigma^4}\,\chi^2 + \frac{3}{4\sigma^3}\,\mathrm{Re}\big[\bar W_T(Z\partial_Z W_Z - W_Z)\big]\\
&\quad + \left(\frac{3|\partial_Z W_Z|^2}{4c_0\sigma^2} - \frac{9|W_T|^2 c_0^2}{32\sigma^5}\right)\chi^4 + \cdots .
\end{aligned}
\end{equation}
The canonically normalized radial displacement is $\tilde\chi=\sqrt{3c_0/\sigma}\,\chi$ at leading order. The quadratic potential term is $-m_E^2\tilde\chi^2$, giving $m^2_{\tilde\chi}=-2m_E^2$. For $W_Z=c_{\log}Z(\ln Z-1)+c_{\rm lin}Z$~\cite{Gukov:1999ya}, one has $Z\partial_ZW_Z-W_Z=c_{\log}Z$. The logarithm in the cubic cross term of $F_{\rm vis}^2$ cancels in $V_{\rm vis}$. The quadratic term therefore dominates both the flux contribution of order $\chi^4\ln^2\chi$ and a quartic anti-brane uplift at fixed volume. This local expansion uses supersymmetric volume stabilization; setting $\partial_T W=0$ beforehand would change the leading powers.

\subsection{The real branch of a seven-field STU floor}\label{app:stu}
Take seven fields $z_a=(T_1,T_2,T_3,S,U_1,U_2,U_3)$, with positive saxions $t_a=\mathrm{Re}\,z_a$. Consider the four-dimensional STU model
\begin{equation}\label{eq:STU}
 k=-\sum_{a=1}^7\ln(z_a+\bar z_a),\qquad w=w_1+w_2,\qquad
 w_1=c_1T_1T_2T_3,\quad w_2=c_2 S U_1U_2U_3 ,
\end{equation}
where $c_1,c_2>0$. On the real slice $t_a\partial_a w$ equals the monomial containing $z_a$ while $t_a k_a w=-w/2$, so all $D_a w$ vanish if and only if $w_1=w_2$, leaving six real moduli with constant $m_{3/2}^2=c_1c_2/32$ via $\prod_a t_a=w_1w_2/(c_1c_2)$; quantized compactifications also impose flux and tadpole constraints~\cite{Aldazabal:2006up,Aldazabal:2010ef}.

For the orthonormal frame $e_{\hat a}{}^a=2t_a$, let $s_a=+1$ in the first monomial and $s_a=-1$ in the second. At $D_a w=0$ the dimensionless symmetric fermion matrix is
\begin{equation}
 M_{\hat a\hat b}=\frac{4t_at_b D_aD_b w}{w}
 =s_as_b-\delta_{ab}.
\end{equation}
The eigenvalues are $6$ along $s$ and $-1$ (sixfold) orthogonal to it. Equation~(\ref{eq:chiral_stab}) gives reflected squared masses $\{-40,-28\}H_-^2$ for the heavy pair and $\{0,2\}H_-^2$ for each tangent multiplet at zero uplift, illustrating the transverse data lost in a single-field truncation.

\section{Mode evolution on the reflected plateau}\label{app:modes}
For $\nu=2$ we evolve the homogeneous scalar in the reflected potential~(\ref{eq:edgeinf}) until $\epsilon_H=1$ and then integrate the Mukhanov--Sasaki equations for the comoving curvature mode $v_k$ and the tensor mode $u_k$ in conformal time $\tau$ ($d\tau=dt/a$)~\cite{Mukhanov:1985rz,Sasaki:1986hm},
\begin{equation}\label{eq:ms_modes}
\begin{aligned}
\frac{d^2 v_k}{d\tau^2} + \left(k^2 - \frac{1}{z}\frac{d^2 z}{d\tau^2}\right)v_k &= 0, &\qquad
z &\equiv \frac{a\dot\varphi}{H}, &\qquad
\mathcal{P}_{\mathcal{R}}(k) &= \frac{k^3}{2\pi^2}\left|\frac{v_k}{z}\right|^2,\\
\frac{d^2 u_k}{d\tau^2} + \left(k^2 - \frac{1}{a}\frac{d^2 a}{d\tau^2}\right)u_k &= 0, &\qquad
\mathcal{P}_t(k) &= \frac{4k^3}{\pi^2}\left|\frac{u_k}{a}\right|^2, &\qquad
r &\equiv \frac{\mathcal{P}_t}{\mathcal{P}_{\mathcal{R}}},
\end{aligned}
\end{equation}
where $\mathcal{P}_t$ sums both tensor polarizations. We initialize the modes in the Bunch--Davies state deep inside the horizon and read out the spectra after horizon exit. Both modes start at $k/(aH)=200$ with $v_k,u_k=e^{-ik\tau}/\sqrt{2k}$. We evaluate the spectra at $k/(aH)=10^{-3}$ and extract the logarithmic scalar slope across $\ln(k/k_*)=\pm0.05$. The resulting pivots are given in Eq.~(\ref{eq:pivots}), with the gravitino mass fixed by the scalar amplitude.

\section{Fourteen-scalar geometry, BPS Jacobian, and curved-space stability on the seven-disk manifold}\label{app:seven_disk}
This appendix collects the self-contained algebraic derivations and exact critical-point data underlying Section~\ref{sec:images}.

\subsection{Fano-plane superpotential and critical-point coordinates}\label{app:s7_points}
In the $\mathbb{Z}_2^3$-invariant seven-disk truncation~(\ref{eq:SO8}), the K\"ahler potential $k=-\sum_{a=1}^7\ln(1-|z_a|^2)$ equips the fourteen real scalars with the product Poincar\'e metric $G_{x_a x_b}=G_{y_a y_b}=2\,\delta_{ab}/(1-|z_a|^2)^2$, where $z_a=x_a+i y_a$. In the holomorphic superpotential~(\ref{eq:SO8}), the seven cubic Fano-plane triples and their seven complementary quartic index sets are
\begin{equation}\label{eq:fano_sets}
\begin{aligned}
\mathcal{F}_3 &= \big\{(1,2,4),(1,3,6),(1,5,7),(2,3,5),(2,6,7),(3,4,7),(4,5,6)\big\},\\
\mathcal{F}_4 &= \big\{(3,5,6,7),(2,4,5,7),(2,3,4,6),(1,4,6,7),(1,3,4,5),(1,2,5,6),(1,2,3,7)\big\}.
\end{aligned}
\end{equation}
The five known supersymmetric AdS$_4$ critical points of $SO(8)$ gauged supergravity sit inside the following symmetry-invariant chiral subtruncations of Eq.~(\ref{eq:SO8}):
\begin{itemize}[leftmargin=1.6em,itemsep=1pt,topsep=3pt]
\item $SO(8)$ ($0$-parameter origin): $z_1=\dots=z_7=0$.
\item $G_2$ ($1$-chiral diagonal): $z_1=z_2=z_3=z_4=z_5=z_6=z_7\equiv z$.
\item $SU(3)\times U(1)$ ($2$-chiral): $z_1=-z_2=-z_5=z_6$, $z_3=-z_4=-z_7$.
\item $U(1)^2$ ($3$-chiral): $z_3=z_7=0$, $z_1=-z_2$, $z_5=z_6$, with independent $z_4$.
\item $SO(3)$ ($3$-chiral): $z_1=z_5=z_7$, $z_2=z_3=z_6$, with independent $z_4$.
\end{itemize}
Table~\ref{tab:s7_points} lists the independent coordinates and the Hubble and entropy ratios at these points. For a wall ending at $SO(8)$, the entropy growth factor is the square of the initial-to-final Hubble ratio.

\begin{table}[!htb]
\centering
\small
\setlength{\tabcolsep}{3.2pt}
\renewcommand{\arraystretch}{1.16}
\begin{adjustbox}{max width=\linewidth}
\begin{tabular}{@{}llccc@{}}
\toprule
Vacuum & Independent disk coordinates $z_a$ & $|w|$ & $H/H_{SO(8)}$ & $S_{\rm fin}/S_{\rm ini}$\\
\midrule
$SO(8)$ & $z_1=\dots=z_7=0$ & $1.000000$ & $1.000000$ & $1.000000$\\
$G_2$ & $\frac{1+z}{1-z}=\frac{\sqrt{5}+i}{\sqrt{2}\,3^{1/4}}$ & $0.868179$ & $1.094804$ & $1.198596$\\
 & $z=0.142565+0.209269\,i$ & & & \\
$SU(3)\times U(1)$ & $z_1=-i(\sqrt{3}-\sqrt{2})=-0.317837\,i$ & $0.823711$ & $1.139754$ & $1.299038$\\
 & $z_3=2-\sqrt{3}=0.267949$ & & & \\
$U(1)^2$ & $z_1=\frac{\sqrt{3}-1}{2}(1+i)=0.366025+0.366025\,i$ & $0.618802$ & $1.414214$ & $2.000000$\\
 & $z_5=\frac{\sqrt{3}-1}{2}(-1+i)$,\quad $z_4=-i/\sqrt{3}=-0.577350\,i$ & & & \\
$SO(3)$ & $z_1=0.316202+0.516284\,i$,\quad $z_2=-0.169636+0.141574\,i$ & $0.558037$ & $1.518824$ & $2.306827$\\
 & $z_4=0.483321-0.386406\,i$ & & & \\
\bottomrule
\end{tabular}
\end{adjustbox}
\caption{Coordinates of the five supersymmetric AdS$_4$ critical points in the seven-disk truncation~(\ref{eq:SO8}). The $SO(8)$, $G_2$, $SU(3)\times U(1)$ and $U(1)^2$ entries include closed forms. The $SO(3)$ coordinates are numerical. The last two columns give the initial Hubble rate in units of $H_{SO(8)}$ and the entropy growth to $SO(8)$, equal to the square of that ratio. For $G_2$, $SU(3)\times U(1)$ and $U(1)^2$ the exact entropy ratios are $2^{5/2}3^{9/4}/5^{5/2}$, $3\sqrt{3}/4$ and $2$, respectively. The corresponding Hubble ratios for $SU(3)\times U(1)$ and $U(1)^2$ are $3^{3/4}/2$ and $\sqrt{2}$.}
\label{tab:s7_points}
\end{table}

The dashed curve in Fig.~\ref{fig:walls}(a) is selected by the following initial disk coordinates on the $SO(3)$ slice:
\[
\begin{aligned}
 z_1 &= \phantom{-}0.3161997220062128 + 0.5162801226273422\,i,\\
 z_2 &=           -0.1696342338017181 + 0.1415725760185956\,i,\\
 z_4 &= \phantom{-}0.4833177593460822 - 0.3864025562847569\,i .
\end{aligned}
\]
The slice identifications above fix the other four disks. Equation~(\ref{eq:g2flow}) fixes the velocities. We evolve forward and set the origin of the plotted e-fold coordinate at the first maximum of $\epsilon_H$.

\subsection{K\"ahler phase cancellation and gravitino sound speed on BPS flows}\label{app:s7_phase}
On any K\"ahler manifold with real kinetic term $-\frac12 G_{ij}\partial\phi^i\partial\phi^j = -k_{a\bar b}\partial z^a\partial\bar z^{\bar b}$, writing the first-order BPS flow~(\ref{eq:g2flow}) with $\mathcal{W}=e^{k/2}|w|$ in complex coordinates gives $dz^a/dN = -2k^{a\bar b}\partial_{\bar b}\ln\mathcal{W}$. Since $2\partial_{\bar b}\ln\mathcal{W} = \partial_{\bar b}k + (\partial_{\bar b}\bar w)/\bar w = \overline{D_b w/w}$ and $H_-=\mathcal{W}$, the cosmic-time velocity is
\begin{equation}\label{eq:bps_complex}
\dot z^a = H_-\frac{dz^a}{dN} = -H_-\,k^{a\bar b}\,\overline{\left(\frac{D_b w}{w}\right)} .
\end{equation}
Using $\partial_t\arg w = \mathrm{Im}\sum_a (\partial_a w/w)\dot z^a$ and the K\"ahler $U(1)$ connection $A_t\equiv\frac{i}{2}(k_a\dot z^a - k_{\bar a}\dot{\bar z}^{\bar a})=-\mathrm{Im}(k_a\dot z^a)$ (in the Freedman--Van Proeyen convention~\cite{Freedman:2012zz}), we obtain
\begin{equation}\label{eq:phase_proof}
\partial_t\arg w - A_t
= \mathrm{Im}\!\left(\sum_a \frac{\partial_a w + k_a w}{w}\,\dot z^a\right)
= \mathrm{Im}\!\left(\sum_a \frac{D_a w}{w}\,\dot z^a\right) = -H_-\,\mathrm{Im}\!\left(k^{a\bar b}\frac{D_a w}{w}\,\overline{\left(\frac{D_b w}{w}\right)}\right)
\equiv 0 ,
\end{equation}
because $k^{a\bar b}$ is Hermitian and the contracted quadratic form is strictly real. The K\"ahler-covariant time derivative $\mathcal{D}_t(e^{k/2}w)\equiv(\partial_t-iA_t)(e^{k/2}w) = e^{i\arg w}[\dot m_{3/2}+i(\partial_t\arg w-A_t)m_{3/2}]$ therefore reduces identically to $e^{i\arg w}\dot m_{3/2}$. Since $m_{3/2}=H_-$ and $\dot H_-=-\epsilon_H H_-^2$ on the BPS flow, this gives $|\mathcal{D}_t(e^{k/2}w)|^2=\dot m_{3/2}^2=\epsilon_H^2 m_{3/2}^4$, establishing Eq.~(\ref{eq:g2_phase}).

In the coupled two-fermion system of the longitudinal gravitino $\theta=\gamma^i\psi_i$ and the orthogonal visible chiralino $\Upsilon$~\cite{Kolb:2021xfn,Dudas:2021njv}, the diagonal entry $c_1$ of the unitary propagation matrix $\mathbf{C}$ ($\mathbf{C}\mathbf{C}^\dagger=\mathbf{I}_2$) obeys
\begin{equation}\label{eq:c1_general}
|c_1|^2 = \frac{(p_{\rm tot} - 3m_{3/2}^2)^2 + 4\,|\mathcal{D}_t(e^{k/2}w)|^2}{(\rho_{\rm tot} + 3m_{3/2}^2)^2} .
\end{equation}
(When $m_{3/2}$ is constant and $|F_{\rm vis}|=0$, Eq.~(\ref{eq:c1_general}) reduces immediately to $|c_1|=|U_--Y|/(U_-+Y)$, recovering Eq.~(\ref{eq:cs}).) Along any zero-uplift reflected BPS flow~(\ref{eq:g2flow}), $\rho_{\rm tot}=3H_-^2=3m_{3/2}^2$, $p_{\rm tot}=Y_--V_-=(2\epsilon_H-3)m_{3/2}^2$, and $|\mathcal{D}_t(e^{k/2}w)|^2=\epsilon_H^2 m_{3/2}^4$, so $p_{\rm tot}-3m_{3/2}^2=-2(3-\epsilon_H)m_{3/2}^2$ and $\rho_{\rm tot}+3m_{3/2}^2=6m_{3/2}^2$. Substituting into Eq.~(\ref{eq:c1_general}) yields Eq.~(\ref{eq:g2_cs}) directly:
\begin{equation}\label{eq:c1_proof}
\begin{aligned}
|c_1|^2 &= \frac{4\big[(3-\epsilon_H)^2 + \epsilon_H^2\big]}{36}
= 1 - \frac{2}{3}\epsilon_H + \frac{2}{9}\epsilon_H^2
= \frac{1}{2} + \frac{2}{9}\!\left(\epsilon_H - \frac{3}{2}\right)^2 \ge \frac{1}{2} ,\\
|\Delta_{\rm mix}|^2 &= 1 - |c_1|^2 = \frac{2}{3}\epsilon_H - \frac{2}{9}\epsilon_H^2 .
\end{aligned}
\end{equation}

\subsection{Curved-field-space Riemann shift on the seven-disk product}\label{app:s7_riemann}
Each factor in the seven-disk scalar manifold $(\mathrm{SU}(1,1)/\mathrm{U}(1))^7$ has line element $ds_a^2 = 2|dz_a|^2/(1-|z_a|^2)^2$. Comparing with the constant-curvature Poincar\'e-disk metric $ds^2 = 4(-K_G)^{-1}|dz|^2/(1-|z|^2)^2$ fixes the Gaussian curvature of every disk to $K_G=-2$. Because the metric is a direct product of seven two-dimensional disks, its Riemann tensor is strictly block-diagonal across disk index $a\in\{1,\dots,7\}$,
\begin{equation}\label{eq:prod_riemann}
\mathbb{R}_{IJKL} = K_G\big(G_{IK}G_{JL} - G_{IL}G_{JK}\big)
\qquad\text{for } I,J,K,L \text{ in the same disk } a,
\end{equation}
and vanishes whenever indices belong to distinct disks. Decompose the background velocity $\dot\phi^I = \dot\Phi\,\hat\sigma^I$ (with $\dot\Phi^2 = 2Y_- = 2\epsilon_H H_-^2$ and unit-norm $\hat\sigma=(\hat\sigma_1,\dots,\hat\sigma_7)$, $\sum_{a=1}^7|\hat\sigma_a|^2=1$) and any unit-norm perturbation $\hat\alpha=(\hat\alpha_1,\dots,\hat\alpha_7)$ ($\sum_{a=1}^7|\hat\alpha_a|^2=1$) into their seven two-dimensional disk components. Contracting Eq.~(\ref{eq:prod_riemann}) yields the exact quadratic form of the isocurvature Riemann shift in Eq.~(\ref{eq:g2_riemann}):
\begin{equation}\label{eq:riemann_exact}
\frac{\Delta m_{\perp,-}^2}{H_-^2}
\equiv -\frac{\mathbb{R}_{IKLJ}\hat\alpha^I\dot\phi^K\dot\phi^L\hat\alpha^J}{H_-^2}
= \frac{K_G\,\dot\Phi^2}{H_-^2}\sum_{a=1}^7\Big(|\hat\sigma_a|^2|\hat\alpha_a|^2 - (\hat\sigma_a\cdot\hat\alpha_a)^2\Big) = -4\epsilon_H\sum_{a=1}^7 |\hat\sigma_a|^2|\hat\alpha_a|^2\sin^2\phi_a ,
\end{equation}
where $\phi_a$ is the angle between $\hat\sigma_a$ and $\hat\alpha_a$ inside disk $a$. Since $0\le\sin^2\phi_a\le 1$ and $\sum_{a=1}^7|\hat\alpha_a|^2=1$, every eigenvalue of the Riemann shift obeys the exact product-manifold bound
\begin{equation}\label{eq:riemann_bound}
\frac{\Delta m_{\perp,-}^2}{H_-^2} \in \left[-4\epsilon_H\max_{1\le a\le 7}|\hat\sigma_a|^2,\ 0\right]
\subseteq \big[-4\epsilon_H,\ 0\big] .
\end{equation}
Along the $G_2$-invariant diagonal $z_1=\dots=z_7$, all seven disks share equal velocity weight $|\hat\sigma_a|^2=1/7$, immediately specializing Eq.~(\ref{eq:riemann_bound}) to the $[-\frac{4}{7}\epsilon_H, 0]$ bound quoted in Eq.~(\ref{eq:g2_riemann}). Sampling the four representative direct trajectories as in Section~\ref{sec:fluct}, Eq.~(\ref{eq:riemann_exact}) gives the sampled peak disk weights and minimum shifts of the full fourteen-scalar and off-slice spectra:
\[
\renewcommand{\arraystretch}{1.10}\arraycolsep=8pt
\begin{array}{@{}lcccc@{}}
 & G_2 & SU(3)\times U(1) & U(1)^2 & SO(3)\\[2pt]
\max_a|\hat\sigma_a|^2 & 1/7 & 0.1753 & 0.2983 & 0.2701\\
\min\Delta m^2/H_-^2\ \text{(all fourteen)} & -0.0222 & -0.0374 & -0.1434 & -0.1762\\
\min\Delta m^2/H_-^2\ \text{(off-slice)} & -0.0222 & -0.0374 & -0.1132 & -0.1571\\
-4\max\epsilon_H & -0.1555 & -0.2298 & -0.5955 & -0.6969
\end{array}
\]
Each shift lies well inside the general bound in the last row.

\subsection{Hamilton--Jacobi identity at the initial saddle and outgoing BPS spectrum}\label{app:s7_hj}
Differentiating the fourteen-scalar Hamilton--Jacobi identity $V_- = 3\mathcal{W}^2 - 2G^{KL}\partial_K\mathcal{W}\,\partial_L\mathcal{W}$ covariantly twice using $\nabla_I G^{KL}=0$ gives
\begin{equation}\label{eq:hj_diff}
\begin{aligned}
\partial_J V_- &= 6\mathcal{W}\,\partial_J\mathcal{W} - 4G^{KL}(\nabla_J\partial_K\mathcal{W})\,\partial_L\mathcal{W},\\
\nabla_I\partial_J V_- &= 6\partial_I\mathcal{W}\,\partial_J\mathcal{W} + 6\mathcal{W}\,\nabla_I\partial_J\mathcal{W}
- 4G^{KL}(\nabla_I\nabla_J\partial_K\mathcal{W})\,\partial_L\mathcal{W} - 4G^{KL}(\nabla_J\partial_K\mathcal{W})(\nabla_I\partial_L\mathcal{W}) .
\end{aligned}
\end{equation}
At any stationary critical point of $\mathcal{W}$ ($\partial_K\mathcal{W}=0$, where $H_-=\mathcal{W}>0$), the first-derivative terms vanish. Meanwhile, linearizing the first-order BPS velocity $v^I\equiv d\phi^I/dN$, given by $-2G^{IK}\partial_K\ln\mathcal{W}$, at $\partial_K\mathcal{W}=0$ defines the covariant Jacobian operator
\begin{equation}\label{eq:J_def}
J^I{}_J \equiv \nabla_J v^I\Big|_{\partial\mathcal{W}=0} = -\frac{2}{H_-}\,G^{IK}\nabla_J\partial_K\mathcal{W} ,
\end{equation}
which is symmetric in an orthonormal frame because $\nabla_I\partial_J\mathcal{W}=\nabla_J\partial_I\mathcal{W}$. Substituting $G^{IK}\nabla_K\partial_J\mathcal{W} = -\tfrac12 H_- J^I{}_J$ into $\mathcal{M}_-^2{}^I{}_J \equiv G^{IK}\nabla_K\partial_J V_-$ in Eq.~(\ref{eq:hj_diff}) yields Eq.~(\ref{eq:hj_saddle}) immediately:
\begin{equation}\label{eq:hj_proof}
\frac{\mathcal{M}_-^2{}^I{}_J}{H_-^2}
= \frac{6}{H_-}\!\left(-\frac{H_-}{2}\,J^I{}_J\right) - \frac{4}{H_-^2}\!\left(-\frac{H_-}{2}\,J^I{}_K\right)\!\left(-\frac{H_-}{2}\,J^K{}_J\right)
= -3J^I{}_J - (J^2)^I{}_J .
\end{equation}
At a critical point each eigenvalue $\lambda$ of $J$ gives a scalar squared mass $m_-^2/H_-^2=-\lambda(\lambda+3)$. For a tachyon, the two second-order FLRW exponents are $\rho_\pm=(-3\pm\sqrt{9-4m_-^2/H_-^2})/2$, with $\rho_+>0$ and $\rho_-<-3$. The BPS flow selects one of the two roots for each scalar. For the $G_2$ singlet with $m_-^2/H_{G_2}^2=-4-\sqrt{6}$ it selects the growing root $\lambda=\sqrt{6}-1$. For the singlet at $-4+\sqrt{6}$ it selects the decaying root $\lambda=-1-\sqrt{6}$. The latter singlet still admits a growing second-order solution with $\rho_+=\sqrt{6}-2$, the slower of the two growing modes in Eq.~(\ref{eq:g2_modes}).

Table~6.1 of Ref.~\cite{Bobev:2019dik} gives the exponents $\delta$ in a six-real-scalar truncation of the parent theory. With increasing reflected e-fold time the corresponding rates are $\lambda=-\delta$. The table already contains the outgoing $G_2$ rate, both $SU(3)\times U(1)$ rates and the two $SO(3)$ rates tangent to its three-chiral sector. Resolving the fourteen-dimensional Jacobian also counts modes outside these sectors. In particular, two further $SO(3)$ directions grow at rate $0.963244$. The full outgoing spectrum, resolved into tangent and orthogonal modes, is
\begin{itemize}[leftmargin=1.6em,itemsep=1pt,topsep=3pt]
\item $SO(8)$ ($0$ outgoing): $J=-I_{14}$, all fourteen eigenvalues equal $-1$ ($m_-^2/H_-^2=+2$).
\item $G_2$ ($1$ outgoing: $1$ tan, $0$ perp): $\lambda_{\rm tan} = \sqrt{6}-1 \simeq 1.449490$.
\item $SU(3)\times U(1)$ ($2$ outgoing: $2$ tan, $0$ perp): $\lambda_{\rm tan} = \frac{\sqrt{17}-3}{2}\simeq 0.561553$ and $\frac{\sqrt{17}-1}{2}\simeq 1.561553$.
\item $U(1)^2$ ($3$ outgoing: $1$ tan, $2$ perp): $\lambda_{\rm tan} = \sqrt{3}\simeq 1.732051$ and $\lambda_\perp = \frac{\sqrt{5}+\sqrt{3}}{\sqrt{2}}-1\simeq 1.805884$ (multiplicity~$2$).
\item $SO(3)$ ($4$ outgoing: $2$ tan, $2$ perp): $\lambda_{\rm tan} \simeq 1.716316,\ 2.802541$ and $\lambda_\perp \simeq 0.963244$ (multiplicity~$2$).
\end{itemize}

\bibliography{refs}

@article{Kachru:2003aw,
    author = "Kachru, Shamit and Kallosh, Renata and Linde, Andrei D. and Trivedi, Sandip P.",
    title = "{De Sitter vacua in string theory}",
    eprint = "hep-th/0301240",
    archivePrefix = "arXiv",
    reportNumber = "SLAC-PUB-9630, SU-ITP-03-01, TIFR-TH-03-03",
    doi = "10.1103/PhysRevD.68.046005",
    journal = "Phys. Rev. D",
    volume = "68",
    pages = "046005",
    year = "2003"
}

@article{Ooguri:2006in,
    author = "Ooguri, Hirosi and Vafa, Cumrun",
    title = "{On the Geometry of the String Landscape and the Swampland}",
    eprint = "hep-th/0605264",
    archivePrefix = "arXiv",
    reportNumber = "CALT-68-2600, HUTP-06-A017",
    doi = "10.1016/j.nuclphysb.2006.10.033",
    journal = "Nucl. Phys. B",
    volume = "766",
    pages = "21--33",
    year = "2007"
}

@article{Ferrara:2014kva,
    author = "Ferrara, Sergio and Kallosh, Renata and Linde, Andrei",
    title = "{Cosmology with Nilpotent Superfields}",
    eprint = "1408.4096",
    archivePrefix = "arXiv",
    primaryClass = "hep-th",
    reportNumber = "CERN-PH-TH-2014-151",
    doi = "10.1007/JHEP10(2014)143",
    journal = "JHEP",
    volume = "10",
    pages = "143",
    year = "2014"
}

@article{Komargodski:2009rz,
    author = "Komargodski, Zohar and Seiberg, Nathan",
    title = "{From Linear SUSY to Constrained Superfields}",
    eprint = "0907.2441",
    archivePrefix = "arXiv",
    primaryClass = "hep-th",
    doi = "10.1088/1126-6708/2009/09/066",
    journal = "JHEP",
    volume = "09",
    pages = "066",
    year = "2009"
}

@article{Ferrara:2015tyn,
    author = "Ferrara, Sergio and Kallosh, Renata and Thaler, Jesse",
    title = "{Cosmology with orthogonal nilpotent superfields}",
    eprint = "1512.00545",
    archivePrefix = "arXiv",
    primaryClass = "hep-th",
    reportNumber = "MIT-CTP-4741, CERN-PH-TH-2015-274",
    doi = "10.1103/PhysRevD.93.043516",
    journal = "Phys. Rev. D",
    volume = "93",
    number = "4",
    pages = "043516",
    year = "2016"
}

@article{Carrasco:2015iij,
    author = "Carrasco, John Joseph M. and Kallosh, Renata and Linde, Andrei",
    title = "{Minimal supergravity inflation}",
    eprint = "1512.00546",
    archivePrefix = "arXiv",
    primaryClass = "hep-th",
    doi = "10.1103/PhysRevD.93.061301",
    journal = "Phys. Rev. D",
    volume = "93",
    number = "6",
    pages = "061301",
    year = "2016"
}

@article{Carrasco:2015pla,
    author = "Carrasco, John Joseph M. and Kallosh, Renata and Linde, Andrei",
    title = "{$\alpha $-Attractors: Planck, LHC and Dark Energy}",
    eprint = "1506.01708",
    archivePrefix = "arXiv",
    primaryClass = "hep-th",
    doi = "10.1007/JHEP10(2015)147",
    journal = "JHEP",
    volume = "10",
    pages = "147",
    year = "2015"
}

@article{Kallosh:2013yoa,
    author = "Kallosh, Renata and Linde, Andrei and Roest, Diederik",
    title = "{Superconformal Inflationary $\alpha$-Attractors}",
    eprint = "1311.0472",
    archivePrefix = "arXiv",
    primaryClass = "hep-th",
    doi = "10.1007/JHEP11(2013)198",
    journal = "JHEP",
    volume = "11",
    pages = "198",
    year = "2013"
}

@article{Kallosh:2017wnt,
    author = "Kallosh, Renata and Linde, Andrei and Roest, Diederik and Yamada, Yusuke",
    title = "{$ \overline{D3} $ induced geometric inflation}",
    eprint = "1705.09247",
    archivePrefix = "arXiv",
    primaryClass = "hep-th",
    doi = "10.1007/JHEP07(2017)057",
    journal = "JHEP",
    volume = "07",
    pages = "057",
    year = "2017"
}

@article{McDonough:2016der,
    author = "McDonough, Evan and Scalisi, Marco",
    title = {{Inflation from Nilpotent K{\"a}hler Corrections}},
    eprint = "1609.00364",
    archivePrefix = "arXiv",
    primaryClass = "hep-th",
    reportNumber = "DESY-16-172, DESY 16-172",
    doi = "10.1088/1475-7516/2016/11/028",
    journal = "JCAP",
    volume = "11",
    pages = "028",
    year = "2016"
}

@book{Freedman:2012zz,
    author = "Freedman, Daniel Z. and Van Proeyen, Antoine",
    title = "{Supergravity}",
    doi = "10.1017/CBO9781139026833",
    isbn = "978-1-139-36806-3, 978-0-521-19401-3",
    publisher = "Cambridge Univ. Press",
    address = "Cambridge, UK",
    year = "2012"
}

@article{Kallosh:2014wsa,
    author = "Kallosh, Renata and Wrase, Timm",
    title = "{Emergence of Spontaneously Broken Supersymmetry on an Anti-D3-Brane in KKLT dS Vacua}",
    eprint = "1411.1121",
    archivePrefix = "arXiv",
    primaryClass = "hep-th",
    reportNumber = "SU-ITP-14-26",
    doi = "10.1007/JHEP12(2014)117",
    journal = "JHEP",
    volume = "12",
    pages = "117",
    year = "2014"
}

@article{GarciadelMoral:2017vnz,
    author = "Garcia del Moral, Maria P. and Parameswaran, Susha and Quiroz, Norma and Zavala, Ivonne",
    title = "{Anti-D3 branes and moduli in non-linear supergravity}",
    eprint = "1707.07059",
    archivePrefix = "arXiv",
    primaryClass = "hep-th",
    doi = "10.1007/JHEP10(2017)185",
    journal = "JHEP",
    volume = "10",
    pages = "185",
    year = "2017"
}

@article{Kachru:2002gs,
    author = "Kachru, Shamit and Pearson, John and Verlinde, Herman L.",
    title = "{Brane / flux annihilation and the string dual of a nonsupersymmetric field theory}",
    eprint = "hep-th/0112197",
    archivePrefix = "arXiv",
    reportNumber = "SLAC-PUB-9083, SU-ITP-01-50, PUPT-2019",
    doi = "10.1088/1126-6708/2002/06/021",
    journal = "JHEP",
    volume = "06",
    pages = "021",
    year = "2002"
}

@article{Kachru:2003sx,
    author = "Kachru, Shamit and Kallosh, Renata and Linde, Andrei D. and Maldacena, Juan Martin and McAllister, Liam P. and Trivedi, Sandip P.",
    title = "{Towards inflation in string theory}",
    eprint = "hep-th/0308055",
    archivePrefix = "arXiv",
    reportNumber = "SLAC-PUB-9669, SU-ITP-03-18, TIFR-TH-03-06",
    doi = "10.1088/1475-7516/2003/10/013",
    journal = "JCAP",
    volume = "10",
    pages = "013",
    year = "2003"
}

@article{Skenderis:2006jq,
    author = "Skenderis, Kostas and Townsend, Paul K.",
    title = "{Hidden supersymmetry of domain walls and cosmologies}",
    eprint = "hep-th/0602260",
    archivePrefix = "arXiv",
    reportNumber = "DAMTP-2006-18, ITFA-2006-08",
    doi = "10.1103/PhysRevLett.96.191301",
    journal = "Phys. Rev. Lett.",
    volume = "96",
    pages = "191301",
    year = "2006"
}

@article{Skenderis:2006fb,
    author = "Skenderis, K. and Townsend, P. K.",
    editor = "Sola, Joan",
    title = "{Pseudo-Supersymmetry and the Domain-Wall/Cosmology Correspondence}",
    eprint = "hep-th/0610253",
    archivePrefix = "arXiv",
    reportNumber = "DAMTP-2006-81, ITFA-2006-38",
    doi = "10.1088/1751-8113/40/25/S18",
    journal = "J. Phys. A",
    volume = "40",
    pages = "6733--6742",
    year = "2007"
}

@article{Skenderis:2007sm,
    author = "Skenderis, Kostas and Townsend, Paul K. and Van Proeyen, Antoine",
    title = "{Domain-wall/cosmology correspondence in adS/dS supergravity}",
    eprint = "0704.3918",
    archivePrefix = "arXiv",
    primaryClass = "hep-th",
    reportNumber = "ITFA-2007-16, KUL-TF-09",
    doi = "10.1088/1126-6708/2007/08/036",
    journal = "JHEP",
    volume = "08",
    pages = "036",
    year = "2007"
}

@article{Pilch:1984aw,
    author = "Pilch, K. and van Nieuwenhuizen, P. and Sohnius, M. F.",
    title = "{De Sitter Superalgebras and Supergravity}",
    reportNumber = "ITP-SB-84-46",
    doi = "10.1007/BF01211046",
    journal = "Commun. Math. Phys.",
    volume = "98",
    pages = "105",
    year = "1985"
}

@article{Breitenlohner:1982jf,
    author = "Breitenlohner, Peter and Freedman, Daniel Z.",
    title = "{Stability in Gauged Extended Supergravity}",
    reportNumber = "Print-82-0500 (MIT)",
    doi = "10.1016/0003-4916(82)90116-6",
    journal = "Annals Phys.",
    volume = "144",
    pages = "249",
    year = "1982"
}

@article{Skenderis:2006rr,
    author = "Skenderis, Kostas and Townsend, Paul K.",
    title = "{Hamilton-Jacobi method for curved domain walls and cosmologies}",
    eprint = "hep-th/0609056",
    archivePrefix = "arXiv",
    reportNumber = "ITFA-2006-32",
    doi = "10.1103/PhysRevD.74.125008",
    journal = "Phys. Rev. D",
    volume = "74",
    pages = "125008",
    year = "2006"
}

@article{Cagan:2025rbc,
    author = "{\c{C}}a{\u{g}}an, Sermet and Guleryuz, Omer and Senisik, Cemal Berfu",
    title = "{Supersymmetric horizons at the edge of effective field theory}",
    eprint = "2506.18107",
    archivePrefix = "arXiv",
    primaryClass = "hep-th",
    doi = "10.1007/JHEP09(2025)151",
    journal = "JHEP",
    volume = "09",
    pages = "151",
    year = "2025"
}

@misc{Guleryuz:2026sba,
    howpublished = "{Accepted for publication in JHEP}, \href{https://arxiv.org/abs/2611.03977}{arXiv:2611.03977}",
    author = "Guleryuz, Omer",
    title = "{A Ghost-Free dS/AdS Correspondence in $\mathcal{N}=1$ Supergravity}",
    eprint = "2611.03977",
    archivePrefix = "arXiv",
    primaryClass = "hep-th",
    year = "2026"
}

@article{Galante:2014ifa,
    author = "Galante, Mario and Kallosh, Renata and Linde, Andrei and Roest, Diederik",
    title = "{Unity of Cosmological Inflation Attractors}",
    eprint = "1412.3797",
    archivePrefix = "arXiv",
    primaryClass = "hep-th",
    doi = "10.1103/PhysRevLett.114.141302",
    journal = "Phys. Rev. Lett.",
    volume = "114",
    number = "14",
    pages = "141302",
    year = "2015"
}

@article{DallAgata:2015zxp,
    author = "Dall'Agata, Gianguido and Farakos, Fotis",
    title = "{Constrained superfields in Supergravity}",
    eprint = "1512.02158",
    archivePrefix = "arXiv",
    primaryClass = "hep-th",
    reportNumber = "DFPD-2015-TH-27",
    doi = "10.1007/JHEP02(2016)101",
    journal = "JHEP",
    volume = "02",
    pages = "101",
    year = "2016"
}

@article{Aalsma:2017ulu,
    author = "Aalsma, Lars and van der Schaar, Jan Pieter and Vercnocke, Bert",
    title = "{Constrained superfields on metastable anti-D3-branes}",
    eprint = "1703.05771",
    archivePrefix = "arXiv",
    primaryClass = "hep-th",
    doi = "10.1007/JHEP05(2017)089",
    journal = "JHEP",
    volume = "05",
    pages = "089",
    year = "2017"
}

@article{Aalsma:2018pll,
    author = "Aalsma, Lars and Tournoy, Magnus and Van Der Schaar, Jan Pieter and Vercnocke, Bert",
    title = "{Supersymmetric embedding of antibrane polarization}",
    eprint = "1807.03303",
    archivePrefix = "arXiv",
    primaryClass = "hep-th",
    doi = "10.1103/PhysRevD.98.086019",
    journal = "Phys. Rev. D",
    volume = "98",
    number = "8",
    pages = "086019",
    year = "2018"
}

@article{Kolb:2021xfn,
    author = "Kolb, Edward W. and Long, Andrew J. and McDonough, Evan",
    title = "{Catastrophic production of slow gravitinos}",
    eprint = "2102.10113",
    archivePrefix = "arXiv",
    primaryClass = "hep-th",
    doi = "10.1103/PhysRevD.104.075015",
    journal = "Phys. Rev. D",
    volume = "104",
    number = "7",
    pages = "075015",
    year = "2021"
}

@article{Dudas:2021njv,
    author = "Dudas, Emilian and Garcia, Marcos A. G. and Mambrini, Yann and Olive, Keith A. and Peloso, Marco and Verner, Sarunas",
    title = "{Slow and Safe Gravitinos}",
    eprint = "2104.03749",
    archivePrefix = "arXiv",
    primaryClass = "hep-th",
    reportNumber = "FTPI-MINN-21-04, UMN-TH-4011/21, IFT-UAM/CSIC-21-32",
    doi = "10.1103/PhysRevD.103.123519",
    journal = "Phys. Rev. D",
    volume = "103",
    pages = "123519",
    year = "2021"
}

@article{Hebecker:2022zme,
    author = "Hebecker, Arthur and Schreyer, Simon and Venken, Victoria",
    title = "{Curvature corrections to KPV: do we need deep throats?}",
    eprint = "2208.02826",
    archivePrefix = "arXiv",
    primaryClass = "hep-th",
    doi = "10.1007/JHEP10(2022)166",
    journal = "JHEP",
    volume = "10",
    pages = "166",
    year = "2022"
}

@article{Bena:2018fqc,
    author = {Bena, Iosif and Dudas, Emilian and Gra{\~n}a, Mariana and L{\"u}st, Severin},
    title = "{Uplifting Runaways}",
    eprint = "1809.06861",
    archivePrefix = "arXiv",
    primaryClass = "hep-th",
    reportNumber = "IPhT-T18/110, CPHT-RR080.082018",
    doi = "10.1002/prop.201800100",
    journal = "Fortsch. Phys.",
    volume = "67",
    number = "1-2",
    pages = "1800100",
    year = "2019"
}

@article{Blumenhagen:2019qcg,
    author = {Blumenhagen, Ralph and Kl{\"a}wer, Daniel and Schlechter, Lorenz},
    title = "{Swampland Variations on a Theme by KKLT}",
    eprint = "1902.07724",
    archivePrefix = "arXiv",
    primaryClass = "hep-th",
    reportNumber = "MPP-2019-21",
    doi = "10.1007/JHEP05(2019)152",
    journal = "JHEP",
    volume = "05",
    pages = "152",
    year = "2019"
}

@article{Klebanov:2000hb,
    author = "Klebanov, Igor R. and Strassler, Matthew J.",
    title = "{Supergravity and a confining gauge theory: Duality cascades and chi SB resolution of naked singularities}",
    eprint = "hep-th/0007191",
    archivePrefix = "arXiv",
    reportNumber = "IASSNS-HEP-00-56, PUPT-1944",
    doi = "10.1088/1126-6708/2000/08/052",
    journal = "JHEP",
    volume = "08",
    pages = "052",
    year = "2000"
}

@article{Douglas:2007tu,
    author = "Douglas, Michael R. and Shelton, Jessie and Torroba, Gonzalo",
    title = "{Warping and supersymmetry breaking}",
    eprint = "0704.4001",
    archivePrefix = "arXiv",
    primaryClass = "hep-th",
    reportNumber = "RUNHETC-07-05",
    month = "4",
    year = "2007"
}

@article{Jafferis:2011zi,
    author = "Jafferis, Daniel L. and Klebanov, Igor R. and Pufu, Silviu S. and Safdi, Benjamin R.",
    title = "{Towards the F-Theorem: N=2 Field Theories on the Three-Sphere}",
    eprint = "1103.1181",
    archivePrefix = "arXiv",
    primaryClass = "hep-th",
    reportNumber = "PUPT-2366",
    doi = "10.1007/JHEP06(2011)102",
    journal = "JHEP",
    volume = "06",
    pages = "102",
    year = "2011"
}

@article{Gibbons:1977mu,
    author = "Gibbons, G. W. and Hawking, S. W.",
    title = "{Cosmological Event Horizons, Thermodynamics, and Particle Creation}",
    doi = "10.1103/PhysRevD.15.2738",
    journal = "Phys. Rev. D",
    volume = "15",
    pages = "2738--2751",
    year = "1977"
}

@article{Dudas:2016eej,
    author = "Dudas, Emilian and Heurtier, Lucien and Wieck, Clemens and Winkler, Martin Wolfgang",
    title = "{UV Corrections in Sgoldstino-less Inflation}",
    eprint = "1601.03397",
    archivePrefix = "arXiv",
    primaryClass = "hep-th",
    reportNumber = "ULB-TH-16-01, IFT-UAM-CSIC-16-004, CPHT-RR001.012016",
    doi = "10.1016/j.physletb.2016.05.072",
    journal = "Phys. Lett. B",
    volume = "759",
    pages = "121--125",
    year = "2016"
}

@article{Balasubramanian:2005zx,
    author = "Balasubramanian, Vijay and Berglund, Per and Conlon, Joseph P. and Quevedo, Fernando",
    title = "{Systematics of moduli stabilisation in Calabi-Yau flux compactifications}",
    eprint = "hep-th/0502058",
    archivePrefix = "arXiv",
    reportNumber = "DAMTP-2005-10, UNH-05-01, UPR-1109-T",
    doi = "10.1088/1126-6708/2005/03/007",
    journal = "JHEP",
    volume = "03",
    pages = "007",
    year = "2005"
}

@article{Gukov:1999ya,
    author = "Gukov, Sergei and Vafa, Cumrun and Witten, Edward",
    title = "{CFT's from Calabi-Yau four folds}",
    eprint = "hep-th/9906070",
    archivePrefix = "arXiv",
    reportNumber = "HUTP-99-A034, IASSNS-HEP-99-52, PUPT-1864",
    doi = "10.1016/S0550-3213(00)00373-4",
    journal = "Nucl. Phys. B",
    volume = "584",
    pages = "69--108",
    year = "2000",
    note = "[Erratum: Nucl.Phys.B 608, 477--478 (2001)]"
}

@article{Aldazabal:2006up,
    author = "Aldazabal, G. and Camara, Pablo G. and Font, A. and Ibanez, L. E.",
    title = "{More dual fluxes and moduli fixing}",
    eprint = "hep-th/0602089",
    archivePrefix = "arXiv",
    reportNumber = "CAB-IB-2900206, IFT-UAM-CSIC-06-05",
    doi = "10.1088/1126-6708/2006/05/070",
    journal = "JHEP",
    volume = "05",
    pages = "070",
    year = "2006"
}

@article{Aldazabal:2010ef,
    author = "Aldazabal, G. and Andres, E. and Camara, Pablo G. and Grana, M.",
    title = "{U-dual fluxes and Generalized Geometry}",
    eprint = "1007.5509",
    archivePrefix = "arXiv",
    primaryClass = "hep-th",
    reportNumber = "CERN-PH-TH-2010-172, IPHT-T10-093",
    doi = "10.1007/JHEP11(2010)083",
    journal = "JHEP",
    volume = "11",
    pages = "083",
    year = "2010"
}

@article{Bobev:2019dik,
    author = "Bobev, Nikolay and Fischbacher, Thomas and Pilch, Krzysztof",
    title = "{Properties of the new $ \mathcal{N} $ = 1 AdS$_{4}$ vacuum of maximal supergravity}",
    eprint = "1909.10969",
    archivePrefix = "arXiv",
    primaryClass = "hep-th",
    doi = "10.1007/JHEP01(2020)099",
    journal = "JHEP",
    volume = "01",
    pages = "099",
    year = "2020"
}

@article{Bobev:2009ms,
    author = "Bobev, Nikolay and Halmagyi, Nick and Pilch, Krzysztof and Warner, Nicholas P.",
    title = "{Holographic, N=1 Supersymmetric RG Flows on M2 Branes}",
    eprint = "0901.2736",
    archivePrefix = "arXiv",
    primaryClass = "hep-th",
    reportNumber = "NSF-KITP-09-05",
    doi = "10.1088/1126-6708/2009/09/043",
    journal = "JHEP",
    volume = "09",
    pages = "043",
    year = "2009"
}

@article{Lust:2022xoq,
    author = {L{\"u}st, Severin and Randall, Lisa},
    title = "{Effective Theory of Warped Compactifications and the Implications for KKLT}",
    eprint = "2206.04708",
    archivePrefix = "arXiv",
    primaryClass = "hep-th",
    doi = "10.1002/prop.202200103",
    journal = "Fortsch. Phys.",
    volume = "70",
    number = "7-8",
    pages = "2200103",
    year = "2022"
}

@article{Sezgin:2020avr,
    author = "Sezgin, Ergin",
    title = "{11D supergravity on $AdS_4 \times S^7$ versus $AdS_7 \times S^4$}",
    eprint = "2003.01135",
    archivePrefix = "arXiv",
    primaryClass = "hep-th",
    reportNumber = "MI-TH-201",
    doi = "10.1088/1751-8121/ab8e67",
    journal = "J. Phys. A",
    volume = "53",
    number = "36",
    pages = "364003",
    year = "2020"
}

@article{Ahn:2001kw,
    author = "Ahn, Chang-hyun and Itoh, Taichi",
    title = "{An N = 1 supersymmetric G-2 invariant flow in M theory}",
    eprint = "hep-th/0112010",
    archivePrefix = "arXiv",
    doi = "10.1016/S0550-3213(02)00058-5",
    journal = "Nucl. Phys. B",
    volume = "627",
    pages = "45--65",
    year = "2002"
}

@article{Schreyer:2022len,
    author = "Schreyer, Simon and Venken, Victoria",
    title = "{{\ensuremath{\alpha}}' corrections to KPV: an uplifting story}",
    eprint = "2212.07437",
    archivePrefix = "arXiv",
    primaryClass = "hep-th",
    doi = "10.1007/JHEP07(2023)235",
    journal = "JHEP",
    volume = "07",
    pages = "235",
    year = "2023"
}

@article{Frey:2003dm,
    author = "Frey, Andrew R. and Lippert, Matthew and Williams, Brook",
    title = "{The Fall of stringy de Sitter}",
    eprint = "hep-th/0305018",
    archivePrefix = "arXiv",
    doi = "10.1103/PhysRevD.68.046008",
    journal = "Phys. Rev. D",
    volume = "68",
    pages = "046008",
    year = "2003"
}

@article{Schreyer:2024pml,
    author = "Schreyer, Simon",
    title = "{Higher order corrections to KPV: The nonabelian brane stack perspective}",
    eprint = "2402.13311",
    archivePrefix = "arXiv",
    primaryClass = "hep-th",
    doi = "10.1007/JHEP07(2024)075",
    journal = "JHEP",
    volume = "07",
    pages = "075",
    year = "2024"
}

@article{Warner:1983vz,
    author = "Warner, N. P.",
    title = "{Some New Extrema of the Scalar Potential of Gauged $N=8$ Supergravity}",
    reportNumber = "CALT-68-1008, NSF-ITP-83-67",
    doi = "10.1016/0370-2693(83)90383-0",
    journal = "Phys. Lett. B",
    volume = "128",
    pages = "169--173",
    year = "1983"
}

@article{Ahn:2000mf,
    author = "Ahn, Chang-hyun and Woo, Kyungsung",
    title = "{Supersymmetric domain wall and RG flow from 4-dimensional gauged N=8 supergravity}",
    eprint = "hep-th/0011121",
    archivePrefix = "arXiv",
    doi = "10.1016/S0550-3213(01)00008-6",
    journal = "Nucl. Phys. B",
    volume = "599",
    pages = "83--118",
    year = "2001"
}

@article{Ferrara:2016fwe,
    author = "Ferrara, Sergio and Kallosh, Renata",
    title = "{Seven-disk manifold, $\alpha$-attractors, and $B$ modes}",
    eprint = "1610.04163",
    archivePrefix = "arXiv",
    primaryClass = "hep-th",
    reportNumber = "CERN-TH-2016-214",
    doi = "10.1103/PhysRevD.94.126015",
    journal = "Phys. Rev. D",
    volume = "94",
    number = "12",
    pages = "126015",
    year = "2016"
}

@article{Freedman:2003ax,
    author = "Freedman, D. Z. and Nunez, Carlos and Schnabl, M. and Skenderis, K.",
    title = "{Fake supergravity and domain wall stability}",
    eprint = "hep-th/0312055",
    archivePrefix = "arXiv",
    reportNumber = "MIT-CTP-3450, ITFA-2003-55",
    doi = "10.1103/PhysRevD.69.104027",
    journal = "Phys. Rev. D",
    volume = "69",
    pages = "104027",
    year = "2004"
}

@article{Celi:2004st,
    author = "Celi, Alessio and Ceresole, Anna and Dall'Agata, Gianguido and Van Proeyen, Antoine and Zagermann, Marco",
    title = "{On the fakeness of fake supergravity}",
    eprint = "hep-th/0410126",
    archivePrefix = "arXiv",
    reportNumber = "KUL-TF-04-29, SU-ITP-04-034",
    doi = "10.1103/PhysRevD.71.045009",
    journal = "Phys. Rev. D",
    volume = "71",
    pages = "045009",
    year = "2005"
}

@article{Ceresole:2007wx,
    author = "Ceresole, Anna and Dall'Agata, Gianguido",
    title = "{Flow Equations for Non-BPS Extremal Black Holes}",
    eprint = "hep-th/0702088",
    archivePrefix = "arXiv",
    doi = "10.1088/1126-6708/2007/03/110",
    journal = "JHEP",
    volume = "03",
    pages = "110",
    year = "2007"
}

@article{Kolb:2021nob,
    author = "Kolb, Edward W. and Long, Andrew J. and McDonough, Evan",
    title = "{Gravitino Swampland Conjecture}",
    eprint = "2103.10437",
    archivePrefix = "arXiv",
    primaryClass = "hep-th",
    doi = "10.1103/PhysRevLett.127.131603",
    journal = "Phys. Rev. Lett.",
    volume = "127",
    number = "13",
    pages = "131603",
    year = "2021"
}

@article{Myers:2010tj,
    author = "Myers, Robert C. and Sinha, Aninda",
    title = "{Holographic c-theorems in arbitrary dimensions}",
    eprint = "1011.5819",
    archivePrefix = "arXiv",
    primaryClass = "hep-th",
    doi = "10.1007/JHEP01(2011)125",
    journal = "JHEP",
    volume = "01",
    pages = "125",
    year = "2011"
}

@article{Broy:2015qna,
    author = "Broy, Benedict J. and Galante, Mario and Roest, Diederik and Westphal, Alexander",
    title = "{Pole inflation {\textemdash} Shift symmetry and universal corrections}",
    eprint = "1507.02277",
    archivePrefix = "arXiv",
    primaryClass = "hep-th",
    reportNumber = "DESY-15-115",
    doi = "10.1007/JHEP12(2015)149",
    journal = "JHEP",
    volume = "12",
    pages = "149",
    year = "2015"
}

@article{Freund:1980xh,
    author = "Freund, Peter G. O. and Rubin, Mark A.",
    editor = "Salam, A. and Sezgin, E.",
    title = "{Dynamics of Dimensional Reduction}",
    reportNumber = "EFI 80/35-CHICAGO",
    doi = "10.1016/0370-2693(80)90590-0",
    journal = "Phys. Lett. B",
    volume = "97",
    pages = "233--235",
    year = "1980"
}

@article{deWit:1986oxb,
    author = "de Wit, B. and Nicolai, H.",
    title = "{The Consistency of the S**7 Truncation in D=11 Supergravity}",
    reportNumber = "CERN-TH-4359/86",
    doi = "10.1016/0550-3213(87)90253-7",
    journal = "Nucl. Phys. B",
    volume = "281",
    pages = "211--240",
    year = "1987"
}

@article{DeWolfe:1999cp,
    author = "DeWolfe, O. and Freedman, D. Z. and Gubser, S. S. and Karch, A.",
    title = "{Modeling the fifth-dimension with scalars and gravity}",
    eprint = "hep-th/9909134",
    archivePrefix = "arXiv",
    reportNumber = "HUTP-99-A048, MIT-CTP-2903",
    doi = "10.1103/PhysRevD.62.046008",
    journal = "Phys. Rev. D",
    volume = "62",
    pages = "046008",
    year = "2000"
}

@article{Kallosh:1999jj,
    author = "Kallosh, Renata and Kofman, Lev and Linde, Andrei D. and Van Proeyen, Antoine",
    title = "{Gravitino production after inflation}",
    eprint = "hep-th/9907124",
    archivePrefix = "arXiv",
    reportNumber = "KUL-TF-99-12, SU-ITP-99-19, CITA-99-16",
    doi = "10.1103/PhysRevD.61.103503",
    journal = "Phys. Rev. D",
    volume = "61",
    pages = "103503",
    year = "2000"
}

@article{Kallosh:2000ve,
    author = "Kallosh, Renata and Kofman, Lev and Linde, Andrei D. and Van Proeyen, Antoine",
    title = "{Superconformal symmetry, supergravity and cosmology}",
    eprint = "hep-th/0006179",
    archivePrefix = "arXiv",
    reportNumber = "CERN-TH-2000-118, KUL-TF-2000-15, CITA-2000-12",
    doi = "10.1088/0264-9381/17/20/308",
    journal = "Class. Quant. Grav.",
    volume = "17",
    pages = "4269--4338",
    year = "2000",
    note = "[Erratum: Class.Quant.Grav. 21, 5017 (2004)]"
}

@article{Kahn:2015mla,
    author = "Kahn, Yonatan and Roberts, Daniel A. and Thaler, Jesse",
    title = "{The goldstone and goldstino of supersymmetric inflation}",
    eprint = "1504.05958",
    archivePrefix = "arXiv",
    primaryClass = "hep-th",
    reportNumber = "MIT-CTP-4660",
    doi = "10.1007/JHEP10(2015)001",
    journal = "JHEP",
    volume = "10",
    pages = "001",
    year = "2015"
}

@article{Biran:1983iy,
    author = "Biran, B. and Casher, A. and Englert, F. and Rooman, M. and Spindel, P.",
    title = "{The Fluctuating Seven Sphere in Eleven-dimensional Supergravity}",
    reportNumber = "Print-83-0713 (BRUSSELS)",
    doi = "10.1016/0370-2693(84)90666-X",
    journal = "Phys. Lett. B",
    volume = "134",
    pages = "179",
    year = "1984"
}

@article{Sezgin:1983ik,
    author = "Sezgin, E.",
    title = "{The Spectrum of the Eleven-dimensional Supergravity Compactified on the Round Seven Sphere}",
    reportNumber = "IC-83-220",
    doi = "10.1016/0370-2693(84)91872-0",
    journal = "Phys. Lett. B",
    volume = "138",
    pages = "57--62",
    year = "1984"
}

@article{Mukhanov:1985rz,
    author = "Mukhanov, Viatcheslav F.",
    title = "{Gravitational Instability of the Universe Filled with a Scalar Field}",
    journal = "JETP Lett.",
    volume = "41",
    pages = "493--496",
    year = "1985"
}

@article{Sasaki:1986hm,
    author = "Sasaki, Misao",
    title = "{Large Scale Quantum Fluctuations in the Inflationary Universe}",
    reportNumber = "RRK-86-29",
    doi = "10.1143/PTP.76.1036",
    journal = "Prog. Theor. Phys.",
    volume = "76",
    pages = "1036",
    year = "1986"
}

@article{Compagnin:2026pwm,
    author = "Compagnin, Federico and MacFadden, Nate and McAllister, Liam and Moritz, Jakob and Nally, Richard and Schachner, Andreas",
    title = "{A Landscape from a Polytope: One Million Candidate de Sitter Vacua}",
    eprint = "2612.06295",
    archivePrefix = "arXiv",
    primaryClass = "hep-th",
    reportNumber = "MIT-CTP/6157",
    month = "12",
    year = "2026"
}

@misc{Compagnin:2026data,
    author = "Compagnin, Federico and MacFadden, Nate and McAllister, Liam and Moritz, Jakob and Nally, Richard and Schachner, Andreas",
    title = "{deSitter-2026: One Million Candidate de Sitter Vacua from a Polytope}",
    howpublished = "Hugging Face dataset, \url{https://huggingface.co/datasets/kklt-cornell/deSitter-2026}",
    year = "2026"
}

@article{Pilch:2026ibz,
    author = "Pilch, Krzysztof and Varela, Oscar",
    title = "{All known supersymmetric $\mathrm{AdS}_4 \times S^7$ uplifts from maximal supergravity}",
    eprint = "2611.33564",
    archivePrefix = "arXiv",
    primaryClass = "hep-th",
    month = "11",
    year = "2026"
}

@article{Corrado:2001nv,
    author = "Corrado, Richard and Pilch, Krzysztof and Warner, Nicholas P.",
    title = "{An N=2 supersymmetric membrane flow}",
    eprint = "hep-th/0107220",
    archivePrefix = "arXiv",
    reportNumber = "CITUSC-01-023, USC-01-04",
    doi = "10.1016/S0550-3213(02)00134-7",
    journal = "Nucl. Phys. B",
    volume = "629",
    pages = "74--96",
    year = "2002"
}

@article{Fischbacher:2009cj,
    author = "Fischbacher, Thomas",
    title = "{Fourteen new stationary points in the scalar potential of SO(8)-gauged N=8, D=4 supergravity}",
    eprint = "0912.1636",
    archivePrefix = "arXiv",
    primaryClass = "hep-th",
    doi = "10.1007/JHEP09(2010)068",
    journal = "JHEP",
    volume = "09",
    pages = "068",
    year = "2010"
}

@article{Comsa:2019rcz,
    author = "Comsa, Iulia M. and Firsching, Moritz and Fischbacher, Thomas",
    title = "{SO(8) Supergravity and the Magic of Machine Learning}",
    eprint = "1906.00207",
    archivePrefix = "arXiv",
    primaryClass = "hep-th",
    doi = "10.1007/JHEP08(2019)057",
    journal = "JHEP",
    volume = "08",
    pages = "057",
    year = "2019"
}

@article{Brown:2009yb,
    author = "Brown, Charles Max and DeWolfe, Oliver",
    title = "{Brane/flux annihilation transitions and nonperturbative moduli stabilization}",
    eprint = "0901.4401",
    archivePrefix = "arXiv",
    primaryClass = "hep-th",
    reportNumber = "COLO-HEP-543",
    doi = "10.1088/1126-6708/2009/05/018",
    journal = "JHEP",
    volume = "05",
    pages = "018",
    year = "2009"
}

@article{Cesaro:2021haf,
    author = "Cesaro, Mattia and Larios, Gabriel and Varela, Oscar",
    title = "{Supersymmetric spectroscopy on AdS$_{4}${\texttimes} S$^{7}$ and AdS$_{4}${\texttimes} S$^{6}$}",
    eprint = "2103.13408",
    archivePrefix = "arXiv",
    primaryClass = "hep-th",
    reportNumber = "IFT-UAM/CSIC-21-025",
    doi = "10.1007/JHEP07(2021)094",
    journal = "JHEP",
    volume = "07",
    pages = "094",
    year = "2021",
    note = "[Erratum: JHEP 05, 084 (2024)]"
}

@article{Klebanov:2010qs,
    author = "Klebanov, Igor R. and Pufu, Silviu S.",
    title = "{M-Branes and Metastable States}",
    eprint = "1006.3587",
    archivePrefix = "arXiv",
    primaryClass = "hep-th",
    reportNumber = "PUPT-2343",
    doi = "10.1007/JHEP08(2011)035",
    journal = "JHEP",
    volume = "08",
    pages = "035",
    year = "2011"
}

@article{Aharony:2008ug,
    author = "Aharony, Ofer and Bergman, Oren and Jafferis, Daniel Louis and Maldacena, Juan",
    title = "{N=6 superconformal Chern-Simons-matter theories, M2-branes and their gravity duals}",
    eprint = "0806.1218",
    archivePrefix = "arXiv",
    primaryClass = "hep-th",
    reportNumber = "WIS-12-08-JUN-DPP",
    doi = "10.1088/1126-6708/2008/10/091",
    journal = "JHEP",
    volume = "10",
    pages = "091",
    year = "2008"
}

@article{Leblond:2002ns,
    author = "Leblond, Frederic and Marolf, Donald and Myers, Robert C.",
    title = "{Tall tales from de Sitter space 1: Renormalization group flows}",
    eprint = "hep-th/0202094",
    archivePrefix = "arXiv",
    doi = "10.1088/1126-6708/2002/06/052",
    journal = "JHEP",
    volume = "06",
    pages = "052",
    year = "2002"
}

@article{Sinha:2010pm,
    author = "Sinha, Aninda",
    title = "{On higher derivative gravity, $c$-theorems and cosmology}",
    eprint = "1008.4315",
    archivePrefix = "arXiv",
    primaryClass = "hep-th",
    doi = "10.1088/0264-9381/28/8/085002",
    journal = "Class. Quant. Grav.",
    volume = "28",
    pages = "085002",
    year = "2011"
}

@article{Bobev:2022lcc,
    author = "Bobev, Nikolay and Hertog, Thomas and Hong, Junho and Karlsson, Joel and Reys, Valentin",
    title = "{Microscopics of de Sitter Entropy from Precision Holography}",
    eprint = "2211.05907",
    archivePrefix = "arXiv",
    primaryClass = "hep-th",
    doi = "10.1103/PhysRevX.13.041056",
    journal = "Phys. Rev. X",
    volume = "13",
    number = "4",
    pages = "041056",
    year = "2023"
}

@article{Freedman:1999gp,
    author = "Freedman, D. Z. and Gubser, S. S. and Pilch, K. and Warner, N. P.",
    title = "{Renormalization group flows from holography supersymmetry and a c theorem}",
    eprint = "hep-th/9904017",
    archivePrefix = "arXiv",
    reportNumber = "CERN-TH-99-86, HUTP-99-A015, USC-99-1, MIT-CTP-2846",
    doi = "10.4310/ATMP.1999.v3.n2.a7",
    journal = "Adv. Theor. Math. Phys.",
    volume = "3",
    pages = "363--417",
    year = "1999"
}

@article{Casini:2012ei,
    author = "Casini, H. and Huerta, Marina",
    title = "{On the RG running of the entanglement entropy of a circle}",
    eprint = "1202.5650",
    archivePrefix = "arXiv",
    primaryClass = "hep-th",
    doi = "10.1103/PhysRevD.85.125016",
    journal = "Phys. Rev. D",
    volume = "85",
    pages = "125016",
    year = "2012"
}

@article{Ooguri:2018wrx,
    author = "Ooguri, Hirosi and Palti, Eran and Shiu, Gary and Vafa, Cumrun",
    title = "{Distance and de Sitter Conjectures on the Swampland}",
    eprint = "1810.05506",
    archivePrefix = "arXiv",
    primaryClass = "hep-th",
    doi = "10.1016/j.physletb.2018.11.018",
    journal = "Phys. Lett. B",
    volume = "788",
    pages = "180--184",
    year = "2019"
}

@article{Bedroya:2019snp,
    author = "Bedroya, Alek and Vafa, Cumrun",
    title = "{Trans-Planckian Censorship and the Swampland}",
    eprint = "1909.11063",
    archivePrefix = "arXiv",
    primaryClass = "hep-th",
    doi = "10.1007/JHEP09(2020)123",
    journal = "JHEP",
    volume = "09",
    pages = "123",
    year = "2020"
}

@article{Strominger:2001gp,
    author = "Strominger, Andrew",
    title = "{Inflation and the dS / CFT correspondence}",
    eprint = "hep-th/0110087",
    archivePrefix = "arXiv",
    doi = "10.1088/1126-6708/2001/11/049",
    journal = "JHEP",
    volume = "11",
    pages = "049",
    year = "2001"
}

@article{Balasubramanian:2001nb,
    author = "Balasubramanian, Vijay and de Boer, Jan and Minic, Djordje",
    title = "{Mass, entropy and holography in asymptotically de Sitter spaces}",
    eprint = "hep-th/0110108",
    archivePrefix = "arXiv",
    reportNumber = "VPI-IPPAP-01-01, UPR-964-T",
    doi = "10.1103/PhysRevD.65.123508",
    journal = "Phys. Rev. D",
    volume = "65",
    pages = "123508",
    year = "2002"
}

@article{McFadden:2009fg,
    author = "McFadden, Paul and Skenderis, Kostas",
    title = "{Holography for Cosmology}",
    eprint = "0907.5542",
    archivePrefix = "arXiv",
    primaryClass = "hep-th",
    reportNumber = "ITF-22",
    doi = "10.1103/PhysRevD.81.021301",
    journal = "Phys. Rev. D",
    volume = "81",
    pages = "021301",
    year = "2010"
}

@article{Planck:2018jri,
    author = "Akrami, Y. and others",
    collaboration = "Planck",
    title = "{Planck 2018 results. X. Constraints on inflation}",
    eprint = "1807.06211",
    archivePrefix = "arXiv",
    primaryClass = "astro-ph.CO",
    doi = "10.1051/0004-6361/201833887",
    journal = "Astron. Astrophys.",
    volume = "641",
    pages = "A10",
    year = "2020"
}

@article{BICEP:2021xfz,
    author = "Ade, P. A. R. and others",
    collaboration = "BICEP, Keck",
    title = "{Improved Constraints on Primordial Gravitational Waves using Planck, WMAP, and BICEP/Keck Observations through the 2018 Observing Season}",
    eprint = "2110.00483",
    archivePrefix = "arXiv",
    primaryClass = "astro-ph.CO",
    doi = "10.1103/PhysRevLett.127.151301",
    journal = "Phys. Rev. Lett.",
    volume = "127",
    number = "15",
    pages = "151301",
    year = "2021"
}

@article{AtacamaCosmologyTelescope:2025blo,
    author = "Louis, Thibaut and others",
    collaboration = "Atacama Cosmology Telescope",
    title = "{The Atacama Cosmology Telescope: DR6 power spectra, likelihoods and {\ensuremath{\Lambda}}CDM parameters}",
    eprint = "2503.14452",
    archivePrefix = "arXiv",
    primaryClass = "astro-ph.CO",
    reportNumber = "FERMILAB-PUB-25-0071-PPD",
    doi = "10.1088/1475-7516/2025/11/062",
    journal = "JCAP",
    volume = "11",
    pages = "062",
    year = "2025"
}

@article{AtacamaCosmologyTelescope:2025nti,
    author = "Calabrese, Erminia and others",
    collaboration = "Atacama Cosmology Telescope",
    title = "{The Atacama Cosmology Telescope: DR6 constraints on extended cosmological models}",
    eprint = "2503.14454",
    archivePrefix = "arXiv",
    primaryClass = "astro-ph.CO",
    reportNumber = "FERMILAB-PUB-25-0157-PPD",
    doi = "10.1088/1475-7516/2025/11/063",
    journal = "JCAP",
    volume = "11",
    pages = "063",
    year = "2025"
}

@article{LiteBIRD:2022cnt,
    author = "Allys, E. and others",
    collaboration = "LiteBIRD",
    title = "{Probing Cosmic Inflation with the LiteBIRD Cosmic Microwave Background Polarization Survey}",
    eprint = "2202.02773",
    archivePrefix = "arXiv",
    primaryClass = "astro-ph.IM",
    doi = "10.1093/ptep/ptac150",
    journal = "PTEP",
    volume = "2023",
    number = "4",
    pages = "042F01",
    year = "2023"
}

@article{Fuji:2011km,
    author = "Fuji, Hiroyuki and Hirano, Shinji and Moriyama, Sanefumi",
    title = "{Summing Up All Genus Free Energy of ABJM Matrix Model}",
    eprint = "1106.4631",
    archivePrefix = "arXiv",
    primaryClass = "hep-th",
    doi = "10.1007/JHEP08(2011)001",
    journal = "JHEP",
    volume = "08",
    pages = "001",
    year = "2011"
}

@article{Marino:2011eh,
    author = "Marino, Marcos and Putrov, Pavel",
    title = "{ABJM theory as a Fermi gas}",
    eprint = "1110.4066",
    archivePrefix = "arXiv",
    primaryClass = "hep-th",
    doi = "10.1088/1742-5468/2012/03/P03001",
    journal = "J. Stat. Mech.",
    volume = "1203",
    pages = "P03001",
    year = "2012"
}

@article{Kristjansson:2002yb,
    author = "Kristjansson, Kristjan R. and Thorlacius, Larus",
    title = "{Cosmological models and renormalization group flow}",
    eprint = "hep-th/0204058",
    archivePrefix = "arXiv",
    reportNumber = "RH-05-2002",
    doi = "10.1088/1126-6708/2002/05/011",
    journal = "JHEP",
    volume = "05",
    pages = "011",
    year = "2002"
}
\end{document}